\documentclass[a4paper,11pt]{article}
\PassOptionsToPackage{hyperfootnotes=false}{hyperref}
\usepackage{jheppub}
\usepackage{hyperref}
\usepackage{booktabs}
\usepackage{mathtools}
\usepackage{microtype}
\usepackage{placeins}
\usepackage{float}
\hypersetup{
  hypertexnames=false,
  pdftitle={The signature of the crossing matrix controls the chaos--integrability transition in multi-species double-scaled SYK},
  pdfauthor={Hao Dai, Yu-Ge Chen, Li-Guo Qin, Li-Jun Tian},
  pdfsubject={High Energy Physics - Theory},
}
\newcommand{\M}{\mathcal{M}}
\newcommand{\kappac}{\kappa_c}

\title{The signature of the crossing matrix controls the chaos--integrability transition in multi-species double-scaled SYK}

\author[1]{Hao Dai}
\author[2]{Yu-Ge Chen}
\author[3]{Li-Guo Qin}
\author[1]{Li-Jun Tian}

\affiliation[1]{Department of Physics, Shanghai University, Shanghai 200444, China}
\affiliation[2]{Institute for Quantum Science and Technology, Shanghai University, Shanghai 200444, China}
\affiliation[3]{School of Mathematics, Physics and Statistics, Shanghai University of Engineering Science, Shanghai 201620, China}

\emailAdd{Isaac.H.Dai@outlook.com}
\emailAdd{chenyuge@shu.edu.cn}
\emailAdd{lgqin@foxmail.com}
\emailAdd{tianlijun@shu.edu.cn}

\abstract{In double-scaled SYK, at leading order in the $\lambda\to0$ saddle
expansion, the chaos--integrability transition of
Berkooz--Brukner--Jia--Mamroud (BBJM) separates a gas of chaotic chords from a
condensate of commuting ones.  For symmetric crossing matrices with positive
couplings, the saddle equations follow from a convex functional exactly when
the matrix is positive semidefinite; such matrices have no transition.  A
transition requires a negative eigenvalue; indefiniteness is not sufficient;
its position and type follow from the fold geometry, not from the spectrum.
For $\M=\bigl(\begin{smallmatrix}1&s\\s&s^2x\end{smallmatrix}\bigr)$ the
transition window ends at $x_*=0.2155\pm0.002$ at $s=1$ ($\beta J=50$), where
the jump vanishes as $\sqrt{x_*-x}$, and at $s_c=0.559$ at $x=0$ in the length
direction ($\beta J=50$).  At $x=0$ and $s=1$ the low-temperature limit is exact: a Liouville
core, algebraic critical couplings, $\kappac=\sqrt{27/(8\beta J)}$, finite
latent heat.  At $x>0$ and $s=1$ the low-temperature broken phase is a boundary layer,
with a zero-temperature boundary indicating an unresolved maximum near
$x\simeq0.10$--$0.12$.  For one species with a negative coupling, no real
saddle exists at sufficiently low temperature.  Two competing exponentials give
$O(\beta)$ high-index saddles; the non-Hermitian all-ones model is protected:
its saddle remains real up to the single-species fold for $\gamma>1$.  For
$q<1$ the exact transfer operator has an entire vacuum moment series for every
entrywise nonnegative crossing matrix, so the transition is a leading-order
$\lambda\to0$ phenomenon.  On the deep branch at $x>0$ and $s=1$ the energy
first integral fixes the chord growth rate to leading order,
$c=2\sqrt{\langle N\rangle/x}$, so its enhancement over $2\pi/\beta$ is not a
Lyapunov exponent.  Within these chord models, a new phase requires a new
crossing, not a new species.}
\begin{document}
\maketitle

\section{Introduction}

The competition between chaotic and integrable dynamics is sharpest when both
are present in the same quantum system, so that one can ask which of them
controls the thermodynamics.  Double-scaled SYK (DSSYK) \cite{orig,review} is
such an arena: it is the limit
of the Sachdev--Ye--Kitaev model \cite{sachdev,kitaev,ms,sykreview} in which
$p,N\to\infty$ with $2p^2/N$ fixed, so that the number of chords per unit time
stays finite.  The low-energy spectrum of the parent model is known
\cite{Polchinski:2016xgd}, and its chaotic phase is characterized by the chaos
bound \cite{Maldacena:2015waa} and by random-matrix spectral correlations
\cite{Cotler:2016fpe,Saad:2018bqo}.  In that limit the chord expansion is exact
\cite{bns,linhilb}, the bulk is a gas of chords, and the chord number is the
bulk geodesic length \cite{krylov}; the chord basis has also been used to
construct bulk contact interactions \cite{Dai:2026ifl}.  The model is also a laboratory for de
Sitter holography: its chord rules reproduce the partition function of
three-dimensional de Sitter gravity \cite{verlinde}.  A phase in which the
chords condense is a different bulk size, so a transition between a gas and a
condensate is a transition between two bulk saddles.  First-order transitions
between two bulk saddles are also the subject of coupled-SYK models
\cite{Garcia-Garcia:2019poj,Garcia-Garcia:2020vyr,Sahoo:2020unu}; here the two
saddles are distinguished by the chord statistics.  Which saddles are
available depends on how the two kinds of chord cross.

For two species the crossing matrix has three independent entries.  BBJM
\cite{BBJM} introduced the general two-species action with independent
intersection weights $l_{nz}$ and $l_{zz}$, together with the polarized
operators that realize them.  They observed that a small $l_{zz}$ produces a
finite $T=0$ intercept while increasing it eventually removes the transition;
they followed the first-order line to its finite-temperature endpoint --- a
point they described as (presumably) second order --- and obtained the
low-temperature action to subleading order.  The $z$-sector is the
commuting-SYK ``integrable'' sector \cite{chaosint,gao}, whose chord number
grows quadratically.

\paragraph{BBJM in these variables.}  Setting $\M_{nn}=1$, we write
$\M_{nz}=s$ and $\M_{zz}=s^2x$; BBJM's general two-species action is this
family with $s$ arbitrary, and the matrix they study is the line $s=1$, on
which $x=l_{zz}$.  Their quasi-integrable phase is our deep broken phase, and
their first-order line is our $S$-curve.  Their $\kappac\simeq2/\sqrt{\beta J}$
becomes $\kappac=\sqrt{27/(8\beta J)}+O(1/\beta J)$ at $x=0$; the
finite-temperature endpoint they called presumably second order is the
critical endpoint we locate at $\beta J_c=12.5024\pm0.0005$,
$\kappa_*=0.47406\pm0.00002$ (Appendix~\ref{sec:published}), of the cusp type analyzed in
\S\ref{sec:endpoint}; and their observation that a small $l_{zz}$ leaves a
finite $T=0$ intercept while a larger one removes the transition is the
statement that the $T=0$ window is $0<x<x_\infty=0.38\pm0.02$
(\S\ref{sec:x0end}).  The line $x=1$, i.e.\ $l_{zz}=l_{nz}^2$, is rank one and
has no transition (\S\ref{sec:allones}).

Extensions that add species --- further commuting-SYK sectors \cite{chaosint,gao},
flavour copies \cite{multi,GLM}, a second boundary \cite{mq,worm,sontag} and
its cosmology \cite{Sontag:2026xxg} ---
are all described by a chord action with a crossing matrix $\M_{ab}$ that
weights the intersection of two chords; the quantum-group structure and
deformations of the chord algebra have also been constructed
\cite{Berkooz:2022mfk,qaskey,Hosomichi:2025thm}, and its symmetry algebra has
been studied in \cite{lst}.  The multi-flavour constructions \cite{multi,GLM}
and the dynamics of the BBJM matrix \cite{probe} have been studied separately.
Finite-cutoff deformations \cite{Aguilar-Gutierrez:2026ogo,Aguilar-Gutierrez:2026qqe},
Krylov-based holography \cite{Fu:2025kkh,Ambrosini:2025hvo,Mahapatra:2026kje},
and folded out-of-time-order correlators \cite{Lykken:2026lef} are recent
extensions of the DSSYK framework.

What none of these studies isolates is \emph{which} property of $\M$ is
responsible.  Each either fixes one $\M$ or scans a parameter inside it; none isolates which property of $\M$ decides \emph{whether} a transition exists, \emph{where} it sits, or \emph{what kind} it is, and turns that property into a criterion.

\paragraph{Relation to the multi-field Liouville action.}  The action
\eqref{eq:S} is not new: for general $K$ species it is the multi-field
Liouville of \cite{twisted} (their Sec.~4; their Eq.~(4.2) is quoted there
from \cite{review}), obtained there from the multi-species chord generating
functional.  For $K=2$ the two-field case with self-intersection weight
$\alpha_{22}$ and deformation dimension $\Delta$ was expanded about the
undeformed ($\kappa_2=0$, $g_2=0$) saddle through $O(\kappa^2)$ and
$O(\kappa^4)$ in their Sec.~5; their Sec.~3 derives the single-field
twisted-time description of the IR.  In that comparison \(s=\Delta\) and
$\alpha_{22}=s^2x$, so their polarized condition $\alpha_{22}<\Delta^2$ is
the $x<1$ ray.  That analysis is perturbative and does not solve the
two-field saddle equations at finite $\kappa$ or discuss a phase diagram.
The question asked here is complementary: for which crossing matrices does a
second saddle exist at finite $\kappa$, where do the two saddles exchange
dominance, and what is the resulting phase diagram, including its endpoints
and $T=0$ limit?  In the notation of \cite{twisted}, this is the
finite-$\kappa$ saddle-level completion of the $\alpha_{22}<\Delta^2$
two-field sector beyond its $O(\kappa^2)$ and $O(\kappa^4)$ expansion.  The
signature theorem, the fold/cusp analysis, the exact $\alpha_{22}=0$ $T=0$
solution, the $x>0$ boundary layer, the finite-$q$ statement, and the
deep-branch rate identity are results of the present paper.

The central claim is that \emph{the crossing
matrix controls the chaos--integrability transition through its signature and
the fold geometry it induces}.
All statements below are at leading order in the $\lambda\to0$ saddle
expansion; Appendix~\ref{app:qfock} makes the finite-$q$ status of the exact
Q-Fock (mixed $q$-Gaussian) transfer operator precise.
For symmetric $\M$ with positive couplings the saddle equations follow from a
convex functional exactly when $\M$ is positive semidefinite, so all-ones, every symmetric
rank-one $\M$ and every block-diagonal $\M$ with semidefinite blocks are
trivial; a transition requires a negative eigenvalue, though the indefinite
cone exceeds the wedge.  The physics behind the criterion is a competition
between two ways of storing free energy.  A gas of chaotic chords has
$S_{\rm ch}\simeq-2\beta J+\pi^2/2$, linear in $\beta J$; a condensate of
commuting chords has $S_{\rm deep}\simeq-(\beta^2/2)\kappa_z^2$, quadratic in
$\beta$.  The two cross at $\kappac\propto(\beta J)^{-1/2}$, so the transition
is first order, and $\M$ decides whether the second form is available at all.
The other sign of the couplings breaks the potential rather than the kinetic
form, and then the failure takes a different shape in each case
(Appendix~\ref{sec:negative}).

\S\ref{sec:allones} asks whether a transition can exist at all, proves the
signature selection rule, and shows that the matrix, not its spectrum, is the
control parameter (\S\ref{sec:notspectrum}).  \S\ref{sec:x} asks what kind of transition it is:
a fold of the two-field Liouville action and its cusp.  \S\ref{sec:exact}
asks what happens at $T=0$: at $x=0$ the boundary is an exactly solvable
condensate, at $x>0$ it becomes a boundary layer.  \S\ref{sec:probes} asks
whether it is a finite-$q$ transition and what the transition does not
establish; \S\ref{sec:outlook} states what would change the picture.  The
other sign of the couplings, the length and flavour-number directions, and the
tilted potential are deferred to Appendix~\ref{sec:negative} and
Appendix~\ref{app:extra}.

The main results are:
\begin{enumerate}
\item \emph{Existence is a signature.}  For symmetric $\M$ with positive
couplings the saddle equations follow from a convex functional if and only if
$\M\succeq0$; the
exactly solvable classes are all-ones, symmetric rank one and block-diagonal
with semidefinite blocks, and each is a knife edge
(\S\ref{sec:allones}, Table~\ref{tab:classification}).
\item \emph{The other sign has three outcomes.}  For a single species, a
negative coupling removes the real saddle above
$\sqrt{|\kappa^2|}\beta/2=0.6627$.  Two competing exponentials give a tower of
$O(\beta)$ high-index saddles; the non-Hermitian all-ones model collapses, and
its saddle becomes complex at $\gamma>1$ and above the fold in $\beta$
(Appendix~\ref{sec:negative}).
\item \emph{The line is a fold.}  For the family
$\M=\bigl(\begin{smallmatrix}1&s\\ s&s^2x\end{smallmatrix}\bigr)$ the
first-order line ends at $x_*=0.2155\pm0.002$ ($\beta J=50$), where the jump
vanishes as $\sqrt{x_*-x}$, and at $s_c=0.559\pm0.005$; the published BBJM
line is reproduced over its whole plotted range to $0.45\%$ on average, $1.4\%$ at
worst (\S\ref{sec:x}).
\item \emph{The endpoint changes kind at $x=0$, and its position is measured
for $x>0$.}  At $x=0$ and $s=1$ the low-temperature limit is exact, with
$\kappac=\sqrt{27/(8\beta J)}$ and latent heat $Q=\frac43J$ (in units of
$\lambda$, \S\ref{sec:thermo}); for $0<x<x_\infty$ (with $s=1$, where
$x_\infty=0.38\pm0.02$ is the $T=0$ closure point) the
condensate becomes a boundary layer, the $T=0$ endpoint moves to a finite
$\kappac^\infty$, and the transition stays first order with a jump that grows
logarithmically.  The endpoint itself is determined directly at five
polarizations, $\kappac^\infty=0.070$--$0.132$, and it is non-monotonic at
the $1$--$2\sigma$ level, with a maximum near $x\simeq0.10$--$0.12$
(\S\ref{sec:exact}).
\item \emph{At $x=0$ the transition is visible outside the free energy.}  The
chord-number growth exponent changes from $(1,2)$ at $x=0$ to $(1,1)$ at
$x>0$, and the cylinder
phase is the same chord gas in a tilted potential (\S\ref{sec:outlook} and
Appendix~\ref{sec:tilt}); at $x>0$ the two phases share the growth exponent, so
there the transition is established thermodynamically and not as a change of
scrambling.  At $s=1$, the late-time rate on the deep branch at $x>0$ is fixed by
the energy first integral, to leading order, to \(c=2\sqrt{\langle N\rangle/x}\)
\eqref{eq:rateidentity}, up to a tiny residual; the enhanced rate is therefore
not a Lyapunov exponent.
\end{enumerate}
The signature of $\M$ decides whether a transition can exist, its negative
directions and the couplings decide where, and the diagonal entry of $\M$
decides what kind it is.

\begin{figure}[t]
\centering
\includegraphics[width=0.95\textwidth]{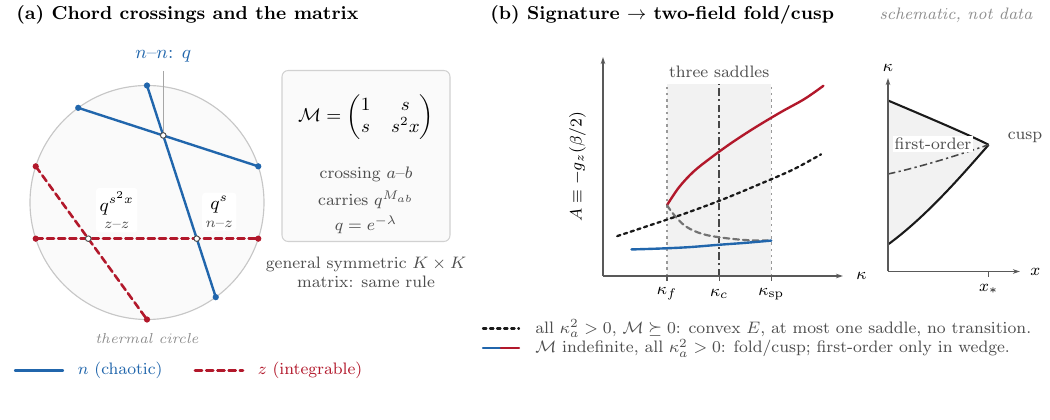}
\caption{Crossing rules and the signature selection rule (schematic).
(a) Two species on the thermal circle: chaotic chords $n$ (solid blue) and
integrable chords $z$ (dashed red). Each crossing of species $a$ and $b$
carries the weight $q^{M_{ab}}$ with $q=e^{-\lambda}$; for the two-species
family $\M=\bigl(\begin{smallmatrix}1&s\\ s&s^2x\end{smallmatrix}\bigr)$
the $n$--$n$, $n$--$z$ and $z$--$z$ crossings therefore weigh $q$, $q^s$ and
$q^{s^2x}$ (a general symmetric $K\times K$ crossing matrix obeys the same
rule). (b) What the signature of $\M$ and the sign of the couplings
$\kappa_a^2$ decide (Table~\ref{tab:classification}). With all
$\kappa_a^2>0$, $\M\succeq0$ makes the Liouville functional $E$
\eqref{eq:convexaction} convex, so there is at most one saddle and no
transition (black short-dashed, single-valued); an indefinite $\M$ gives the two-field
fold of \S\ref{sec:x} (red solid: deep branch; blue solid: chaotic branch;
gray dashed: shallow branch); in that case there are three saddles in the
shaded window between the folds $\kappa_f$ and $\kappa_{\rm sp}$, coexistence
at $\kappa_c$, and a first-order line only inside the wedge, ending at the
cusp $x_*$ (right). Signed couplings (some $\kappa_a^2<0$) make the potential
non-convex and give a fold, a tower or a complex saddle; no first-order line
appears in the cases computed, and in those cases a first-order line
requires both an indefinite $\M$ and positive couplings. Both panels are
schematic, not data: panel (b) carries no numerical values, and the measured
folds and endpoints are shown in Figs.~\ref{fig:kcx} and \ref{fig:actions}.}
\label{fig:modelmap}
\end{figure}

\section{When can a transition exist? The signature selection rule}\label{sec:allones}

A crossing matrix that is positive semidefinite admits at most one saddle,
and one saddle cannot have a transition.  That is the whole of the existence
theorem, and it is one reason, not several: for symmetric $\M$ with positive
couplings the saddle equations follow from a convex functional
exactly when $\M$ is positive semidefinite (\S\ref{sec:convex}), which makes
the all-ones, symmetric rank-one, and semidefinite block-diagonal families
trivial.  What a transition requires is the opposite of convexity: a negative
eigenvalue of $\M$.  Both facts are exact.  The exactly solvable reductions are also isolated: a
first-order variation of $\M$ away from one of them changes the on-shell action
at first order (Appendix~\ref{sec:knife}), so none of these families contains an open set; how
far one can move before the collapse is lost is then a finite-distance
statement (Appendix~\ref{sec:knife} and Appendix~\ref{app:rankone}).
Fig.~\ref{fig:modelmap} summarises the crossing rules and the signature logic
used below.

\subsection{The action is a multi-field Liouville}
\label{sec:model}

Throughout the paper we set the SYK coupling to $J=1$; $\beta J$ is the
dimensionless inverse temperature and $u=\beta J\kappa^2$ is the scaling
variable of the low-temperature limit.  We measure the Euclidean action in
units of $\lambda$, so that the chord path integral of \eqref{eq:S} is written
$Z=e^{-S}$; restoring $\lambda$, the weight is $e^{-S/\lambda}$ (this is the
normalization of the companion paper \cite{multi}).  All phase-diagram
statements below are leading-order statements in the $\lambda\to0$ saddle
expansion; Appendix~\ref{app:qfock} settles the finite-$q$ status of the exact
transfer operator.

The single-field equation $g''=2J^2\kappa^2e^g$ is the Liouville equation,
whose classical and quantum theory is standard
\cite{Seiberg:1990eb,Dorn:1994xn,Teschner:1995yf,Zamolodchikov:1995aa}; a
collective-field derivation of this Liouville form from SYK has recently been
given in \cite{Blommaert:2025eps}.  The multi-species chord action \cite{BBJM} is the same multi-field
Liouville that \cite{twisted} obtains from multi-species deformations of the
chord generating functional (their Sec.~4; the Introduction states the
relation to the finite-$\kappa$ analysis below):
\begin{equation}
S[n]=\frac14\int_{\tau_1<\tau_3<\tau_2<\tau_4}\!\!\!\!\sum_{a,b}\M_{ab}\,n_a n_b
+\frac12\int\!\!\int\sum_a n_a\Big[\ln\frac{n_a}{\kappa_a^2J^2}-1\Big],
\label{eq:S}
\end{equation}
with collective fields $g_a$ defined by $n_a=-\tfrac12\partial_1\partial_2 g_a$
and equations of motion
\begin{equation}
\partial_\tau^2 g_a=2J^2\kappa_a^2\exp\Big[\sum_b \M_{ab}g_b\Big],
\qquad g_a(0)=g_a(\beta)=0 .
\label{eq:eom}
\end{equation}
For two species \eqref{eq:S} is the general action of \cite{BBJM} (their
Sec.~6), with independent intersection weights $l_{nz}=\M_{nz}$ and
$l_{zz}=\M_{zz}$.  For the family
$\M=\bigl(\begin{smallmatrix}1&s\\ s&s^2x\end{smallmatrix}\bigr)$ of
\S\ref{sec:x} this reads $l_{nz}=s$ and $l_{zz}=s^2x$, so the Berkooz--Brukner--Jia--Mamroud (BBJM) matrix is
the line $s=1$; $(s,x)$ and $(l_{nz},l_{zz})$ carry the same information but
are not equal off that line.  Only the action parameters enter the saddle
equations.  The microscopic normalization of $x$ is the one of
\S\ref{sec:realize}, $x=\tfrac34\bigl(1-c_{\vec\alpha}\bigr)$ in terms of the
self-intersection factor $c_{\vec\alpha}$ of that section.  At $s=1$ this gives
$l_{zz}=\M_{zz}=x$, so the two parametrisations coincide there and differ off
that line by the factor $s^2$.  The action normalization used here is the one of the
companion paper \cite{multi}.  The quantity the chord rules compute is the
\emph{annealed} average $\langle Z\rangle$ over the disorder, not
$\langle\ln Z\rangle$.  At leading order in $1/N$ the two agree: the average
factorises, $\langle Z^n\rangle=\langle Z\rangle^n\bigl(1+O(1/N)\bigr)$, so
the free-energy density is self-averaging, and every statement below is at
that order.

\paragraph{Which parameters are physical.}  In a Hermitian realisation the
couplings are squares, $\kappa_a^2\ge0$, and the crossing matrix is symmetric
with non-negative entries: the contraction rules give
$\M_{ab}=s_as_bf_{ab}$ with $s_a>0$ and $f_{ab}\ge0$.  Neither restriction
removes the transition.  The BBJM matrix
$\bigl(\begin{smallmatrix}1&1\\1&0\end{smallmatrix}\bigr)$ has non-negative
entries and a negative eigenvalue, the zero entry $\M_{zz}=0$ being a vanishing
self-crossing and not a negative one; the realized family has $s=p_z/p>0$ and $x\in[0,1]$, the
latter being the range of $\tfrac32(1-\sum_i\alpha_i^2)$ over probabilities.
A negative $\kappa_a^2$ requires an imaginary coupling $\nu_a$ in
$H=\sum_a\nu_aH_a$, and occurs here only in the non-Hermitian all-ones
construction of \S\ref{sec:nonsym}, where the collapse reduces it to one
species with either sign of $\kappa_{\rm eff}^2$.  Away from all-ones the
mixed-sign examples of Appendix~\ref{sec:negative} and Appendix~\ref{app:rankone}
solve the continued saddle equations and are not microscopic phases.  What the
transition needs is a negative eigenvalue of $\M$ --- a property of a matrix
with non-negative entries, not a negative parameter.

\paragraph{Notation.}  Throughout $\M$ is the crossing matrix and
$\kappa_a^2$ the squared couplings, with $n$ the chaotic and $z$ the
integrable species.  The saddle-nodes are $\kappa_f$ (birth of the broken
branch) and $\kappa_{\rm sp}$ (death of the chaotic one); $\kappac$ is the
coexistence coupling and $\kappac^\infty$ its $T=0$ limit.  The order
parameter is the amplitude $A\equiv-g_z(\beta/2)$ and $\Delta A$ its jump
across the line; $\mathcal A$ is the curvature of $L(\kappa,x)+2$ at its zero
(\S\ref{sec:x0T}), and $\Gamma$ the Liouville field $\Gamma\equiv g_n-\xi$ of
\S\ref{sec:exact0}.  $L(\kappa,x)$ is the $\beta$-independent part of the
broken action, $\mathcal F$ the bulk density that integrates to it, and
$\mathcal W$ the Wronskian of the defect problem (\S\ref{sec:defect}).  $S$
is the action and $S_{\rm th}$ the thermodynamic entropy; $f(u)$ is the
exact double-scaling action of \S\ref{sec:exact0} and $c(u)$ its $O(1)$
constant, while $(a_0,a_1,a_2)$ are the coefficients of the $\kappac(\beta J)$
fit.

\subsection{All-ones matrices collapse onto one species}
\label{sec:allones2}

\begin{quote}
\textbf{Collapse theorem.} If $\M_{ab}=1$ for all $a,b$, then with
$G\equiv\sum_b g_b$ and $\kappa_{\rm eff}^2\equiv\sum_a\kappa_a^2$,
\begin{equation}
g_a=\frac{\kappa_a^2}{\kappa_{\rm eff}^2}\,G,\qquad
G''=2J^2\kappa_{\rm eff}^2\,e^{G},
\end{equation}
and $S_{\rm on}=\frac{\beta}{4}\int d\tau\,\kappa_{\rm eff}^2 e^{G}(G-2)$,
i.e.\ exactly the single-species DSSYK action.
\end{quote}

\noindent\emph{Proof.} Substituting $g_a=(\kappa_a^2/\kappa_{\rm eff}^2)G$
into \eqref{eq:eom} gives the stated $G$ equation; in \eqref{eq:S} the
combination $G_a\equiv\sum_b\M_{ab}g_b=G$ is independent of $a$, so the sum
over $a$ factors out $\kappa_{\rm eff}^2$. \hfill$\square$

The identity is checked numerically in Appendix~\ref{app:checks}, including an
independent single-species solver and the field ratios.  It also holds one level
deeper, at the chord-diagram moments themselves: for all-ones the sums
$\langle0,0|H^{2k}|0,0\rangle$ coincide with the single-species ones exactly,
for $k\le4$ and for any split of the couplings between the two species.

\paragraph{Corollary.}  If $H_1,H_2$ are independent Gaussian $p$-body
tensors of the same length, $H=\cos\theta\,H_1+\sin\theta\,H_2$ is again a
Gaussian $p$-body tensor of unit variance, so its thermodynamics is that of a
single species at $\kappa_{\rm eff}=1$: the chord gas cannot distinguish
them.

\subsection{Convexity: the criterion is the signature}
\label{sec:convex}

\paragraph{The rank-one edge.}  For the family of \S\ref{sec:x} the line
$x=1$ is $\M_{ab}=s_as_b$ with $s_a=(1,s)$: rank one, but not all-ones.  BBJM
identify this line with an interpolation between two SYK models of different
lengths \cite{BBJM,anninos} and report that it has no first-order line; at $s=1$ it is
the all-ones point of the theorem.  At the temperatures scanned the wedge
lies entirely below $x_*\le0.333$; at $T=0$ it extends to
$x_\infty\approx0.38$, still well below $x=1$.  The two statements therefore
never compete; what the
theorem adds is the exact reduction at $s=1$, with
$\kappa_{\rm eff}^2=\sum_a\kappa_a^2$ and the field ratio
$g_a\propto\kappa_a^2$.

\paragraph{The rank-one theorem.}  The collapse and the rank-one edge are the
two visible ends of one statement: with positive couplings a symmetric
rank-one $\M$ has a \emph{unique} saddle, so it admits no transition at all.  Write $\M=uu^T$; then
$\sum_b\M_{ab}g_b=u_aS$ with $S\equiv\sum_bu_bg_b$, and $S$ satisfies the
single equation
\begin{equation}
S''=f(S),\qquad f(S)\equiv2J^2\sum_a u_a\kappa_a^2\,e^{u_aS},
\qquad S(0)=S(\beta)=0 .
\label{eq:rank1thm}
\end{equation}
For positive couplings $f'=2J^2\sum_au_a^2\kappa_a^2e^{u_aS}\ge0$.  If two
solutions existed their difference $w$ would obey $w''=c\,w$ with $c\ge0$ and
$w(0)=w(\beta)=0$; multiplying by $w$ and integrating by parts gives
$-\int(w')^2=\int c\,w^2\ge0$, so $w'\equiv0$ and $w\equiv0$; the details are
in the proof of Appendix~\ref{app:identities}.  The argument uses only
$v_au_a\kappa_a^2\ge0$, so it also covers a non-symmetric rank-one $\M=uv^T$
with $v_au_a\ge0$; when that sign condition fails, uniqueness fails --- a
non-symmetric $\M$ with $u_av_a<0$ and a symmetric $\M$ with one negative
coupling each give four saddles instead of one
(Appendix~\ref{app:rankone}).  The all-ones matrix is $u_a=1$, where
\eqref{eq:rank1thm} is the single-species equation of the collapse theorem; the
rank-one edge is $u_a=s_a$, so the absence of a transition on that line is a
corollary rather than an observation.

\paragraph{The convexity theorem.}  The uniqueness statements are corollaries of
one convexity property, and that property --- the signature of $\M$ --- is what
the rank was standing in for.  For symmetric $\M$ the saddle equations \eqref{eq:eom} are the
Euler--Lagrange equations of
\begin{equation}
E[g]\equiv\int_0^\beta\!d\tau\left[\frac18\,g'^{T}\M g'
+\frac12 J^2\sum_a\kappa_a^2\,e^{(Mg)_a}\right]:
\label{eq:convexaction}
\end{equation}
varying \eqref{eq:convexaction} gives
$(Mg'')_a=2J^2\sum_b\M_{ab}\kappa_b^2e^{(Mg)_b}$, which is \eqref{eq:eom} multiplied by $\M$ (and is
equivalent to \eqref{eq:eom} when $\M$ is invertible).  $E$ is the Liouville functional, not the chord action:
on shell $E=-F$, with $F$ the annealed free energy, so a saddle is a critical
point of $E$ and the dominant one is the largest $E$.  What the argument below
uses is only that a \emph{strictly} convex functional has at most one critical
point; when the convexity is not strict ($\M$ singular, e.g.\ rank one), the
argument of Appendix~\ref{app:identities} continues past the degenerate
direction --- $\M w=0$ reduces the two saddles to the same linear problem,
which is unique by two quadratures.  It does not assert that the saddles
minimize $E$, and the stability counts of \S\ref{sec:scurve} are those of the
free energy $F$ (the finite-index counts of Appendix~\ref{app:rankone} refer
to the Liouville functional in the continued negative-coupling problem, where
$E$ is the relevant object).  For
$\kappa_a^2>0$ the potential is a convex function of $\M g$, whatever $\M$ is;
all the non-convexity sits in the kinetic form $g'^{T}\M g'$.  Hence:
\begin{quote}
\textbf{Convexity theorem.}  Let $\M$ be symmetric and $\kappa_a^2>0$.  If
$\M\succeq0$ the saddle equations \eqref{eq:eom} have at most one solution.  If
$\M$ has a negative eigenvalue, the second variation of \eqref{eq:convexaction}
is negative at every field configuration, along directions of arbitrarily high
frequency, so $E$ has no local minimum.
\end{quote}
The proof is in Appendix~\ref{app:identities}.  In one line: for $\M\succeq0$
the functional is convex, and every saddle is a critical point and hence a
global minimizer of $E$; the second
variation along $w=g_1-g_2$ is a sum of two non-negative terms, so $\M w=0$,
and the two saddles then obey the same linear problem.  For the second part
take $w=v\sin(k\tau)$ with $\M v=\lambda_-v$, $\lambda_-<0$: the kinetic term
is $\frac14\lambda_-\int w'^2$, which goes to $-\infty$ like $-k^2$ while the
potential term stays bounded.  A multi-seed census on fourteen random
positive-semidefinite matrices at two temperatures --- up to four species and
every rank --- returns exactly one saddle in each of the twenty-eight cases, the census of
Appendix~\ref{app:checks}.

Three consequences follow.
(i) \emph{The exactly solvable reductions form one family.}  Every symmetric rank-one $\M$ is
positive semidefinite, so the rank-one theorem is a corollary; the all-ones
matrix is the degenerate case $u_a=1$; and a block-diagonal $\M$ is trivial as
soon as every block is positive semidefinite, whatever its rank
(\S\ref{sec:blockdiag}).
(ii) \emph{A transition needs a negative eigenvalue.}  This is stronger than
the rank condition.  Every \emph{symmetric} matrix we consider has $\M_{00}>0$
and hence a positive eigenvalue; one that also has a negative eigenvalue is indefinite and
of rank at least two.  But rank two does not imply indefiniteness --- that is
exactly the positive-semidefinite case just reduced.
(iii) \emph{Indefiniteness is not sufficient.}  The indefinite cone is where a
transition can live; whether it does is quantitative, and the wedge of
\S\ref{sec:x} is the answer for the two-species family.  In spectral language
the boundary is a lower bound on $|\lambda_-|$ (Appendix~\ref{sec:length}).

\paragraph{Self-crossing criterion.}  For the off-diagonal-uniform family
$\M_{ab}=1$ ($a\ne b$), $\M_{aa}=x_a$ one has
$\M=\mathbf 1\mathbf 1^T+\mathrm{diag}(x_a-1)$.  If every $x_a\ge1$ both terms
are positive semidefinite, so $\M\succeq0$ and no negative eigenvalue exists:
a negative eigenvalue \emph{requires} some $x_a<1$.  The converse fails, and
the exact criterion is Sylvester's --- $\M\succeq0$ if and only if every
principal minor is non-negative.  For two species
$\det\M=x_1x_2-1$, so $(x_1,x_2)=(0.5,3)$ is positive definite although
$\min_a x_a<1$; for three, $(0.5,3,3)$ is positive semidefinite but singular
($\det=0$, all proper principal minors positive).  When all $x_a$ equal $x$ the eigenvalues are $x-1$ (multiplicity
$d-1$) and $x+(d-1)$, so the criterion is exactly $x<1$.  The family of
\S\ref{sec:x} is
$\M=\bigl(\begin{smallmatrix}1&s\\ s&s^2x\end{smallmatrix}\bigr)$, whose
determinant $s^2(x-1)$ vanishes at $x=1$ for every $s$: it has a negative eigenvalue exactly when $x<1$, that is when $s^2x<s^2$ --- the self-crossing of the
$z$ sector must be weaker than the square of the cross weight.  The
multi-flavour matrix has $\min_a x_a=0<1$.  What a transition requires is
therefore a new crossing --- a self-crossing weaker than the crossing it has
to compete with --- and not a new species.  For the two-species family the
measured wedge, $x<x_*=0.2155$, lies far inside the indefinite cone; the gap
between the two is the content of (iii).

\paragraph{What the lengths cannot do.}  For the realized form
$\M_{ab}=s_as_bf_{ab}$ write $\M=DfD$ with $D=\mathrm{diag}(s_a)>0$.
Sylvester's law of inertia then gives $\mathrm{inertia}(\M)=\mathrm{inertia}(f)$:
the chord-length ratios cannot change the signature, so they cannot create or
destroy the necessary condition for a transition.  They change only the
magnitude of the negative eigenvalue, and with it the position of the wedge ---
which is why $x_*(s)$ moves with $s$ while the criterion $x<1$ does not
(Appendix~\ref{sec:length}).  The lengths price the directions; they do not decide the
sign.

\paragraph{Two fields: where the fold lives.}  A rank-two positive-semidefinite
matrix is a sum of two rank-one pieces, $\M=u_1u_1^T+u_2u_2^T$, and it is
trivial by (i) however the two pieces are oriented.  Reducing it shows what
that means mechanically.  Write $\M=UU^T$ with $U=(u_1,u_2)$ and
$S\equiv U^Tg\in\mathbb{R}^2$.  Then $(Mg)_a=u_a\cdot S$, with $u_a$ the $a$-th
row of $U$, and \eqref{eq:eom} becomes the two-field gradient system
\begin{equation}
S_i''=2J^2\sum_a\kappa_a^2\,e^{u_a\cdot S}\,u_{ai}
=\partial_iW(S),\qquad
W(S)\equiv2J^2\sum_a\kappa_a^2\,e^{u_a\cdot S},
\label{eq:twofield}
\end{equation}
with each $g_a$ recovered from $g_a''=2J^2\kappa_a^2e^{u_a\cdot S}$.  In these
variables (the two-field system \eqref{eq:twofield}) the action \eqref{eq:convexaction} is
\begin{equation}
E=\int_0^\beta\!d\tau\left[\frac18\,|S'|^2+\frac14 W(S)\right],
\label{eq:twofieldaction}
\end{equation}
a mechanical system with \emph{positive} kinetic energy and a strictly convex
potential, since $\nabla^2W=2J^2\sum_a\kappa_a^2e^{u_a\cdot S}u_au_a^T\succ0$
when $U$ has rank two.  Such a system has one solution: a convex potential is a
bowl with no barrier to cross, so there is no second branch to cross it to and
no fold.  Keeping the two pieces but flipping the sign of one,
$\M=u_1u_1^T-u_2u_2^T$, and defining $S=(u_1\cdot g,-u_2\cdot g)$, changes only
the sign of $|S_2'|^2$ in \eqref{eq:twofieldaction}; the kinetic form becomes
indefinite, the reduced
system is a saddle rather than a bowl, and a second branch becomes possible.
Every rank-two symmetric $\M$ with signature $(1,1)$ has this form,
$\M=\lambda_+v_+v_+^T+\lambda_-v_-v_-^T$ with $\lambda_+>0>\lambda_-$, and the
BBJM matrix is the case that realizes it: the S-curve of Fig.~\ref{fig:actions}
is the fold structure of this indefinite two-field problem.  Rank two is therefore not enough, but the reason is not that rank is the wrong count of degrees of freedom: rank
counts them, and the fold is decided by their signs.  The criterion is the
inertia of $\M$; the rank is a corollary of it.

\paragraph{What $\M$ controls, in equations.}  Three exact statements about
\eqref{eq:eom} are collected in
Appendix~\ref{app:identities}.  The rank of $\M$ fixes how many of the coupled
equations are independent: rank one reduces to a single scalar equation with a
unique solution (the theorem above), full rank admits no reduction.  For symmetric $\M$ --- which includes every microscopically
realisable one --- there is an exact energy integral, and the virial identity
reduces the on-shell action to the initial slopes and a single kinetic
integral.  We use the last of these in
\S\ref{sec:x0T} to exhibit $L(\kappa,x)$ independently of the bulk quadrature.

\subsection{Block-diagonal matrices factorise}\label{sec:blockdiag}

If $\M$ is block diagonal, $\M_{ab}=0$ whenever $a,b$ lie in different blocks,
the action \eqref{eq:S} has no cross-block term and \eqref{eq:eom} decouples
block by block.  The partition function is then a product,
$Z=\prod_{\rm blocks}Z_{\rm block}(\kappa_{\rm block})$, and the on-shell
action is additive,
\begin{equation}
S_{\rm on}(\{\kappa_a\})=\sum_{\rm blocks}S_{\rm block}(\kappa_{\rm block}).
\label{eq:add}
\end{equation}
The additivity \eqref{eq:add} means that each block is a smaller model of the
same kind: a single species is DSSYK, a
positive-semidefinite block has at most one saddle by the convexity theorem
whatever its rank, and only an indefinite block is a genuine multi-species
problem that can carry the transition of \S\ref{sec:x}.  What the
factorization removes is the coupling between the blocks, not the physics
inside one: a block-diagonal $\M$ is transition-free whenever every one of its
blocks is, and any transition it has is a transition of a single indefinite
block.  The counterexample of Appendix~\ref{app:checks} --- a block-diagonal
matrix with an indefinite BBJM block and a decoupled spectator --- is exactly
that case.

\paragraph{Numerical check.} At $\beta J=40$, $\M=\mathrm{diag}(1,1)$, the
four coupling pairs $(\kappa_1^2,\kappa_2^2)=(0.6,0.3)$, $(0.6,0.1)$, $(0.3,0.5)$, $(0.1,0.1)$ give
$S(\kappa_1,\kappa_2)=S(\kappa_1,0)+S(0,\kappa_2)$ to four decimals
($-96.629$, $-78.372$, $-91.256$, $-42.079$); see Appendix~\ref{app:checks}.

\subsection{The classification of what a crossing matrix can do}
\label{sec:classification}

Two properties decide the outcome, and neither alone is enough.  The signature
of $\M$ decides whether the kinetic form is convex; the sign of the couplings
decides whether the potential is convex as well.  Their four combinations are
the rows and columns of Table~\ref{tab:classification}.
\begin{table}[H]
\centering
\footnotesize
\begin{tabular}{p{0.13\textwidth}p{0.37\textwidth}p{0.37\textwidth}}
\toprule
 & all $\kappa_a^2>0$ & some $\kappa_a^2<0$\\
\midrule
$\M\succeq0$ & at most one saddle: no transition
(convex action, \S\ref{sec:convex}) & non-convex potential: exact collapse
if the rows of $\M$ are equal (real or complex saddle, \S\ref{sec:nonsym});
otherwise a fold or a tower (\S\ref{sec:negsingle}, \S\ref{sec:tower})\\
$\M$ indefinite & the only cell that carries a first-order line, and only
inside the wedge (\S\ref{sec:x}) & fold, tower, or no real saddle; no
first-order line in the cases computed (Appendix~\ref{sec:negative})\\
\bottomrule
\end{tabular}
\caption{What the signature and the sign of the couplings decide.  In the
cases computed, a first-order transition needs both an indefinite $\M$ and
positive couplings.
The exactly solvable trivial classes --- all-ones, symmetric rank one, and
block-diagonal with semidefinite blocks --- are the positive-semidefinite row
at positive couplings.  Uniform crossings are rank one, so they can produce a
tower only in the signed column.}
\label{tab:classification}
\end{table}

The upper-left entry is the convexity theorem: positive couplings make the
potential convex, so a positive-semidefinite $\M$ is trivial, and its exactly
solvable members are the all-ones collapse, the rank-one theorem and the
block-diagonal factorization.  The lower-left entry is where the phase diagram
lives: an indefinite $\M$ makes the kinetic form indefinite, the reduced
problem is a two-field fold, and the line exists only where the fold is wide
enough.  That a negative eigenvalue is necessary and not sufficient is the
content of Appendix~\ref{sec:length}.

The signed column is different in kind.  The potential itself is not convex, so
the saddle equations change character: a single negative coupling gives a fold
beyond which there is no real saddle (\S\ref{sec:negsingle}), and two
exponentials of opposite sign give a well whose Dirichlet problem has
$O(\beta)$ oscillatory solutions (\S\ref{sec:tower}).  The all-ones structure
is the exception, because the collapse happens before the sign matters: the
collapsed coupling $\kappa_{\rm eff}^2$ can be negative, and the saddle then
moves into the complex plane (\S\ref{sec:nonsym}).

Uniform crossings occupy a special place here.  $\M_{ab}=s_as_b$ is rank one,
hence positive semidefinite at positive couplings, and a single scalar
equation at signed couplings; that is why the tower is a rank-one phenomenon
while the first-order line is not.  What the table does not contain is a
criterion for the indefinite cone finer than the wedge of Appendix~\ref{sec:length}.
That is the quantitative gap: the spectral reading of Appendix~\ref{sec:length} locates the boundary, while the diagonal-entry criterion of
\S\ref{sec:exact0} decides the kind of the broken phase (condensate or boundary layer).

\subsection{The matrix, not its spectrum}\label{sec:notspectrum}

The object that matters is $\M$ itself, not its spectrum.  For a $2\times2$ matrix the
all-ones matrix and $\mathrm{diag}(2,0)$ have the same spectrum $\{0,2\}$, yet
the collapse theorem and the factorization give
$\kappa_{\rm eff}^2=\sum_a\kappa_a^2$ for the first
and $2\kappa_n^2$ for the second --- at $\beta J=50$, $\kappa=0.3$ that is
$\kappa_{\rm eff}^2=1$ against $1.82$, and the actions are $S/\beta J=-1.905$
against $-3.551$.  The latter splits as $-1.301$ from the $n$-block and $-2.25$
from the decoupled $z$ parabola.  No spectral functional reproduces the phase diagram: the
object that matters is the pair $(\M,\kappa_a^2)$, how the couplings project
onto the structure of $\M$.  That is why the solvable classes are worth isolating rather than being points of a spectral family.  Appendix~\ref{app:rankone} turns this into a
sharp test: two crossing matrices with \emph{identical} spectra and the same
couplings whose first-order lines sit at $\kappac=0.34$ and $0.94$.

\section{What kind of transition is it? A fold and its cusp}\label{sec:x}

The two theorems settle whether a transition can exist; they do not say where
it is.  For a microscopically realized family the position is fixed by the
folds of the solution set, and it is computable to a fraction of a percent.
That family is what this section constructs and scans.  In the scans of
this section we take $\kappa_n^2=1-\kappa^2$ and $\kappa_z^2=\kappa^2$, so
$\kappa$ is the coupling of the integrable ($z$) sector; unless stated
otherwise (the length direction of Appendix~\ref{sec:length}) we also set $s=1$, and
the exact low-temperature solution of \S\ref{sec:exact0} is derived on this
polarization ray.

\subsection{The family is realized by explicit operators}
\label{sec:realize}

\paragraph{Microscopic realisation of $x$.}  The family is not a formal device:
$x$ is realized by the polarized operators of \cite{BBJM} (their
Appendix~B.2), used
here in the Pauli (persistent-current) realisation of the DSSYK universality
class, and $s$ by the chord-length ratio (Sec.~6.1 of \cite{BBJM}, where the
explicit example takes $l_{nz}=6$; the short side, $s<1$, is the direction
scanned here).  The second sector is a polarized copy of the first.
The contraction rules fix the crossing weights: for a polarized operator whose
Pauli-string direction is drawn site by site with probabilities
$\alpha_1,\alpha_2,\alpha_3$, the self-crossing weight is reduced by a
single-site factor, while the cross weight with a chaotic chord is unchanged.
With $p_z=p$
\begin{equation}
x=\tfrac32\Bigl(1-\sum_{i=1}^3\alpha_i^2\Bigr).
\label{eq:xpol}
\end{equation}
\footnote{In the notation of \cite{BBJM} the self-intersection factor is
$c_{\vec\alpha}=2\sum_i\alpha_i^2-1$; the two parametrizations differ only by
the normalization that sets $x=0$ for the commuting operator and $x=1$ for the
chaotic one.  The variance is $\frac{4}{3}p^2/N$ rather than $2p^2/N$; no
leading-order result depends on it, since the phase diagram is
$\lambda$-independent with $\lambda\equiv2p^2/N$.  The one-loop corrections
referred to in \S\ref{sec:outlook} are $O(\lambda)$ and the Ginzburg width of
the endpoint is $O(\lambda^{1/2})$, so the endpoint location is a leading-order
statement whenever $\lambda\ll1$.  The same contraction rules
give $\M_{cP}=1$ (mixed crossings unchanged) and, for an integrable sector of
length $sp$, $\M_{cI}=s$ and $\M_{II}=0$.}
Thus $x=0$ is a purely commuting (integrable) operator and $x=1$ is a fully
chaotic one, and $x$ measures how far the second sector has been depolarised.
The Majorana multi-flavour model obeys the same contraction rules, but we do
not construct the polarized operator there.

The scan below is therefore a scan over a microscopically realized family, and
the endpoint $x_*\simeq0.2155$ found below is the statement that the
first-order line requires the integrable sector to be more than roughly $86\%$
polarized ($\sum_i\alpha_i^2>1-2x_*/3$).  The same rules give the general
two-species family
$\M=\bigl(\begin{smallmatrix}1&s\\s&s^2x\end{smallmatrix}\bigr)$, with $s=p_z/p$
a second, independent knob, which we return to in Appendix~\ref{sec:length}.

The low-temperature endpoints of \S\ref{sec:x0end} read the same way in the
microscopic variable of the footnote,
$c_{\vec\alpha}=2\sum_i\alpha_i^2-1=1-\tfrac43x$: the five measured
polarizations span $c_{\vec\alpha}=0.97$--$0.73$, the maximum
($\kappac^\infty=0.132$ at $x=0.10$, with the turn near $x\simeq0.11$) sits at
$c_{\vec\alpha}\approx0.85$--$0.87$, and the closure of the window at
$x_\infty=0.38\pm0.02$ (range $0.36$--$0.40$) corresponds to
$c_{\vec\alpha}=0.52$--$0.47$.
The transition therefore requires the second sector to stay substantially
polarized: at $T=0$ it survives only while $c_{\vec\alpha}\gtrsim0.47$, and the
non-monotonicity of the boundary is a statement about how the cost of
polarising the deep branch saturates as $c_{\vec\alpha}$ falls --- a
statement that can be tested by the criterion of \S\ref{sec:x0end}.

At fixed $(\beta,x)$ the solution set is discrete.  Its two stable members
are the \emph{chaotic} saddle ($|g_z|\lesssim1$) and the \emph{deep} broken
saddle (the quasi-integrable phase of \cite{BBJM}), in which one species
carries a uniform chord density while the other is
exponentially depleted; $|g_z|$ is of order ten to a few hundred, falling to a
few near the endpoint.  Between them lies a \emph{shallow} broken saddle with
one negative fluctuation mode, never the global minimum.  The transition coupling $\kappac$ is where the actions of the
two stable saddles are equal.  Comparing the two lowest actions does not locate
it once the branches approach each other --- the difference is non-negative by
construction, and near the endpoint the window is narrower than any
affordable scan.  The fold construction below avoids both problems; the
collocation algorithm is Appendix~\ref{app:algo}.

\subsection{The broken phase is a condensate}
\label{sec:anatomy}

Equations \eqref{eq:eom} do not admit a closed-form reduction for a general
$\M$, but the broken branch has a simple structure that explains the location of the transition and
its temperature dependence.  In that branch $g_z=\mathcal O(20$--$250)$, so
$\exp(g_z)$ is negligible except in a boundary layer at $\tau=0$.  (Those
numbers are at $x=0$.)  The first
of \eqref{eq:eom} then reduces in the bulk to $g_n''=0$, and with
$g_n(0)=0$, $g_n'(\beta/2)=0$,
\begin{equation}
g_n(\tau)=\varphi\qquad(\tau\ \text{outside the layer}),
\end{equation}
which the solutions reproduce to four digits ($\varphi=-0.106$ at
$\beta J=50$, $\kappa=0.3$, constant over $2<\tau<25$).  The second equation
becomes a \emph{single-species} DSSYK equation,
\begin{equation}
g_z''=2J^2\kappa_z^2\,e^{s\varphi}\exp(s^2x\,g_z),
\label{eq:cond}
\end{equation}
whose solution is the DSSYK profile with effective coupling
$\hat\kappa^2=\kappa_z^2s^2x\,e^{s\varphi}$.  Physically
$n_z=\kappa_z^2e^{s\varphi}$ is a \emph{uniform density of commuting chords} --
a condensate --- while the chaotic chord density is exponentially suppressed.
The broken phase is therefore a condensate, not a strongly coupled liquid of
both species.  The word is used in this structural sense throughout: at $x=0$
the condensate is macroscopic, $|g_z|=\mathcal O(\beta J)$, while for $x>0$ the
factor $e^{s^2xg_z}$ caps it and the broken phase is a boundary layer of
uniform density rather than a macroscopic fill
(\S\ref{sec:x0T}).

Evaluating \eqref{eq:S} on \eqref{eq:cond} in the free-condensate limit (large
$u$, used here only for the scaling) gives,
\begin{equation}
S_{\rm deep}\simeq\frac{\beta^2}{4}\kappa_z^2e^{s\varphi}(s\varphi-2)
\;\xrightarrow{\varphi\to0}\;-\frac{\beta^2}{2}\kappa_z^2 .
\label{eq:Sdeep}
\end{equation}
Equating the deep action \eqref{eq:Sdeep} to the DSSYK action of the chaotic
branch,
$S_{\rm ch}\simeq-(2\beta J-\pi^2/2)$ (verified numerically to $0.4\%$ at
$\beta J=40,50,110$), fixes the transition scale,
\begin{equation}
\kappac^2\simeq\frac{2|S_{\rm ch}|}{\beta^2}\simeq\frac{4}{\beta J}
\quad\Longrightarrow\quad \kappac\propto(\beta J)^{-1/2}.
\label{eq:kappascale}
\end{equation}
The condensate back-reaction ($\varphi<0$) and the boundary layer renormalize
the coefficient, and the residual dependence on $\beta J$ is a $1/\beta J$
correction, as expected from the $O(1)$ terms in $S_{\rm ch}$.  The complete
line is tabulated in Appendix~\ref{app:data} (Table~\ref{tab:kappabeta}).  A two-parameter fit
\begin{equation}
\kappac=\frac{1.8354-2.5255/(\beta J)}{\sqrt{\beta J}}.
\label{eq:kappafit}
\end{equation}
reproduces the entries up to $\beta J=130$ to $3\times10^{-4}$ relative (and
the effective local exponent is $-0.482$); the last two columns show the slow
approach to the exact asymptote $\sqrt{27/8}=1.8371$ of
\S\ref{sec:exact}.  This is the analytic content behind the apparent
strong temperature dependence of the boundary: the $x=0$ entries at
$\beta J=50$ and $110$ differ by a factor $1.46$, which is
$(\beta J)^{-1/2}$ to $1.5\%$.

The condensate is not switched off at $x=0^+$: it weakens smoothly while the
other two branches deepen to compensate.  At $\beta J=110$ the deep field at
the transition falls from $g_z=-70.3$ at $x=0$ to $-9.9$ at $x=0.20$, and by
$x=0.05$ the depth is $24\%$ of $\beta J$.

\subsection{The S-curve and its two saddle-nodes}
\label{sec:scurve}

The two-species family of \S\ref{sec:x} is the case $d=1$.  Throughout, $d$ denotes the number of integrable flavours, so the model has $d+1$ species: one chaotic chord and $d$ commuting ones.  For the two-species
family at fixed $(\beta,x)$ the saddle equations have one or three
solutions, and the
three are ordered along a single S-shaped curve in the $(\kappa,A)$ plane,
$A\equiv-g_z(\beta/2)$ being the order parameter.  Tracking \emph{all}
branches by continuation in $\kappa$ (Appendix~\ref{app:algo}) gives the
folds: at $\beta J=50$ they are $\kappa_f=0.2303$ and
$\kappa_{\rm sp}=0.3361$ at $x=0$; as $x$ grows they approach each other and
merge at $x_*=0.2155$, where the jump vanishes (Fig.~\ref{fig:kcx}).  The full
scan is in Appendix~\ref{app:data}.

Here $\kappa_f(x)$ is the fold at which the broken branch is \emph{born}
(with $A\simeq15$ at $x=0$, i.e.\ at finite amplitude) and
$\kappa_{\rm sp}(x)$ the fold at which the chaotic branch \emph{dies}; both
are defined by the solution set itself and therefore do not depend on a grid.
A first-order line exists if and only if $\kappa_f<\kappa_{\rm sp}$, and its
position $\kappac$ is where the two stable saddles have equal action.  Outside
$[\kappa_f,\kappa_{\rm sp}]$ the saddle is unique.

\begin{figure}[t]
\centering
\includegraphics[width=0.92\textwidth]{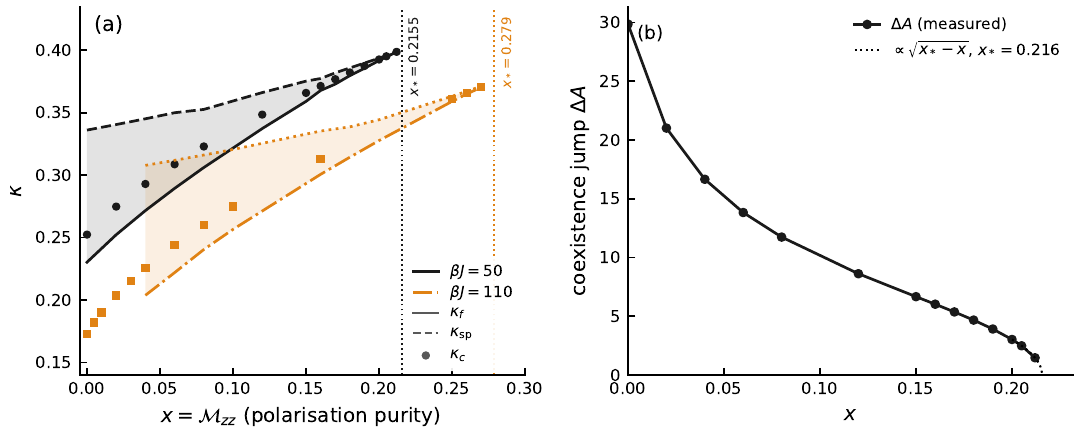}
\caption{The first-order line at $s=1$ ends at a critical point.  (a) The two
saddle-node curves $\kappa_f(x)$ (birth of the broken branch: solid at $\beta J=50$, dash-dotted at $\beta J=110$) and
$\kappa_{\rm sp}(x)$ (death of the chaotic branch: dashed at $\beta J=50$, dotted at $\beta J=110$) enclose the shaded
coexistence window, and the line $\kappac(x)$ (dots for $\beta J=50$, squares for $110$) runs between them at
$\beta J=50$ (black) and $110$ (orange).  The two folds merge at $x_*=0.2155$ and
$0.279$; both folds at $\beta J=110$ are shown only for $x\ge0.04$, where they
are resolved, and $x=1$ is the chaotic end (the second sector fully
depolarized).  (b) The coexistence jump at $\beta J=50$ vanishes as
$\sqrt{x_*-x}$ with $x_*=0.2155$.}
\label{fig:kcx}
\end{figure}

At $\beta J=110$, $d=1$ the same construction gives
$\kappa_f=0.1545$, $\kappa_{\rm sp}=0.3002$ and $\kappac=0.17281$ at $x=0$
(the published value is $0.173$, agreement $0.11\%$), and
$\kappac=0.2350,\,0.27497$ at $x=0.05,\,0.10$; the line is plotted in
Fig.~\ref{fig:kcx}.

\begin{figure}[t]
\centering
\includegraphics[width=0.90\textwidth]{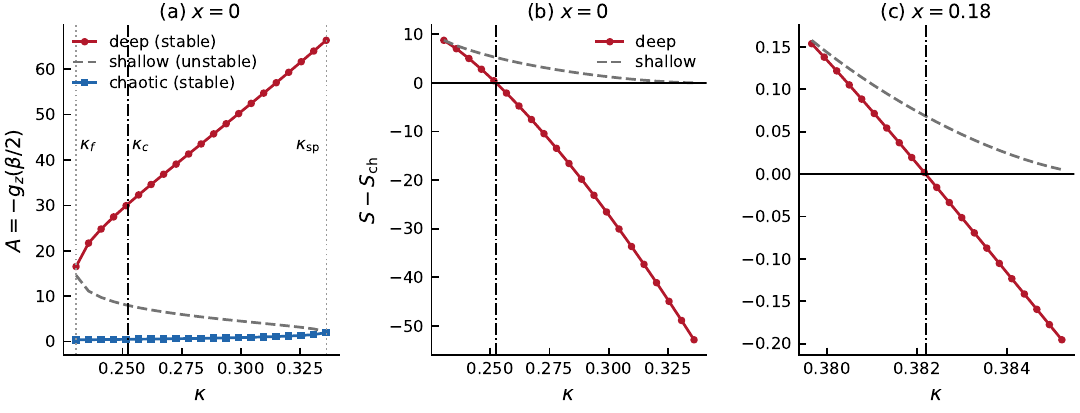}
\caption{One curve, three branches, two folds.  (a) At $x=0$ the solution set
in the $(\kappa,A)$ plane, $A\equiv-g_z(\beta/2)$: the deep and shallow
branches meet at the lower fold $\kappa_f$, the shallow and chaotic ones at the
upper fold $\kappa_{\rm sp}$, so the curve runs forward, back and forward
again, and the saddle is unique outside $[\kappa_f,\kappa_{\rm sp}]$.  (b) At
$x=0$ the action difference $S-S_{\rm ch}$ crosses zero at $\kappac$
(dash-dotted), where the global minimum switches, while the shallow
branch stays above both.  (c) At $x=0.18$ the crossing flattens and its slope
falls by an order of magnitude.}
\label{fig:actions}
\end{figure}

The boundary is located from the \emph{folds} of the solution set, not from
a multi-seed census: near the endpoint the coexistence window is narrower than
any affordable $\kappa$ grid (Appendix~\ref{app:algo}).  This gives the folds
and $\kappac$ to the precision quoted below; the convergence tests are in
Appendix~\ref{app:algo}.

\paragraph{Morse structure of the saddles.}  The coexistence criterion assumes
that the two competing saddles are local minima of the free energy.  The
computed Hessian of $F$ bears this out: the chaotic and the deep broken saddles
have no negative modes, and the shallow branch has exactly one; these are the mode counts of
Appendix~\ref{app:checks}.  Since the
action is bounded below on the physical contour of non-negative densities
(\cite{BBJM}), these minima are all that the saddle-point approximation needs:
no complexification or Lefschetz thimble is involved.  At coexistence the
shallow saddle sits about $16$ above both minima at $\beta J=110$ ($5.2$ at
$\beta J=50$), so
the metastable lifetime is
$\sim e^{\Delta S/\lambda}$ --- exponentially long wherever the
semiclassical expansion applies.

\paragraph{The folds are observable.}  The chord number at the center,
\begin{equation}
\langle N\rangle\equiv\sum_a\kappa_a^2e^{G_a(\beta/2)},
\label{eq:Nobs}
\end{equation}
counts the chords that cross the mid-point of the thermal circle.  The chord
number \eqref{eq:Nobs} is the natural observable of the phase diagram --- the saddle-nodes are its singular
points --- and, as Appendix~\ref{sec:bulk} shows, it is the curvature of the bulk
length profile at the horizon rather than the length itself.  At $\beta J=50$, $x=0$ both branches approach their fold with a
square-root edge,
$\langle N\rangle-\langle N\rangle_{\rm fold}\propto\pm
\sqrt{|\kappa-\kappa_{\rm fold}|}$ (the fits give
$\langle N\rangle_f=0.0250$ and $\langle N\rangle_{\rm sp}=0.00423$ and hold to
$3\%$ for $|\kappa-\kappa_{\rm fold}|\le10^{-2}$), so the susceptibility
$d\langle N\rangle/d\kappa$ diverges as
$|\kappa-\kappa_{\rm fold}|^{-1/2}$ at \emph{both} spinodals --- the exponent
is the saddle-node's, not a separate critical exponent.  At coexistence the
jump is large: at $\kappac=0.252447$ the three saddles give
$\langle N\rangle=0.0486,\,0.0125,\,0.0037$, so the chord number at the
midpoint changes by a factor $13$ across the transition.
Section~\ref{sec:thermo} resolves this number against the chord density
integrated over the circle, which changes by a factor $1.56$ only: the
transition redistributes the chords rather than multiplying them.

\subsection{The first-order line ends in a cusp}
\label{sec:endpoint}

With the fold curves in hand the behavior of the first-order line follows.
The upper rows of Table~\ref{tab:Scurve} in Appendix~\ref{app:data} show it:
as $x$ grows from $0.12$ to
$0.212$ the window $\kappa_{\rm sp}-\kappa_f$ narrows monotonically from
$0.0288$ to $1.2\times10^{-4}$ and the coexistence jump falls from $8.62$ to
$1.47$, both towards zero at $x_*$.

The three solutions trace a single S-curve, the two stable actions cross at
$\kappac$, and the crossing flattens as $x\to x_*$ (Fig.~\ref{fig:actions}).  The jump is consistent with
vanishing as $\sqrt{x_*-x}$: over the three near-endpoint windows $\Delta A^2$
is linear in $x$ (at $x\le0.12$ the measured $\Delta A^2$ lies well above that line, as a
convex approach to the endpoint requires), and the three two-point fits
$\{0.19,0.20\}$, $\{0.20,0.205\}$ and $\{0.205,0.212\}$ give
$x_*=0.2149$, $0.2155$ and $0.2157$ (slopes $-617,-593,-577$), i.e.\ a common
zero.  The window itself is about $10^{-4}$ wide at $x=0.212$ and unresolved
at $x=0.215$.  We therefore quote
\begin{equation}
x_*=0.2155\pm0.002\qquad(\beta J=50).
\end{equation}
The endpoint is thus a \emph{critical} endpoint, at which the two
saddle-node curves meet, the jump vanishes, and with it the latent heat
(Sec.~\ref{sec:thermo} computes both jumps and shows that they vanish
together); beyond it the solution is unique and the ``transition'' is a
crossover.

\paragraph{The endpoint is a cusp.}  Write $\varepsilon\equiv x_*-x$.  The
quantities that vanish at the endpoint do so with the exponents of a cusp
catastrophe.  At $\beta J=50$ the barrier between the two coexisting minima is
$\Delta S_{\rm bar}=0.171$, $0.0683$, $0.0130$, $0.0061$ at $x=0.16$, $0.18$,
$0.20$, $0.205$, whose consecutive log-log slopes are $2.06$, $2.00$, $1.95$:
the barrier vanishes as $\varepsilon^2$.  Over the same range the jump has local
exponents $0.57$, $0.52$, $0.50$, i.e.\ $\varepsilon^{1/2}$ as $x\to x_*$, and
the window gives $1.0$, $1.4$, $1.6$, approaching $3/2$ as the endpoint is
approached (the window is a difference of two fold positions and is the least
accurate of the three).  These are the mean-field exponents of a cusp
catastrophe \cite{Arnold:1992,Landau:1980}: near the
endpoint the free energy is quartic in the order parameter,
\begin{equation}
F=-\delta\kappa\,(A-A_c)+c_2(\varepsilon)(A-A_c)^2+c_4(A-A_c)^4,
\qquad c_2\propto\varepsilon,
\label{eq:cuspF}
\end{equation}
where $\delta\kappa\equiv\kappa-\kappac(\varepsilon)$ is the distance from
coexistence along the line, i.e.\ the field conjugate to $A$.  The order
parameter is the length of the $z$-geodesic (Appendix~\ref{sec:bulk}), so the cusp
is a cusp in the space of bulk lengths: the transition is between two bulk
geometries and it ends where the two lengths coincide.

The two minima of the quartic form \eqref{eq:cuspF} sit at
$A_c\pm\sqrt{-c_2/(2c_4)}$, which reproduces all three powers and the relation
$\Delta S_{\rm bar}=c_4(\Delta A)^4/16$: the measured ratio
$\Delta S_{\rm bar}/(\Delta A)^4$ is $(1.30$--$1.58)\times10^{-4}$ over
$x=0.16$--$0.205$ (and $(1.29$--$1.36)\times10^{-4}$ at $\beta J=110$ over
$x=0.26$--$0.2775$, where the endpoint is at $x=0.279$), a common $c_4$ up to
$20\%$.  The endpoint location is therefore a leading-order statement.  Because the barrier is a difference of two actions, a
one-loop correction that shifts each action by $O(\lambda)$ makes the two minima
indistinguishable once $\varepsilon^2\lesssim\lambda$, that is for
$\varepsilon\lesssim\lambda^{1/2}$: this is the Ginzburg width of the endpoint,
and it is why the endpoint is quoted to the accuracy of its fit rather than to
its last computed digit.

\paragraph{How fast the line moves with $x$.}  Near $x=0$ the coexistence
coupling is anomalously sensitive to the polarization.  At $\beta J=110$ we
find $\kappac=0.172811$, $0.182064$, $0.190011$, $0.203616$, $0.215327$ at
$x=0,\,0.005,\,0.010,\,0.020,\,0.030$, i.e.\
$u_c=\beta J\kappac^2=3.285$, $3.646$, $3.972$, $4.561$, $5.100$.  The local slope
$du_c/dx$ falls from $72$ at $x=0$ to $45$ by $x=0.05$ without approaching
zero, so $u_c$ grows almost linearly, and a $1\%$ polarization already moves
$u_c$ by $21\%$.  The curve is smooth: there is no
discontinuity across $x\in(0,0.05)$.

The length direction, the flavour-number scaling, and the comparison with the
published BBJM line are collected in Appendix~\ref{app:extra}.  They give the
short-length endpoint $s_c=0.559\pm0.005$ and reproduce the 26 digitized
points of the BBJM line to $0.45\%$ on average; they test the same fold and do
not add a new ingredient to the criterion.

\section{What happens at \texorpdfstring{$T=0$}{T=0}? An exact condensate and a boundary layer}
\label{sec:exact}

The numerical phase diagram of \S\ref{sec:x} becomes analytic in a
double-scaling limit.  Take $\beta J\to\infty$ with the scaling variable
\begin{equation}
u\equiv\beta J\,\kappa^2\qquad\text{fixed},
\label{eq:uvar}
\end{equation}
that is, $\kappa\propto(\beta J)^{-1/2}$ at fixed $u$ \eqref{eq:uvar} --- the scaling implied by the low-temperature line of
\cite{BBJM} and confirmed by \eqref{eq:kappascale}.  In this limit the broken
branch has the universal action
\begin{equation}
S_{\rm deep}=\beta J\,f(u)+O(1),
\label{eq:collapse}
\end{equation}
and \eqref{eq:collapse} is what makes the whole phase boundary a property of
the single function $f$.

The wedge of Appendix~\ref{sec:length} is bounded by $x_*(\beta J)$.  But $x$ does
more than move the boundary: it decides whether the line has a condensate at
all.  At $x=0$ (with $s=1$; Appendix~\ref{sec:length} scans the length direction) the
second species is completely integrable, $\M_{zz}=0$ closes the equation for $g_z$, and the broken phase grows like $\beta J$; at any $x>0$
the term $e^{xg_z}$ caps the depth at $\mathcal O(\ln\beta J)$ and no
macroscopic condensate forms.  This section solves the $x=0$ case exactly and then
shows what remains at $x>0$: there the structure of the low-temperature limit is
still exact, one number $\varphi(\kappa,x)$ is numerical, and that number is
enough to locate the $T=0$ endpoint.  The two halves are what ``$\M$ controls
the transition'' means at low temperature --- $x=0$ fixes the \emph{kind} of
transition, $x>0$ its \emph{position}.

\subsection{At \texorpdfstring{$x=0$}{x=0} the boundary is exact}
\label{sec:exact0}

\paragraph{Bulk and matching.}  In the broken phase $g_n=\varphi$ outside a
boundary layer (the condensate argument of \S\ref{sec:x}), so
$g_z=-\kappa^2e^{\varphi}\tau(\beta-\tau)$ and near $\tau=0$ one has
$g_z\simeq-\xi$ with $\xi\equiv ue^{\varphi}\tau$.  Writing $\Gamma\equiv g_n-\xi$, the
field equations collapse to the \emph{Liouville} equation
\begin{equation}
\Gamma''=c_{\rm L}\,e^{\Gamma},\qquad c_{\rm L}=\frac{2}{u^2e^{2\varphi}},
\label{eq:liouville}
\end{equation}
with $\Gamma(0)=0$, $\Gamma'(\infty)=-1$ and $g_n(\infty)=\varphi$.  The
solution of \eqref{eq:liouville} is
\begin{equation}
g_n(\xi)=\varphi-2\log\Bigl[1-\bigl(1-e^{\varphi/2}\bigr)e^{-\xi}\Bigr],
\label{eq:inner}
\end{equation}
and requiring this solution to satisfy \eqref{eq:liouville} with $c_{\rm L}=2/(u^2e^{2\varphi})$
gives the matching condition
\begin{equation}
\boxed{\;u^2=\frac{y^3}{y-1},\qquad y\equiv e^{-\varphi/2}\;}.
\label{eq:matching}
\end{equation}
Equation \eqref{eq:matching} is the exact replacement, in this limit, for the
transcendental matching of the condensate analysis: every property of the broken
branch is a function of $\varphi$ alone, and $u(\varphi)$ is elementary.

\paragraph{The action in closed form.}
Evaluating \eqref{eq:S} on \eqref{eq:inner} gives, per unit $\beta J$,
\begin{equation}
f(u)=\frac{1}{2ue^{\varphi}}\int_0^\infty\!\!e^{\Gamma}\bigl(\Gamma-2\bigr)d\xi
+\frac{u}{4}e^{\varphi}\bigl(\varphi-2\bigr).
\label{eq:fu}
\end{equation}
In the variable
\begin{equation}
\rho\equiv1-e^{\varphi/2}=1-y^{-1}\in\bigl(0,\tfrac13\bigr],
\label{eq:rho}
\end{equation}
the upper end of \eqref{eq:rho} being the fold condition $y\le\tfrac32$, both
the coupling and the action are elementary,
\begin{equation}
u=\frac{1}{(1-\rho)\sqrt\rho},\qquad
f=-\frac{1+3\rho}{2\sqrt\rho},\qquad
\frac{df}{du}=-\frac{(1-\rho)^2}{2}.
\label{eq:fsimple}
\end{equation}
The first two replace the integral in \eqref{eq:fu}; we checked them against a
direct evaluation of that integral to thirty digits at eight values of $u$, and
the third follows from the first two by the chain rule.  Three facts follow at
once.

\emph{The fold.}  $u(\rho)$ is minimal at $3\rho=1$, i.e.\ $\rho=\tfrac13$ and
$y=\tfrac32$, so the broken branch exists only above
\begin{equation}
u\ge u_f=\frac{3\sqrt3}{2}\qquad\Longleftrightarrow\qquad
\kappa_f=\frac{3^{3/4}}{\sqrt{2}\,\sqrt{\beta J}} ,
\label{eq:uf}
\end{equation}
--- the fold threshold \eqref{eq:uf} --- and $f(u_f)=-\sqrt3$ there.
The branch is born at \emph{finite} amplitude, as at finite $\beta J$.

\emph{The transition.}  The chaotic branch has $S_{\rm ch}/\beta J\to-2$, so
coexistence is $f(u_c)=-2$, i.e.\ $3\rho-4\sqrt\rho+1=0$, whose root inside the
interval is $\sqrt\rho=\tfrac13$:
\begin{equation}
\boxed{\;u_c=\frac{27}{8}\;}
\qquad\Longleftrightarrow\qquad
\boxed{\;\kappac=\sqrt{\frac{27}{8\beta J}}=\frac{3\sqrt6}{4\sqrt{\beta J}}\;}.
\label{eq:uc}
\end{equation}
The two boxed values in \eqref{eq:uc} are exact algebraic results in the
double-scaling limit; the $2/\sqrt{\beta J}$ of \cite{BBJM} is the leading
term of the same expansion in $1/(\beta J)$ and is $9\%$ high.

\paragraph{The order parameter is algebraic too.}  The same matching fixes the
\emph{value} of the order parameter at the transition, not only its position.
In the bulk $g_z=-\kappa^2e^{\varphi}\tau(\beta-\tau)$, so
\begin{equation}
g_z(\beta/2)=-\frac{\beta J}{4}\,u\,e^{\varphi},
\label{eq:orderpar}
\end{equation}
and at $u_c=\tfrac{27}{8}$ the matching equation \eqref{eq:matching} is solved
by $y=\tfrac98$ \emph{exactly} (for $y=\tfrac98$ one has
$y^3/(y-1)=\tfrac{729}{64}=u_c^2$), whence
$e^{\varphi}=64/81$ and $u_c\,e^{\varphi}=\tfrac83$.  Therefore
\begin{equation}
\bigl|g_z(\beta/2)\bigr|=\frac{2}{3}\,\beta J+O(1).
\label{eq:depth23}
\end{equation}
at coexistence --- an algebraic coefficient, like $u_c$ itself.  Numerically
$|g_z|/\beta J=0.607$, $0.639$, $0.651$, $0.656$ at
$\beta J=50,\,110,\,200,\,300$, approaching $\tfrac23$ from below, and
inserting the measured $u_c(\beta J)$ into \eqref{eq:orderpar} reproduces the
depth to $0.7\%,\,0.4\%,\,0.2\%,\,0.1\%$ respectively.  So the exact
low-temperature solution predicts the order parameter as well as the critical
coupling, and does so with increasing accuracy as $\beta J$ grows --- the
usual signature of an asymptotic expansion whose leading coefficient happens
to be algebraic.

\emph{The fold amplitude is algebraic too.}  At $u_f=3\sqrt3/2$ the matching equation is
saturated at its minimum, $y=\tfrac32$, so $e^{\varphi_f}=\tfrac49$ and
$u_fe^{\varphi_f}=2\sqrt3/3$, and the fold amplitude is
\begin{equation}
\bigl|g_z(\beta/2)\bigr|_{\rm fold}=\frac{\beta J}{2\sqrt3}=0.2887\,\beta J .
\label{eq:depthfold}
\end{equation}
Measured against the value \eqref{eq:depthfold} itself, the fold amplitude is
$1.12$, $1.10$, $1.11$, $1.14$ times larger at $\beta J=50$, $110$, $200$,
$300$: above unity, with no monotone decrease yet.  The ratio to the
finite-$\beta J$ prediction with the measured $u_f$ is $0.889$, $0.935$,
$0.965$, $0.981$, approaching unity from below more slowly than in
\eqref{eq:depth23} because the boundary layer at the fold is thicker
($1/(ue^{\varphi})=0.87$ against $0.38$).  The two algebraic amplitudes are in the
fixed ratio $4\sqrt3/3=2.309$.

\paragraph{Shape of the universal curve.}  $f$ is concave and grows linearly
at large $u$ ($f\simeq-u/2$, the free-condensate value).  At the two special
points it takes algebraic values,
\begin{equation}
f\Bigl(\frac{27}{8}\Bigr)=-2,\qquad f\Bigl(\frac{3\sqrt3}{2}\Bigr)=-\sqrt3 .
\label{eq:fvals}
\end{equation}
Both values in \eqref{eq:fvals} are exact by \eqref{eq:fsimple} (at $\rho=\tfrac19$ and $\tfrac13$).  The first is the coexistence condition; the second
says that at the fold the broken branch sits
$f_{\rm deep}-f_{\rm ch}=2-\sqrt3\simeq+0.27$ \emph{above} the chaotic one, so
it is born metastable, separated from the vacuum by $0.27\,\beta J$.  The interval in the scaled variable between the lower spinodal and
coexistence is $u_c-u_f=0.777$, so $\kappa_f$ and $\kappa_c$ are fixed
multiples of $(\beta J)^{-1/2}$: $\kappa_f=1.612/\sqrt{\beta J}$ and
$\kappa_c=1.837/\sqrt{\beta J}$.  The latter is the exact statement behind
the empirical \eqref{eq:kappafit}.  The upper spinodal is not fixed in $u$:
$\beta J\kappa_{\rm sp}^2=5.65$ at $\beta J=50$ and $9.91$ at $110$, so the
three-saddle window $[\kappa_f,\kappa_{\rm sp}]$ is wider than this strip.

\paragraph{Numerical confirmation of the collapse.}  The values in
Table~\ref{tab:exact} in Appendix~\ref{app:data} approach $f(u)$ as $\beta J$ grows, with a residual
consistent with $O(1/\beta J)$; Richardson extrapolation agrees with
\eqref{eq:fu} up to a constant offset of $3\times10^{-3}$ that is the same at
every $u$, i.e.\ an artefact of the extrapolation rather than a discrepancy.
The extrapolated transition sits at $u_c=3.367$ against the exact
$\tfrac{27}{8}=3.375$, and direct measurements give
$u_c=\beta J\kappac^2=3.186,\,3.285,\,3.325,\,3.341$ at
$\beta J=50,\,110,\,200,\,300$.

\paragraph{The $O(1)$ constant, and the first correction.}  Writing
$S_{\rm deep}=\beta Jf(u)+c(u)+O((\beta J)^{-1})$ and
$S_{\rm ch}=-2\beta J+\pi^2/2+O((\beta J)^{-1})$, coexistence gives
$f(u_c)+2=(\pi^2/2-c(u_c))/\beta J$, hence
\begin{equation}
u_c=\frac{27}{8}+\frac{\pi^2/2-c(27/8)}{f'(27/8)}\frac{1}{\beta J}
=\frac{27}{8}-\frac{10.26}{\beta J},
\qquad
\kappac\sqrt{\beta J}=\sqrt{\frac{27}{8}}\Bigl(1-\frac{1.52}{\beta J}\Bigr),
\label{eq:ucorr}
\end{equation}
where $f'(27/8)=-\tfrac{32}{81}$ exactly, by \eqref{eq:fsimple}.  The constant
is not free: solving the finite-$\beta J$
saddle gives
\begin{equation}
\boxed{\;c(u)=1+\frac{\varphi(u)}{2}\;}.
\label{eq:cphi}
\end{equation}
at all nine values of $u$ we examined ($2.8\le u\le6$).  The residual decreases
like $1/\beta J$ and is $8\times10^{-6}$ at $\beta J=5120$
(Table~\ref{tab:exact} in Appendix~\ref{app:data}).  At $u_c=27/8$ one has $y=9/8$, $e^{\varphi}=64/81$,
$\varphi=\log(64/81)=-0.235566$, so $c(27/8)=0.882217$.  The prediction $-10.26$
matches the measured $-10.2$ to $0.6\%$; in the variable of \eqref{eq:kappafit}
it is the coefficient $-2.80$ of $1/\beta J$, against the $-2.53$ measured by
that fit, the difference being the $O((\beta J)^{-2})$ contamination of a fit
that uses only $\beta J\le130$.  A linear fit over $\beta J=320,\,640$ gives
$c\simeq1.011+0.516\,\varphi$, but at $\beta J=2560$ its residual is already an
order of magnitude larger than that of \eqref{eq:cphi}: the linear form is an
artefact of the fit window.  We have verified
\eqref{eq:cphi} numerically to about $10^{-4}$ (largest $1.1\times10^{-4}$ at
$\beta J=2560$; $8\times10^{-6}$ at $u=27/8$, $\beta J=5120$); an analytic derivation
of it is the one item of this paragraph we have not completed.  The $O(1)$
constant is the free-energy analogue of the additive constants that control the
wormhole length at higher loops \cite{wormloop3,wormloop5}.  The form is
suggestive in the $q$-Schwarzian language: the $q$-Liouville field is the
conformal factor of the effective metric \cite{qschwarzian}, and the edge-state
factorization of the DSSYK Hilbert space contributes a state-independent
constant plus a sum over edge labels \cite{qedge}.  The two terms of
\eqref{eq:cphi} may be exactly these two contributions; we have not turned
this into a derivation.

\paragraph{The remainder of the $1/\beta J$ approach.}  At $\beta J=50$ the
exact asymptote gives $\kappac=0.2598$ against the measured $0.2524$: the
$3\%$ deficit is the $O(1/\beta J)$ approach just computed, which is why a fit
over $\beta J\le130$ returns the constant $1.8354$ rather than the true
asymptote $\sqrt{27/8}=1.8371$.

\paragraph{Why $x>0$ is not a condensate.}  The solvability above rests on
$g_z$ reaching $-\mathcal O(\beta J)$ so that the broken phase is a
condensate.  At $x>0$ the field equation $g_z''=2\kappa^2e^{\varphi+xg_z}$
shuts off once $x|g_z|\sim1$, so $g_z$ cannot grow linearly in $\beta J$.
Section~\ref{sec:x0T} shows that it deepens only logarithmically,
$|g_z(\beta/2)|=h_\infty/x$ with $h_\infty$ the width relation
\eqref{eq:widthasym}, of order $\ln(\beta J)$ at fixed $x$.  Near the fold the
depth is $\mathcal O(1)$, and it grows only logarithmically across the window:
at $\beta J=110$ the deep field falls from $-70.3$ at $x=0$ to $-9.9$ at
$x=0.2$, with the shallow and chaotic branches between.  The broken phase is
then never a macroscopic condensate, and the double-scaling limit at fixed $u$
does not exist.  At fixed $u$ the ratio $S_{\rm deep}/\beta J$ tends to $-2$
\emph{from above} as $\beta J$ grows, while the scaled crossing
$u_c=\beta J\kappac^2$ moves to larger $u$ only because $\kappac$ stays finite
and $\beta J$ grows.

The criterion is the diagonal entry, not $x$.  For a saddle on which one
species condenses and the rest are inert, the depth grows linearly when
$\M_{aa}=0$, because the source $2\kappa_a^2e^{g_0+\sum_{b\ne a}\M_{ab}g_b}$
is then a constant, and only logarithmically when $\M_{aa}>0$, because
$e^{\M_{aa}g_a}$ cuts it off.  The two-species family samples the second case
at $x>0$ and the first at $x=0$; the multi-flavour matrix of
Appendix~\ref{sec:flavour} is the first case at every $d$.

\subsection{The \texorpdfstring{$x>0$}{x>0} sector: a boundary layer over a free Liouville bulk}
\label{sec:x0T}

The exact solution above is special to $x=0$, where $\M_{zz}=0$ closes the
$z$-equation.  At $x>0$ the same low-temperature limit does not collapse, but
it does \emph{reduce}: the broken branch is a thin layer at $\tau=0$ followed by
a bulk governed by a free Liouville equation.  The reduction is what fixes the
zero-temperature boundary, and it replaces the two-dimensional scan by a single
functional equation.

\begin{figure}[t]
\centering
\includegraphics[width=\textwidth]{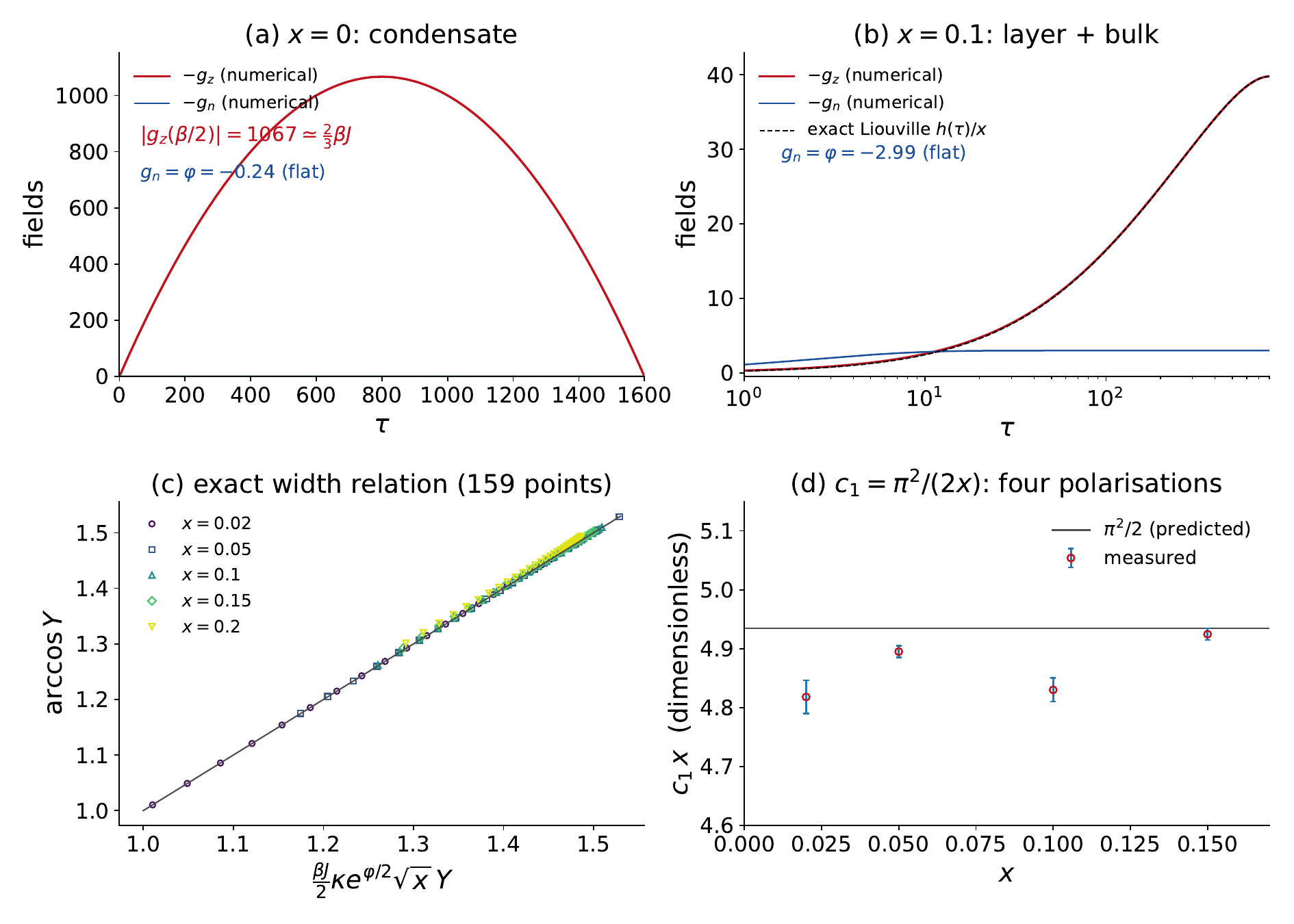}
\caption{The condensate becomes a layer.  (a) $x=0$ at coexistence
($\beta J=1600$): the condensate fills the circle,
$|g_z(\beta/2)|=1067\simeq\tfrac23\beta J$, while $g_n=\varphi=-0.235$ is flat.
(b) $x=0.1$ at coexistence ($\beta J=1600$, $\kappa=0.18456$): the depth is only $40$, $g_n$ is flat at
$\varphi=-2.99$ across the bulk, and $-g_z$ follows the exact Liouville solution
$h(\tau)/x$ (dashed) to better than $1$ per mille over three decades in
$\tau$; the two panels have different vertical scales, and that difference is
the point.  (c) The exact width relation \eqref{eq:width}: $\arccos Y$ against
$(\beta J/2)\kappa e^{\varphi/2}\sqrt x\,Y$ for $159$ converged saddles
spanning $x=0.02$--$0.2$ and $\beta J=2.4\times10^{2}$--$1.2\times10^{5}$; all
lie on the line $y=x$.  (d) The $1/\beta J$ coefficient times $x$: the
prediction $c_1x=\pi^2/2$ of \eqref{eq:Ldef} is the horizontal line, and the
four measured values agree with it to $2.4\%$, with a same-sign residual.}
\label{fig:lt}
\end{figure}

\paragraph{The reduction.}  Three facts, each verified numerically
(Fig.~\ref{fig:lt}), organize it.

\emph{(1) The bulk is flat in $g_n$.}  Away from $\tau=0$ both sources are
exponentially small, so $g_n''=0$ there; the boundary condition $g_n'(\beta/2)=0$
then gives $g_n=\varphi$ over the whole bulk, and $\varphi$ is
\emph{independent of $\beta J$}: at $\kappa=0.18$, $x=0.1$ it converges
monotonically to $-3.17996$ as $\beta J$ grows from $1600$ to $51200$.  Its value is fixed
by the layer and depends only on $(\kappa,x)$.  The deep branch is not
unique: a second deep solution, the continuation of the $x=0$ condensate,
can coexist at the same $(\kappa,x,\beta J)$ with a different $\varphi$
(at $\beta J=1600$, $\kappa=0.18$, $x=0.1$ the physical branch gives
$\varphi=-3.73$, and the continuation of the $x=0$ condensate gives $-5.63$).  The values used here are those of the branch selected by the
layer matching; the second branch does not change the transition.

\emph{(2) The $z$-field obeys a free Liouville equation.}  With
$h\equiv-xg_z\ge0$ one has $G_z=\varphi-h$ and $h''=-\Lambda e^{-h}$,
$\Lambda=2x\kappa^2e^{\varphi}$.  The first integral is
$h'^2=2\Lambda(e^{-h}-e^{-h_\infty})$, with $h_\infty\equiv h(\beta/2)$.
Putting $y=e^{-h/2}$, $Y=e^{-h_\infty/2}$, the equation becomes
$y'=-\sqrt{\Lambda/2}\,y\sqrt{y^2-Y^2}$ with $y(0)=1$, $y(\beta J/2)=Y$, and the
width integral is elementary,
\begin{equation}
\int_Y^1\frac{dy}{y\sqrt{y^2-Y^2}}=\frac1Y\arccos Y ,
\end{equation}
so that
\begin{equation}
\boxed{\;\arccos Y=\frac{\beta J}{2}\,\kappa\,e^{\varphi/2}\sqrt x\;Y\;}.
\label{eq:width}
\end{equation}
This is \emph{exact} up to the layer at $\tau=0$, whose width is $O(1)$.  The
residual is the layer's contribution to $h_\infty$: over the $159$
converged saddles it grows from $1.5\times10^{-4}$ at $x=0.02$ to
$3\times10^{-2}$ at $x=0.2$ --- as expected, since an $O(1)$ layer is a larger
fraction of a shallower bulk.  Even at $x=0.2$ this is better by an order of magnitude than
the asymptotic width relation, which is off by $18\%$ at
$\beta J=240$ (Table~\ref{tab:lowT} in Appendix~\ref{app:data}), and it is the $x>0$ counterpart of the
algebraic matching \eqref{eq:matching} at $x=0$.
In the low-temperature limit $Y\to0$ one has $\arccos Y\to\pi/2$ and
\eqref{eq:width} reduces to
\begin{equation}
h_\infty=\varphi+2\ln\frac{\beta J\kappa\sqrt x}{\pi}+O(Y),
\label{eq:widthasym}
\end{equation}
so the depth grows only \emph{logarithmically},
$|g_z(\beta/2)|=h_\infty/x$, and not linearly as at $x=0$.  The $\ln$ is the
whole statement: the coefficient inside it depends on $\varphi$, and the
asymptotic form is accurate to $1.8\%$ only once $\beta J\gtrsim10^4$
(Table~\ref{tab:lowT}).

\emph{(3) The bulk action is elementary too.}  On the same solution
\begin{equation}
\int_{\rm bulk}\!\mathcal F\,d\tau=
\frac{\kappa\,e^{\varphi/2}}{\sqrt x}
\Bigl[(\varphi-4)\sqrt{1-Y^2}+2Y\arctan\frac{\sqrt{1-Y^2}}{Y}\Bigr],
\label{eq:bulkact}
\end{equation}
with $\mathcal F\equiv\sum_a\kappa_a^2e^{G_a}(G_a-2)$: the $n$-species contributes
$e^{-h/x}$ and is negligible, and the $z$-part follows from
$y\,dy=\sigma\,d\sigma$ with $\sigma=\sqrt{y^2-Y^2}$, which turns the integral into
$\int_0^{\sqrt{1-Y^2}}\!\log(Y^2+\sigma^2)d\sigma$ --- elementary.  We checked
\eqref{eq:bulkact} against the direct Liouville integral to $10^{-6}$
relative at several $(\beta J,x,\kappa)$.  As $Y\to0$ it reduces to
$\kappa e^{\varphi/2}(\varphi-4)/\sqrt x$; at $\beta J=1600$ the $O(Y)$
correction is already $7\%$, which is why the exact form matters for
\eqref{eq:L}.

\paragraph{The functional $L(\kappa,x)$.}  With \eqref{eq:width} and
\eqref{eq:bulkact} the whole low-temperature limit is in hand.  Define, for any $\tau_c$ inside the bulk, the $\beta$-independent functional
\begin{equation}
L(\kappa,x)=\frac12\Bigl[\int_0^{\tau_c}\!\bigl(\mathcal F-\mathcal F_{\rm bulk}\bigr)d\tau
+\frac{\kappa e^{\varphi/2}}{\sqrt x}(\varphi-4)\Bigr],
\label{eq:L}
\end{equation}
where \(\mathcal F_{\rm bulk}\) is \(\mathcal F\) evaluated on the bulk profile (\(g_n=\varphi\), with \(h=-\!xg_z\) solving the free Liouville equation); i.e.\ the integral of the \emph{layer excess over the bulk profile} up to any
point $\tau_c$ inside the bulk, plus the $Y\to0$ limit of \eqref{eq:bulkact}.  A second, independent expression for the same
functional follows from the on-shell reduction \eqref{eq:Senergy}: taking the
$\beta\to\infty$ limit of
$S_{\rm on}=\tfrac{\beta}{2}\bigl(\sum_ag_a'(0)-\tfrac{K}{2}\bigr)$,
\begin{equation}
L(\kappa,x)=\lim_{\beta J\to\infty}\frac12\Bigl(\sum_a g_a'(0)-\frac{K}{2}\Bigr),
\qquad K=\int_0^{\ell}\!d\tau\,g'^{T}\M g',
\label{eq:Lvirial}
\end{equation}
with $\ell\equiv\beta/2$, in which both quantities have finite limits.  We checked the finite-temperature
version at $\beta J=1600$, $x=0.1$, $\kappa=0.18456$ and find
$S_{\rm on}/\beta J=-1.990259$ against
$\tfrac12(\sum g'(0)-K/2)=-1.990264$, with $\sum_ag_a'(0)=-2.0032$ and
$K=3.9547$.  The tangency form of $L$ gives $-2.0236$, so
$S_{\rm on}/\beta J-L=+0.0334$ against the predicted $\pi^2/(2x\,\beta J)=0.0308$
(the remainder is the $O((\beta J)^{-2})$ term).  In \eqref{eq:Lvirial} the
kinetic integral is dominated by the \emph{layer}, not the bulk: the bulk
contribution is only $4\kappa e^{\varphi/2}/\sqrt x\simeq0.52$ against
$K\simeq3.95$, the rest coming from $g_n'^2$ across the layer.  The layer
therefore controls the whole low-temperature limit.

\paragraph{The $1/\beta J$ coefficient can be predicted:}
\begin{equation}
\frac{S_{\rm deep}}{\beta J}=L(\kappa,x)+\frac{\pi}{2}\frac{\kappa
e^{\varphi/2}}{\sqrt x}\,Y+O(Y^2)
=L(\kappa,x)+\frac{\pi^2}{2x\,\beta J}+O\bigl((\beta J)^{-2}\bigr),
\label{eq:Ldef}
\end{equation}
where the second equality uses
$Y\simeq\pi e^{-\varphi/2}/(\beta J\kappa\sqrt x)$ from \eqref{eq:widthasym}.
The coefficient of $1/\beta J$ is therefore \emph{predicted}, and it is
independent of $\kappa$: $\pi^2/(2x)$.  Fitting $S_{\rm deep}/\beta J=L+c_1/\beta J$
at fixed $\kappa$ over staircases to $\beta J=3\times10^5$ gives
$c_1=240.9,\,97.9,\,48.3,\,32.83$ at $x=0.02,\,0.05,\,0.10,\,0.15$, against
$\pi^2/(2x)=246.7,\,98.7,\,49.3,\,32.90$; the measurements are the data of
Appendix~\ref{app:data}.  The
agreement is to $2.4\%$ at four polarizations, with the residual in the same
direction at all four (the $O(Y^2)$ term).  The measured $c_1$ is
$\kappa$-independent to $1\%$ within each row, which is itself a non-trivial
check: it involves two to four different solutions per row.  At $x=0.15$ the
two solutions ($\kappa=0.36$ and $0.40$, reached by continuation from
$\beta J=400$) both give $c_1=32.83$, against the predicted $32.90$.  This is the linear-in-$1/\beta J$
approach measured in \S\ref{sec:x0T}(3), now with a parameter-free coefficient.  \emph{The approach to the limit is explicit.}  Expanding \eqref{eq:bulkact} in
$Y$ gives the $O(Y)$ term displayed in \eqref{eq:Ldef}; with
$Y\simeq\pi e^{-\varphi/2}/(\beta J\kappa\sqrt x)$ it is
$O(1/\beta J)$.  The bulk therefore produces no $(\beta J)^{-1/2}$ term at
fixed $\kappa$.  The observed square-root-like drift of $\kappac$
(\S\ref{sec:x0end} and Fig.~\ref{fig:T0}) must then come from the way
$L(\kappa,x)+2$ itself vanishes at $\kappa_\infty$: the data require a
\emph{quadratic tangency}, $L+2\propto(\kappa-\kappa_\infty)^2$, rather than a
linear zero.  (Here and below $\kappa_\infty$ is the zero of $L+2$, a third
estimate of $\kappac^\infty$.)  That is a prediction of the present reduction, and
Table~\ref{tab:lowT} in Appendix~\ref{app:data} tests it at two polarizations.  The three quantities
$L(\kappa)+2$, extrapolated to $\beta J=\infty$ at fixed $\kappa$ from
staircases reaching $\beta J=3\times10^5$, are reproduced by a single
$\kappa_\infty$ to within $3\%$ ($1\%$ at $x=0.02$) once divided by
$(\kappa-\kappa_\infty)^2$, whereas a \emph{linear} zero would make that ratio
vary by the factor $(\kappa_1-\kappa_\infty)/(\kappa_3-\kappa_\infty)=1.8$
across the same range ($1.6$ at $x=0.02$).  The
tangency is therefore not an assumption but a measurement, and it is what
converts the explicit $O(1/\beta J)$ of \eqref{eq:Ldef} into the observed
$(\beta J)^{-1/2}$ drift of $\kappac$.

Since $S_{\rm ch}/\beta J\to-2$, coexistence becomes the
\emph{single} equation
\begin{equation}
\boxed{\;L(\kappac,x)=-2+O(1/\beta J)\;}.
\label{eq:T0eq}
\end{equation}
instead of a two-dimensional scan.

\subsection{Where the \texorpdfstring{$T=0$}{T=0} line ends}
\label{sec:x0end}

\paragraph{The line ends on the lower spinodal.}  Equation
\eqref{eq:T0eq} fixes the limiting coupling.  At $x=0.1$ the staircase reaches
$\beta J=1.6\times10^{4}$, and the extrapolation is
\begin{equation}
\kappac^\infty(0.1)=0.1490\pm0.002 .
\label{eq:kinf01}
\end{equation}
This is an \emph{overestimate}.  The direct lower fold decreases monotonically with
$\beta J$, so $\kappac^\infty\le\kappa_f(\beta J)$ at every temperature, and at
$\beta J=10^8$ this gives the model-independent bound
$\kappac^\infty(0.1)\le0.1314$ \eqref{eq:bound}.  The staircase value
\eqref{eq:kinf01} therefore cannot be the limit, and the extrapolations that
cluster near it are a spread of overestimates rather than a determination
(Appendix~\ref{app:algo}).  We quote \eqref{eq:kinf01} only to record what the
staircase gives; the bound is the result.

What the reduction adds beyond the number is the \emph{fate of the window}.
At $\beta J=3\times10^5$ the broken branch survives down to $\kappa=0.150$,
where $A=-g_z(\beta/2)=72$ and $S_{\rm deep}-S_{\rm ch}=-18$, i.e.\ $7.5\%$ of
its value at $\kappa=0.156$, and is lost below $\kappa=0.149$
(the branch walks down as $A=99\to83\to72$ over $\kappa=0.156\to0.150$).
Since $\Delta S$ rises
toward zero as $\kappa$ decreases, the coexistence point sits within
$10^{-3}$ of the lower spinodal at this temperature; the jump there is the
fold amplitude, $A\simeq70$.  As $T$ decreases the two continue to approach,
and the depth at which the branch is born grows logarithmically, through the
same $h_\infty$ of \eqref{eq:widthasym}.  At $T=0$ the line ends on the
spinodal, $\kappac=\kappa_f$, and the order-parameter jump is the fold
amplitude, which grows without bound; the transition is first order at $T=0$,
not continuous.

At the temperatures we can reach the \emph{window}
$[\kappa_f,\kappa_{\rm sp}]$ is still open --- at $\beta J=3\times10^5$ it is
$[0.150,\,0.205]$ --- while the coexistence point has come down to its lower
edge, to within $10^{-3}$.

\paragraph{Comparison with the literature.}  The behavior we find is what
BBJM report for a small $z$-$z$ crossing weight
($l_{zz}=x$ here): a finite $T=0$ intercept and a line linear in $T$
(Sec.~6.1 of \cite{BBJM}); the intercept is the finite $\kappac^\infty$, and
the line ends on the lower spinodal, first order at $T=0$.  Their closed form
for the line, Eq.~(6.18) of \cite{BBJM}, is the leading small-$l_{zz}$
expansion and overestimates the intercept even at their smallest coupling:
their own numerical fit at $l_{zz}=0.005$ gives $0.0486$ against the formula's
$0.0707$ (§6.1 and Fig.~14 of \cite{BBJM}).  At the $x$ we scan it is not
quantitative: at $x=0.1$ it gives $\kappa_*=\sqrt{x}=0.316$ at $T=0$, while the
direct bound of \S\ref{sec:x0end} is $\kappac^\infty\le0.1314$.  What agrees is the qualitative
shape --- a finite intercept, a line linear in $T$, and an intercept that
falls with $x$ --- not the coefficient.

The upper spinodal at $x=0.1$ converges to $\kappa_{\rm sp}^\infty\simeq0.185$
(Appendix~\ref{app:algo}), so the $T=0$ window there is \emph{open}: with the
lower edge at or below $0.1314$, it is about $0.05$ wide.

\begin{figure}[t]
\centering
\includegraphics[width=0.78\textwidth]{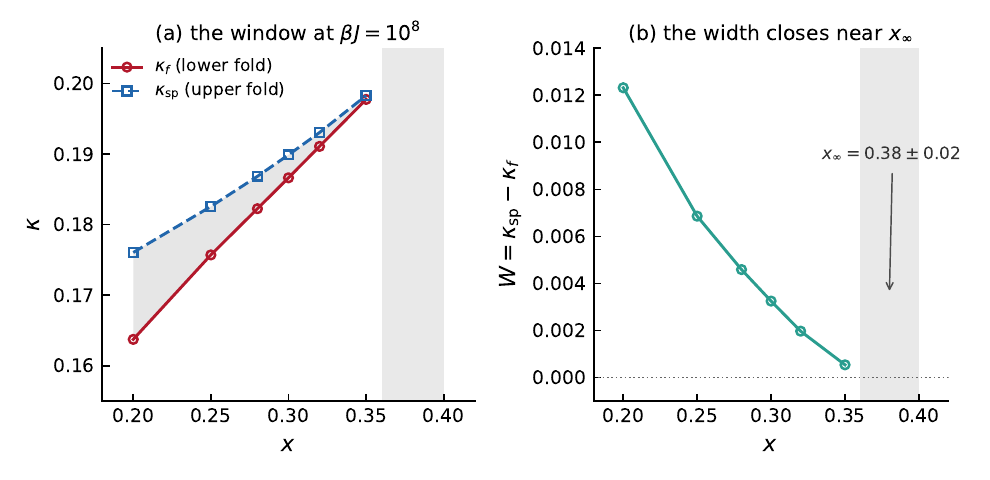}
\caption{The coexistence window at $T=0$ from the direct folds at
$\beta J=10^8$ (amplitude continuation, geometric grid, $N=500$; the
$S_{\rm sh}/\beta J=-2$ diagnostic passes).  (a) The lower fold $\kappa_f$
and the upper fold $\kappa_{\rm sp}$; the light-gray region between the fold
curves is the coexistence window, which
is still open at $x=0.25$ ($W=0.0069$) and narrows with $x$, while the vertical
gray band is $x_\infty=0.38\pm0.02$.  (b) The width
$W=\kappa_{\rm sp}-\kappa_f$, which falls from $0.012$ at $x=0.20$ to
$5\times10^{-4}$ at $x=0.35$ and closes near $x\simeq0.38$.  The gray band is
$x_\infty=0.38\pm0.02$ (range $0.36$--$0.40$).}
\label{fig:window}
\end{figure}

The direct folds settle this without extrapolation.  At $\beta J=10^8$ the
amplitude continuation ($N=500$, $a=14$) gives
$\kappa_f=0.1637,\,0.1757,\,0.1823,\,0.1866$ and
$\kappa_{\rm sp}=0.1761,\,0.1826,\,0.1869,\,0.1899$ at
$x=0.20,\,0.25,\,0.28,\,0.30$; the window at $x=0.25$ is $W=0.0069$, still
open, and it closes only near $x\simeq0.38$ (Fig.~\ref{fig:window}).  The lower edge is therefore an empirical upper bound, since $\kappa_f$ decreases monotonically with $\beta J$: $\kappac^\infty(x)\le\kappa_f(x,\beta J)$ for every $\beta J$.

The endpoint follows from the monotonic $x_*(\beta J)$ sequence.  Amplitude
continuation gives $x_*=0.311\pm0.003$ at $\beta J=200$ and
$0.333\pm0.002$ at $400$; with $0.2155$ at $50$ and $0.279$ at $110$ the
sequence increases over the whole measured range, and the fixed-$\beta$
closure, which reaches $x\simeq0.38$ at $\beta J=10^8$, extends it.  The
closure line has not stopped moving (at fixed $x$ the window still shrinks
with $\beta J$; see the qualification below), so the value at
$\beta J=10^8$ carries a residual uncertainty.  We quote
\begin{equation}
x_\infty=0.38\pm0.02\qquad(\text{range }0.36\text{--}0.40).
\end{equation}
An extrapolation of the staircase gives $0.22\pm0.02$, which is excluded by
$x_*(200)=0.311$.  A fixed-$x$ $1/\ln\beta J$ extrapolation of $W$ also gives
$\simeq0.22$, but it is not used: the closure line moves while $W$ at fixed
$x$ falls, and the two cannot be interchanged.  At fixed $x$ the window does shrink with $\beta J$ (at $x=0.2$, from
$0.023$ at $\beta J=10^5$ to $0.012$ at $10^8$; at $x=0.25$, from $0.013$ to
$0.007$), so the vanishing line can move either way with
temperature --- which is why this $T=0$ determination need not agree with the
finite-temperature endpoints of Appendix~\ref{sec:length}.

One caveat remains, about the \emph{competitor}: at large
$\beta J$ the shallow sector is not unique.  Besides the branch that carries
$g_z\neq0$ there is a family with $g_z\simeq0$ and $g_n$ a DSSYK profile at
effective coupling $1-\kappa^2$ (we verified its residual, $\lesssim10^{-7}$,
and that it exists at $\kappa=0.24$, $\beta J=10^5$, where the $g_z\neq0$
branch has already died).  Both have $S_{\rm sh}/\beta J\to-2$, so the
$T=0$ condition \eqref{eq:T0eq} is unaffected, but their $O(1/\beta J)$
approaches differ, and the finite-temperature window can depend on which of
them is the relevant metastable state.
This is the clearest form of the statement that $\M$ controls the nature of the
transition: at $x=0$ the line runs to $\kappa=0$ with $u_c-u_f=0.777$ in scaled
units all the way down, while at $x>0$ it ends at a finite $\kappac^\infty$ on
the lower spinodal, with a jump that grows logarithmically.

\paragraph{Why the line ends at the lower spinodal.}\label{sec:whygap}

Two facts combine.  First, at $T=0$ the non-condensate saddle of the
two-species family has $S/\beta J\to-2$: the DSSYK value that our resolution diagnostic tests, and that branch gives $-2.0014$ at $\beta J=10^{7}$.  At $\beta J=10^8$ the production grid $N=220$ returns
$-1.95$ and even $N=800$ fails at $\kappa=0.17$ for $x=0.1$, so no $\kappa_{\rm sp}$ is
quoted for that polarization (Appendix~\ref{app:algo}).
Second, at the lower spinodal $\kappa_f$ the deep branch is born out of the
shallow one, so $S_{\rm deep}(\kappa_f)=S_{\rm shallow}(\kappa_f)$.  At $T=0$
the shallow branch has the DSSYK action $-2\beta J$, so
$S_{\rm deep}(\kappa_f)=-2\beta J$, i.e.\ $L(\kappa_f,x)=-2$.  Since $L(\kappac,x)=-2$ defines coexistence,
$\kappac=\kappa_f$; the transition is first order at the fold, with the jump
set by the fold amplitude.  Quantitatively,
extrapolating the measured tangency (Table~\ref{tab:lowT}) to the fold
coupling measured at $\beta J=3\times10^{5}$ gives
$L(\kappa_f)+2=-8\times10^{-5}$ at $x=0.1$ and $-4\times10^{-4}$ at $x=0.02$:
the coincidence holds to $4\times10^{-4}$ in $L$, and the two determinations of
the $T=0$ coupling agree to $1.7\%$ and $2.6\%$ respectively.

The first fact is not special to two species.  The stretched grid used for
the all-ones and multi-flavour checks of Appendix~\ref{app:checks} is
species-blind (the map $\tau(y)=\ell(e^{ay}-1)/(e^a-1)$ carries the nodal
values over between temperatures without interpolation), and the $d=2$
multi-flavour matrix $\M_d$ gives the same non-condensate action as the
all-ones case to $2.7\times10^{-2}$ at the same grid and temperature
(Appendix~\ref{app:checks}).  We therefore state the mechanism as:

\smallskip
\noindent\emph{For any $\M$ whose deep branch terminates at a fold onto a
non-condensate saddle, $\kappac=\kappa_f$ at $T=0$; the transition is first
order at the fold, with a jump set by the fold amplitude.}  The exception is an
exactly integrable sector, where the
deep branch is a finite-amplitude condensate, exists all the way down to
$\kappa\to0$, and never merges ($x=0$ above, and its $d$-flavour
generalisations).

\smallskip
The three-species matrix \eqref{eq:three} of Appendix~\ref{sec:flavour} with $\M_{22}=0$ cannot test this
endpoint picture: its deep branch is the parabola \eqref{eq:parabola}, whose
action grows as $\beta^2$ and dominates trivially at $T=0$.  What tests it is a
matrix with all diagonal entries nonzero, and the second matrix of
Appendix~\ref{sec:flavour} is one: there the coexistence coupling falls
($0.2352\to0.2009\to0.1728$) while the jump grows ($10.3\to14.1\to19.0$) over
$\beta J=110\to400$, which is the behavior the endpoint mechanism predicts.

\paragraph{The $T=0$ boundary.}  Repeating the construction at other
polarizations gives the limiting curve of Table~\ref{tab:T0}.
\begin{table}[H]
\centering
\footnotesize
\begin{tabular}{lccccc}
\toprule
$x$ & 0.02 & 0.05 & 0.10 & 0.15 & 0.20\\
\midrule
$\kappa_f$ at $\beta J=10^8$ & --- & --- & $\le0.1314$ & --- & 0.1637\\
$T=0$ layer (this work) & 0.070 & 0.106 & 0.132 & 0.123 & 0.108\\
\bottomrule
\end{tabular}
\caption{The $T=0$ boundary at $s=1$.  The first row is an empirical upper bound,
since the lower fold decreases monotonically with $\beta J$; the second row is
the direct $T=0$ layer determination of \S\ref{sec:x0end} at five
polarizations, with uncertainty $\pm0.010$ (Appendix~\ref{app:t0solver})
except that $x=0.02$ and $0.05$ are good to $\pm0.002$.  At $x=0.25$ the
adaptive matching loses the branch, so no value is quoted.  The staircase
extrapolation is not used as a determination; it lies above the bound wherever both
exist (Appendix~\ref{app:t0solver}).  At $x=0.10$ the layer value exceeds the
bound by $6\times10^{-4}$, within its $\pm0.010$ uncertainty.}
\label{tab:T0}
\end{table}
The first row of Table~\ref{tab:T0} is an empirical upper bound on
$\kappac^\infty$ (Sec.~\ref{sec:x0end}); the staircase extrapolation lies above
it wherever the two are comparable, so it is excluded.  The $x=0.02$ and $0.05$ bounds require
following the fold to amplitudes $A>400$ and are not quoted.  The boundary
leaves the origin with infinite slope and stays finite up to $x_\infty$.

\begin{figure}[t]
\centering
\includegraphics[width=0.82\textwidth]{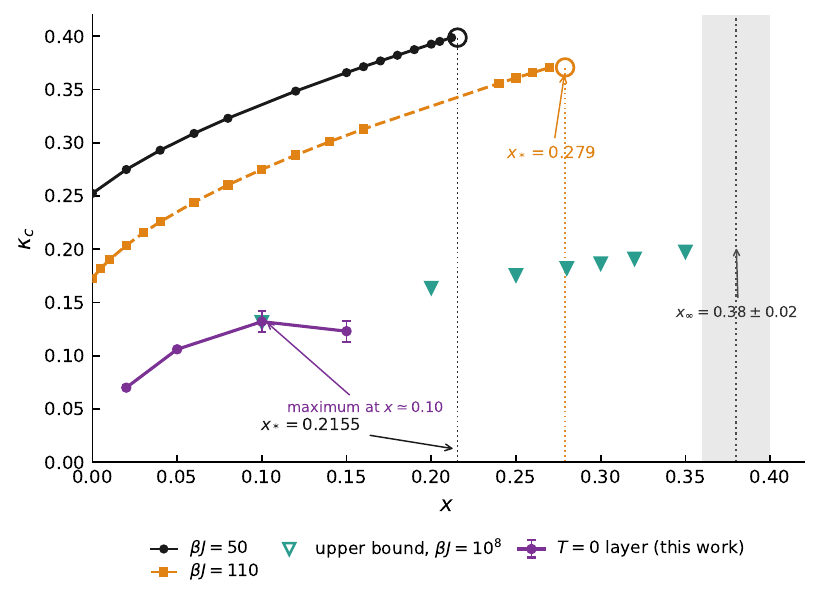}
\caption{The $T=0$ boundary is finite and apparently non-monotonic at the
$1$--$2\sigma$ level.  The
measured lines at $\beta J=50$ and $110$ (filled markers) end at $x_*=0.2155$ and
$0.279$ (open circles, dotted verticals).  Filled circles with error bars: the
direct $T=0$ layer determination (second row of Table~\ref{tab:T0}, error bars
$\pm0.010$, and $\pm0.002$ at the two smallest $x$); the boundary rises from
$0.070$ at $x=0.02$ to $0.132$ at $x=0.10$ and falls to $0.108$ at $x=0.20$.
Downward-pointing triangles: the
empirical upper bounds
$\kappac^\infty\le\kappa_f(x,\beta J=10^8)$; at $x=0.10$ the layer value
exceeds the bound by $6\times10^{-4}$, consistent within the errors.  The gray band is
$x_\infty=0.38\pm0.02$ (range $0.36$--$0.40$), the direct closure at
$\beta J=10^8$ continued by the monotonic $x_*(\beta J)$ sequence.}
\label{fig:T0}
\end{figure}

Since $\kappac(x>0)$ decays more slowly than $\kappac(0)$, the coexistence
wedge widens with $\beta J$ --- the qualitative statement of
Appendix~\ref{sec:length}, now with a mechanism and a figure (Fig.~\ref{fig:T0}).

\paragraph{The bound.}  The upper bound follows from monotonicity.  At fixed
$x$ the lower fold decreases with $\beta J$, and the $T=0$ line ends at the
lower fold, so
\begin{equation}
\kappac^\infty(x)=\lim_{\beta J\to\infty}\kappa_f(x,\beta J)
\;\le\;\kappa_f(x,\beta J)
\label{eq:bound}
\end{equation}
for every $\beta J$.  The direct folds at $\beta J=10^8$ give the first row of
Table~\ref{tab:T0} and, beyond it, $\kappa_f(10^8)=0.1823$ and $0.1866$ at
$x=0.28$ and $0.30$.  The staircase therefore overestimates the limit wherever
the bound is available; its values are upper limits, not determinations.  The
endpoint $x_\infty=0.38\pm0.02$ determined above is unaffected, since it uses
the direct window width, not this table.  At $x=0.25$ the lower fold runs
$0.2146$, $0.1986$, $0.1860$, $0.1757$ over $\beta J=10^5$--$10^8$, and the
three extrapolations of that sequence land in $0.11$--$0.14$; no form is
preferred, so beyond $\beta J=10^8$ we keep the bound rather than a
determination (Appendix~\ref{app:algo}).

\paragraph{A direct determination at five polarizations.}  The bound can be replaced by
determinations: the $T=0$ layer problem is a well-conditioned three-unknown
matching problem whose solution gives $L(\kappa,x)$ directly
(Appendix~\ref{app:t0solver}), and the coexistence condition $L(\kappa,x)=-2$
is then crossed by scanning $\kappa$.  At $x=0.1$ this gives
\begin{equation}
\kappac^\infty(0.1)=0.132\pm0.010 .
\label{eq:kcT0}
\end{equation}
The value \eqref{eq:kcT0} agrees with the bound $\kappac^\infty\le0.1314$
and excludes the staircase value $0.1490$.  The same construction at the other polarizations,
with the seed taken from the coexistence ladder (or from a fixed-$\kappa$
ladder continued from $\beta J=50$), gives the second row of
Table~\ref{tab:T0}.  Every entry lies below the staircase extrapolation (at
$x=0.02$ the two coincide to $10^{-4}$).  The sequence
rises from $0.070$ at $x=0.02$ to $0.132$ at $x=0.10$ and falls to $0.108$ at
$x=0.20$.  Beyond the table, estimates from the shallow-branch $T=0$ seed ($\kappa=0.45$--$0.6$, $h\approx6$) scanned downward in $\kappa$ to $L=-2$ near the lower fold give $0.080$ at $x=0.30$ and $0.075$ at $x=0.35$; these are estimates, not layer determinations, and approach the closure of the window at $x_\infty=0.38$.  At $x=0.25$ the adaptive matching loses the branch and no value is quoted.  The uncertainty is
not the matching point; it is the member of the $\varphi$ family, and its size
varies by an order of magnitude across the row
(Appendix~\ref{app:t0solver}).  We quote $\pm0.010$ for the row, with $x=0.02$
and $0.05$ good to $\pm0.002$.  At that accuracy the rise from $0.070$ to
$0.13$ is a $6\sigma$ statement, while the fall from $0.132$ to $0.108$ is
$1.7\sigma$: the boundary is \emph{non-monotonic at the $1$--$2\sigma$ level},
not a resolved peak.  A conservative reading of the family spread would raise
the error at $x=0.10$ to about $0.02$; the same two numbers then become about
$3\sigma$ and $1\sigma$, which is why we quote the maximum as an indication
rather than a measurement.  A direct continuation of the coexistence curve in $x$ ---
matching point held fixed, the seed inherited from the previous point ---
gives $0.1262,\,0.1320,\,0.1349,\,0.1300,\,0.1298,\,0.1262$ at
$x=0.08,\,0.10,\,0.11,\,0.12,\,0.13,\,0.14$, each with
$|L+2|\le2\times10^{-5}$: the curve turns at $x\simeq0.11$, where
$\kappac^\infty=0.135$, and the maximum is located independently of the
five tabulated points.  The $T=0$ layer problem has a one-parameter family of
solutions at fixed $(x,\kappa)$: over the full branch set $L$ spans up to
$2$--$3\times10^{-3}$ at small $x$ (where the set includes non-physical branches),
while at $x\ge0.10$ the spread within the physical branch is only
$1.2$--$1.4\times10^{-4}$ (Appendix~\ref{app:t0solver}).  The finite-$\beta J$
$\varphi$ pins the member only at $x\le0.05$, where the same-$\beta$ residual is $0.02$.  At $x\ge0.15$ the
anchor $\varphi$ is off by $0.5$ and $2.6$, and the family degeneracy is
irreducible: this, not the matching point, is the systematic of the row.

\paragraph{Why the boundary is not monotonic.}  The maximum is not arbitrary.
Since
$\kappac^\infty(x)$ is defined by $L(\kappa,x)=-2$,
\begin{equation}
\frac{d\kappac^\infty}{dx}
=-\frac{\partial_xL}{\partial_\kappa L}\Big|_{L=-2},
\label{eq:peakcrit}
\end{equation}
and \eqref{eq:peakcrit} says the boundary turns where $\partial_xL=0$ at
coexistence.  The sign of
$\partial_xL$ is measured: at fixed $\kappa=0.15$, where the deep branch is
available across the row, $L$ rises steeply from $-2.587$ at $x=0.02$ to
$-2.0008$ at $x=0.10$ and then saturates ($-2.00035$ at $x=0.15$,
$-2.0004$ at $x=0.20$).  The rise is the small-$x$ regime, in which the deep
branch is still condensate-like and the polarization $e^{xg_z}$ truncates the
condensate and weakens it: at fixed $\kappa$ the deep branch loses ground as
$x$ grows, so coexistence needs a larger $\kappa$.  Beyond $x\simeq0.1$ the
branch is already a boundary layer, the polarization is saturated, and the
residual dependence turns the other way.  The two effects balance near
$x\simeq0.1$, where the measured boundary has its maximum.  The criterion can
be tested directly: at coexistence the one point where $\partial_xL$ is
resolved, $x=0.05$, gives $+7\times10^{-3}$; at $x=0.20$ the value is
$-4\times10^{-5}$, indistinguishable from zero at the present accuracy.  The
data are therefore consistent with the maximum lying between the two, near
$x\simeq0.1$, but do not locate $\partial_xL=0$ quantitatively; a fixed-$\kappa$
scan with small steps in $x$ would.  If the mechanism is right, the maximum is
the fingerprint of the condensate-to-layer crossover --- not of the crossover
itself, which happens at $x=0^+$, but of the point where polarising the deep
branch stops costing free energy.

\subsection{What the transition costs: latent heat and volume}
\label{sec:thermo}

A first-order line separates two saddles of equal free energy, so it has a
thermodynamic content: the two saddles must differ in energy and in entropy.
With the normalization of \S\ref{sec:model} the Euclidean weight is $e^{-S}$
in units of $\lambda$, hence $F=-T\ln Z=S/\beta$ and
\begin{equation}
E\equiv\frac{\partial S}{\partial\beta},\qquad
S_{\rm th}\equiv\beta E-S=\beta\frac{\partial S}{\partial\beta}-S,
\label{eq:thermo}
\end{equation}
both at fixed $\kappa$: the definitions \eqref{eq:thermo} give $E$ as the
energy of the saddle and $S_{\rm th}$ as its entropy.  Restoring $\lambda$,
$F=S/(\beta\lambda)$ and $E$ and $S_{\rm th}$ carry an extra $1/\lambda$; the
phase-diagram statements of \S\ref{sec:x} are $\lambda$-independent.  In this
normalization only differences of $S_{\rm th}$ between the two phases enter the
latent heat.  Along the line the two branches have equal $F$ but different $E$ and
$S_{\rm th}$, and their difference is the latent heat
$Q\equiv-T\Delta S_{\rm th}$, the heat released on crossing into the
condensate.

\paragraph{At $x=0$ both jumps are algebraic.}  With
$S_{\rm deep}=\beta Jf(u)+O(1)$ and $u=\beta J\kappa^2$
(Sec.~\ref{sec:exact0}),
\begin{equation}
E_{\rm deep}=J\bigl[f(u)+uf'(u)\bigr]+O(1/\beta J),\qquad
S_{\rm th,deep}=\beta J\,uf'(u)+O(1),
\label{eq:Edeep}
\end{equation}
The deep values \eqref{eq:Edeep} are to be compared with
$E_{\rm ch}=-2J+O(1/\beta J)$ and
$S_{\rm th,ch}=-\pi^2/2+O(1/\beta J)$ for the chaotic branch.  Coexistence is $f(u_c)=-2$ at leading order, so both jumps are proportional to
a single number,
\begin{equation}
\Delta E=J\,u_cf'(u_c)+O(1/\beta),\qquad
\Delta S_{\rm th}=\beta J\,u_cf'(u_c)+O(1).
\label{eq:jumps}
\end{equation}
The two jumps \eqref{eq:jumps} are proportional to one algebraic number: \eqref{eq:fsimple} gives $f'(27/8)=-(8/9)^2/2
=-32/81$ exactly, so
$u_cf'(u_c)=-4/3$ and
\begin{equation}
\boxed{\;\Delta E=-\frac43J+O(1/\beta),\qquad
\Delta S_{\rm th}=-\frac43\,\beta J+O(1)\;}.
\label{eq:latent}
\end{equation}
Crossing the line into the condensate therefore \emph{lowers} the energy by
$\frac43J$ and \emph{lowers} the entropy by $\frac43\beta J$: the two phases
differ in entropy per unit Euclidean time, not only in the value of the order
parameter, and the latent heat is $Q=\frac43J$ at $T=0$.  This is the
quantitative form of the competition of \S\ref{sec:x}.
The broken phase fills the circle with a uniform chord density and so has the
lower energy; the chaotic phase has far more configurations and so the higher
entropy.  The broken phase therefore wins at low temperature and loses at
high, and the line is where the two effects cancel.

The measured jump approaches \eqref{eq:latent} from above:
$\Delta E/J=-1.1215$, $-1.2344$, $-1.2784$, $-1.2966$ at $\beta J=50$, $110$,
$200$, $300$.  Fitting the four to a quadratic in $1/\beta J$ returns
$\Delta E/J=-1.3334$, and every three-point subset returns the same value to
four digits, so the four measured jumps extrapolate to
$\Delta E/J=-1.3334$, within $10^{-4}$ of the exact $-4/3$.  The residual is a genuine $O(1/\beta J)$ correction rather
than a discretisation artefact: raising the number of collocation points from
$150$ to $260$ moves the measured jump by $3\times10^{-5}J$.

\paragraph{Clausius--Clapeyron.}  Because $\Delta F$ vanishes along the whole
line the three jumps are not independent.  Differentiating
$\Delta F(T,\kappac(T))=0$ gives
\begin{equation}
\frac{d\kappac}{dT}=\frac{\Delta S_{\rm th}}{\partial_\kappa\Delta F}
=-\frac{\Delta S_{\rm th}}{\Delta V},\qquad
V\equiv-\frac{\partial F}{\partial\kappa},
\label{eq:clapeyron}
\end{equation}
the Clausius--Clapeyron relation, with $\kappa$ in the role of a pressure and
$V$ the conjugate volume.  At $\beta J=50$, $x=0$ the branches give
$\Delta S_{\rm th}=-56.09$ and $\Delta V=+9.39$, so \eqref{eq:clapeyron}
predicts $d\kappac/dT=5.97$, against $5.97$ measured from the slope of the
line; at $x=0.1$ the same check gives $4.73$ against $4.73$.  The line is
therefore an ordinary coexistence curve.  The variable that jumps with it is
the chord density integrated over the circle, weighted by $1/\kappa_a^2$, and
it is the larger on the condensate side.

\paragraph{Which chord number jumps.}  The two chord observables of
Sec.~\ref{sec:x} resolve the transition differently, and the difference is
itself the geometry.  Both phases have the same density at the boundary,
$\langle N\rangle=1$, because every chord of the diagram ends there.  At the
midpoint --- the deepest point of the bulk --- the chaotic phase has
$\langle N\rangle=0.0037$ and the condensate $0.0486$, a factor $13$.
Integrated over the circle the two differ by a factor $1.56$ only ($3.12$
against $2.00$).  The chaotic phase keeps its chords in a layer at the
boundary and empties the middle; the condensate spreads a uniform density over
the whole circle.  The transition therefore raises the chord number at the
midpoint by an order of magnitude while barely changing the total number of
chords.  The factor $13$ refers to the midpoint and the factor $1.56$ to the integral, and both are fixed by $\M$.  Neither alone is the bulk size: they are the curvature and
the slope of one length profile (Appendix~\ref{sec:bulk}).

\paragraph{At $x>0$ the latent heat dies at $T=0$.}  For $x>0$ the deep action
is $\beta J L(\kappa,x)$ with $L$ independent of $\beta J$ to leading order,
and coexistence sets $L(\kappac,x)=-2$ up to $O(1/\beta J)$
(Sec.~\ref{sec:x0T}).  Hence $\Delta E=J[L(\kappac,x)+2]+O(1/\beta J)=O(1/\beta)$
and $\Delta S_{\rm th}=O(1)$: the $T=0$ endpoint at $x>0$ keeps a jump in the
order parameter --- one that grows only logarithmically --- but loses its latent heat, whereas at $x=0$ the entropy
jump is extensive and $Q$ tends to $\frac43J$ as $T\to0$.  At finite
temperature both jumps decrease with $x$: at $\beta J=50$ the measured energy
jump is $-1.12J$, $-0.53J$, $-0.28J$ and $-0.15J$ at $x=0$, $0.04$, $0.10$ and
$0.16$, falling monotonically towards zero at $x_*$.  It also falls off with
temperature as $1/\beta$: at $x=0.1$ the measured jump is
$-0.073J$ and $-0.015J$ at $\beta J=415$ and $2568$, so $\Delta E\,\beta J$ stays
between $-30$ and $-38$ over that range.  Both jumps vanish at the critical
endpoint $x_*$, which is what the vanishing latent heat of
Sec.~\ref{sec:endpoint} means.

\section{Finite \texorpdfstring{$q$}{q}, real time, and the scope of the claim}\label{sec:probes}

The phase diagram above is a statement at leading order in the $\lambda\to0$
saddle expansion.  We now ask three complementary questions: when the exact
finite-$q$ partition function can be nonanalytic, whether the transition is
visible in real time, and what the result does and does not establish.

\subsection{When is the exact finite-\texorpdfstring{$q$}{q} partition function analytic?}\label{sec:finiteq}

Let $Q_{ab}=q^{M_{ab}}$ and let $T$ be the Q-Fock transfer operator on the word
space of Appendix~\ref{app:qfock}, with $q_*=\max_{ab}|Q_{ab}|$.  For $q_*<1$
the weighted flip is contractive, the Bozejko--Speicher theorem bounds $T$ by
$2/\sqrt{1-q_*}$, and $Z(\beta)=\langle0|e^{-\beta T}|0\rangle$ is entire in
$\beta$ and in the couplings.  At $q_*=1$ the operator need not be bounded
(whenever $Q_{aa}=1$ and $w_a>0$ it is unbounded), but the vacuum moment
series is still entire: for every $0\le Q_{ab}\le1$ its moments are dominated,
term by term, by the $Q=1$ free-boson Gaussian moments
$(2n-1)!!(\sum_a w_a)^n$ (Appendix~\ref{app:qfock}).  Thus for every
nonnegative crossing matrix $M_{ab}\ge0$ and every $0<q<1$ there is no
finite-$q$ nonanalyticity in $Z$.  For
$\M=\bigl(\begin{smallmatrix}1&s\\ s&s^2x\end{smallmatrix}\bigr)$ with $s>0$
the whole $x>0$ phase diagram has $q_*<1$; on the $x=0$ boundary
$Q_{zz}=1$ and $T$ is unbounded for $w_z>0$, while $Z$ is still entire.  The
first-order line is therefore a leading-order large-deviation phenomenon,
not an exact finite-$q$ transition.  Appendix~\ref{app:qfock} gives the
definitions and the proofs.

\subsection{Real time sees the change of kind}\label{sec:dyn}

The phase diagram above is thermodynamic.  A natural question is whether the
transition is visible in real-time chaos.  Krylov complexity has been proposed
as a diagnostic of the integrability-to-chaos transition
\cite{Rabinovici:2022beu,Nandy:2024evd}, and for the BBJM matrix the question
was recently answered affirmatively \cite{probe}: the chord number, the Krylov operator
complexity and the operator size all jump at the first-order line.  The
chord-number probe is particularly simple, extends to the whole family, and
it settles one question quantitatively.  On the chaotic branch its rate turns
out to be the known single-species Lyapunov exponent; on the capped branch it
is not a scrambling rate at all.

\begin{figure}[t]
\centering
\includegraphics[width=0.86\textwidth]{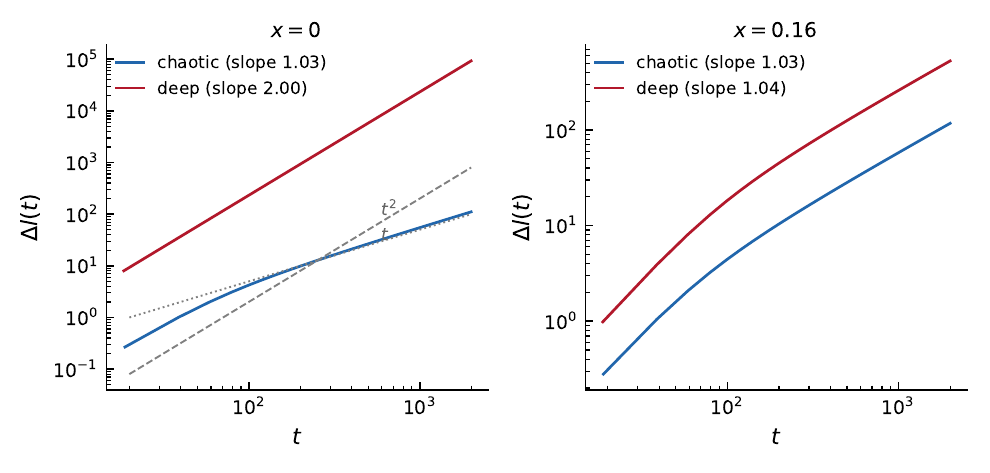}
\caption{Real time distinguishes the two kinds of transition.  The
chord-number growth across the first-order line at $\beta J=110$, from the
Hartle--Hawking continuation of the saddle \eqref{eq:lchordeq}: at $x=0$ the
chaotic branch grows linearly and the deep condensate quadratically, while at
$x=0.16$ both grow linearly because $e^{xg_z}$ caps the deep branch.  Slopes
are measured over $500<t<2000$; $\Delta l\equiv l(t)-l(0)$.}
\label{fig:dyn}
\end{figure}

At finite temperature the total chord number is\footnote{In \cite{multi} the
total chord number is denoted $\ell$; in \cite{worm} it is $\mathcal N$, and
$\ell$ there is the geodesic length $\lambda\mathcal N$.  Here we write
$l(t)$ for it, and $\ell_{\rm h}$ for its horizon value.}
(with $\kappa_n^2=1-\kappa^2$ and $\kappa_z^2=\kappa^2$ throughout this
section, so the two couplings sum to one)
\begin{equation}
l(t)=-\bigl(\tilde g_n(t)+\tilde g_z(t)\bigr),\qquad
\tilde g_{n,z}(t)\equiv g_{n,z}\!\left(\tfrac{\beta}{2}+it\right),
\label{eq:lchord}
\end{equation}
where the analytic continuation of the saddle equations gives
\begin{equation}
\partial_t^2\tilde g_n=-2(1-\kappa^2)e^{\tilde g_n+\tilde g_z},\qquad
\partial_t^2\tilde g_z=-2\kappa^2 e^{\tilde g_n+x\tilde g_z},
\label{eq:lchordeq}
\end{equation}
with the Hartle--Hawking initial data $\tilde g(0)=g(\beta/2)$,
$\tilde g'(0)=0$ \cite{probe}.  We solve \eqref{eq:lchordeq} on the two branches
at coexistence: at $\beta J=110$ for the profiles of Fig.~\ref{fig:dyn}, and at
$\beta J=50$--$300$ for the rate.

At $x=0$ the two phases are distinguished by the growth exponent
(Fig.~\ref{fig:dyn}): $\Delta l=l(t)-l(0)$ grows linearly on the chaotic
branch (slope $1.03$) and quadratically on the deep condensate branch (slope
$2.00$), reproducing the result of \cite{probe} for the BBJM matrix.  The same
$x=0$ dichotomy is visible in the color-resolved $d$-flavour model
\cite{multi}.  At $x>0$ the exponent is
linear on \emph{both} branches: the cap $e^{x\tilde g_z}$ prevents the deep
branch from being a condensate, so the chord number cannot grow quadratically.
The first-order line still produces a discontinuity, but in the coefficient ---
$l(0)$ jumps from $7.2$ to $18.5$ at $x=0.1$ and from $7.3$ to $13.9$ at
$x=0.16$ --- rather than in the exponent.  The late-time rates differ too, and
that is the informative part.  On the chaotic branch the late-time rate is
$0.1220$, $0.0562$, $0.0311$, $0.0208$ at $\beta J=50,110,200,300$, against the
DSSYK value $2\pi v/\beta=0.1208$, $0.0561$, $0.0311$, $0.0208$ (with
$\pi v/\cos(\pi v/2)=\beta J$, the $\kappa=1$ case of
\eqref{eq:defectbackground}): agreement to $1\%$, $0.14\%$, $0.04\%$ and
$0.02\%$, improving with $\beta J$ as the sub-maximal correction should.  The
rate drifts by less than $2\%$ across the chaotic branch ($0.0561$ to $0.0572$
for $\kappa=0.10$ to $0.26$ at $\beta J=110$), and it stays within $4\%$ of
$2\pi/\beta$ at every $x$ tested.  On the deep branch the rate is
$0.413$ and $0.268$ at $x=0.1$ and $0.16$ --- factors $7.2$ and $4.7$ above
$2\pi/\beta$ --- and growing without bound on the $t^2$ branch at $x=0$; these
\emph{cannot} be Lyapunov exponents, since a Lyapunov exponent is bounded by
$2\pi/\beta$ \cite{Maldacena:2015waa}.

\emph{The rate is fixed by the first integral.}  The late-time slope is not a
mode.  At $s=1$ and $\tau=\beta/2+it$ the exact first integral
\eqref{eq:energy} of the Euclidean saddle equations becomes
\begin{equation}
\mathcal E\equiv-I=\frac12\dot{\tilde g}^{\,T}\M\dot{\tilde g}
+2J^2\sum_a\kappa_a^2e^{G_a(\tilde g)},\qquad
\mathcal E=2J^2\langle N\rangle,
\label{eq:realenergy}
\end{equation}
where the second equality uses $\tilde g'(0)=0$ and \eqref{eq:Nobs}.  On the
deep branch at $x>0$ the potential vanishes at late time and both
accelerations tend to zero, so $\dot{\tilde g}_a$ approach constants.  Write
$v_{n,z}\equiv-\dot{\tilde g}_{n,z}$; the chord growth rate is
$c\equiv\dot l_\infty=v_n+v_z$.  Then
\begin{align}
2\mathcal E&=v_n^2+2v_nv_z+xv_z^2=c^2-(1-x)v_z^2,\nonumber\\
c&=\sqrt{2\mathcal E/x}+v_n\Bigl(1-\frac1x\Bigr)+O(v_n^2)\nonumber\\
&=2J\sqrt{\frac{\langle N\rangle}{x}}+v_n\Bigl(1-\frac1x\Bigr)+O(v_n^2).
\label{eq:rateidentity}
\end{align}
At $\beta J=110$ the measured slopes are $c=0.413050$ and $0.268222$ at
$x=0.1$ and $0.16$, against $2J\sqrt{\langle N\rangle/x}=0.413052$ and
$0.268375$.  The differences are the residual $v_n$: $v_n=2.32\times10^{-7}$
and $2.91\times10^{-5}$, so $v_n(1-1/x)=-2.09\times10^{-6}$ and
$-1.53\times10^{-4}$, in agreement with the measured slopes to the quoted
digits.  The enhancement factors $7.2$ and $4.7$ are consequently
$c/(2\pi/\beta)$ for the late-time free motion of the $z$-field in the deep
(capped) phase, not the growth rate of a fluctuation.

\emph{Why the rate is the exponent.}  In single-species DSSYK the identification
is exact.  Continuing \eqref{eq:defectbackground} to $\tau=\beta/2+it$ turns
$\cos\bigl(\pi v(\tfrac12-\tau/\beta)\bigr)$ into $\cosh(\pi vt/\beta)$, so
$l(t)=2\log\bigl[\cosh(\pi vt/\beta)/\cos(\pi v/2)\bigr]$ and
$dl/dt=2\pi v/\beta$ --- which is precisely the Lyapunov exponent of the out-of-time-order correlator (OTOC),
$\lambda_L=2\pi v/\beta=\partial_sE$ \cite{mukh}.  Frequency-space pole skipping
supplies a complementary handle on the Lyapunov exponent in two-dimensional gravity and SYK,
with the field mass or operator dimension replacing momentum \cite{yuan2023}; its
double-scaled de Sitter/infinite-temperature limit has been matched to the static
patch \cite{yuan2024}.  Rate and exponent are the
same object in the single-species case; the numerical statement above is that
the chaotic branch of the two-species model keeps the identity and the capped
branch does not.

The chord-number growth is therefore a scrambling measure only where the saddle
is DSSYK-like, i.e.\ on the chaotic branch; on the capped branch it measures the
growth of the condensate's length instead.  Thus $\M$ controls not only where
the transition is but what kind it is.
An out-of-time-order correlator along the family is the observable that would
settle the dynamics of the deep phase (\S\ref{sec:outlook}).

One anchor is available without it.  The matter two-point function at
$\beta=0$ has a short-time rate $\lambda_L^{\rm UV}=2J_{\rm eff}$ for a matter
chord of conformal dimension $\Delta$, the weight of one open chord in the
transfer matrix being $q^{\Delta\M}$.  Here $\nu$ is the coupling of the
chaotic sector ($\nu^2=1-\kappa^2$ in the scans) and
\begin{equation}
J_{\rm eff}^2=\frac{\nu^2\bigl(1-q^{\Delta}\bigr)+\kappa^2\bigl(1-q^{s\Delta}\bigr)}{\Delta}.
\label{eq:jeff}
\end{equation}
The squared rate \eqref{eq:jeff} is linear in the two couplings, $\nu^2$ and
$\kappa^2$, and
\emph{independent of} $\M_{zz}=s^2x$:
in the exact transfer matrix of the chord diagram sum the rate at $x=1$ and at
$x=0$ agree to $5\times10^{-5}$.  Whatever distinguishes the two phases
dynamically is therefore a finite-temperature effect, not a UV one --- the same
conclusion as the rate identity above.

\subsection{Scope of the claim}\label{sec:missing}

The thermodynamics is annealed and leading order in $1/N$.  The $x=0$
low-temperature solution is exact in the double-scaling limit; the $x>0$
sector passes through one numerical input, $\varphi(\kappa,x)$, and through
the branch selection of Appendix~\ref{app:t0solver}.  The $T=0$ boundary is
quoted at five polarizations with a $\pm0.010$ systematic (Appendix~\ref{app:t0solver}) and
is bounded elsewhere; the endpoint mechanism is tested on one genuinely
two-flavour matrix, not on a general $d\times d$ $\M$; no one-loop
determinant is computed for any $\M$, and for all-ones the moments coincide
with the single-species ones through $k=4$.  The word ``chaos'' names the
construction: the two sectors are the chaotic and the commuting chord
Hamiltonians.  No correlator is computed, and at $x>0$ the two phases share
the growth exponent, so the transition there is established
thermodynamically and not as a change of scrambling.  Level-spacing
statistics is not an order parameter here (the spectrum is continuous in the
double-scaling limit), and the spectral form factor \cite{sff,ramp} is a functional of the
spectrum alone; neither can serve as one.  An out-of-time-order correlator
can.

\section{Discussion and outlook: what would change the picture}\label{sec:outlook}

Several open problems could change what this paper establishes; the rest of
this section is an extension.

\paragraph{The layer at $x>0$.}  The structure of the low-temperature limit is
exact, but it passes through one numerical input, $\varphi(\kappa,x)$, the
value of $g_n$ at the matching point.  The layer is a two-exponential
boundary-value problem with only the first integral implied by the ratio of its
equations; we solve it numerically.  An analytic $\varphi$ would remove the
only non-exact ingredient from the $x>0$ statements.  Small-$x$, variational
and linear-response reductions all fail once $x|g_z|\gtrsim1$, because the
fixed-point map $\varphi\mapsto g_n(\infty)$ has slope $F'=0.886$, so a $2\%$
residual in the matching is amplified by $1/(1-F')\simeq8.8$ into a $20\%$
error in $\varphi$.

\paragraph{The one-loop determinant.}  This is the oldest of these problems.  The
action is bounded below on the physical contour, and the obstruction is
ultraviolet: the continuous Hessian is invalid where a chord density
degenerates.  In the center-of-mass Fourier basis the divergence is
logarithmic, so one local counterterm would suffice; the difficulty is that the
discrete sum cannot be evaluated semiclassically, and the Gel'fand--Yaglom
route has a Maslov sign.  For the single-species theory the one-loop
correlator has been organized chord diagram by chord diagram
\cite{oneloopcorr}, which is the language in which a two-species determinant
would have to be expressed.  The $q$-Schwarzian gives a way in: its one-loop free
energy has been computed by a genuine path integral \cite{qschwarzian}, with
the determinant evaluated by a generalized Gel'fand--Yaglom theorem and the
boundary condition fixed by the Hartle--Hawking vacuum, and it reproduces the
DSSYK logarithmic correction.  The single-species ratio is the closed form
\begin{equation}
\frac{Z_{\rm 1loop}}{Z_{\rm cl}}
=\frac{\sin\theta_q}{\sqrt{1+(\tfrac{\pi}{2}-\theta_q)\cot\theta_q}}\,
e^{(\tfrac{\pi}{2}-\theta_q)\cot\theta_q},
\label{eq:zoneloop}
\end{equation}
where $\theta_q$ is the parameter of the $q$-Schwarzian saddle in
\cite{qschwarzian}; its precise definition is not needed here.  The ratio
\eqref{eq:zoneloop} is $O(1)$ at $\theta_q$ of order $\pi/2$ --- it is $1.16$ at
$\theta_q=\pi/4$, a free-energy shift of $-0.15$ --- and grows exponentially as
$\theta_q\to0$.  What remains is to apply the same counterterm to the
$2\times2$ system: the $k=0$ sector can be calibrated against the
single-species closed form, and the $k\ne0$ sign may be absorbable into the
Maslov phase.  The shift is $O(\lambda)$ --- quantitative, not structural.

An independent target for the same determinant is the late-time chord-number
moment, now known through one-loop order for single-species DSSYK
\cite{krylovloop}.

\paragraph{The $T=0$ boundary at $x>0$.}  The limit $\kappac^\infty(x)$ is
determined at five polarizations by the $T=0$ layer method of
\S\ref{sec:x0end} (Table~\ref{tab:T0}), and the shallow-branch $T=0$ seed gives
the estimates $0.080$ at $x=0.30$ and $0.075$ at $x=0.35$.  Beyond $x=0.40$ the $T=0$ layer
problem has a second solution.  A density-space Hessian separates the two:
the physical deep saddle, continued along the coexistence ladder, has zero
negative modes from $\beta J=10^{3}$ to $1.2\times10^{5}$, while the second
deep solution has one at every temperature over the same range (on the
coexistence line up to $\beta J=1.6\times10^{4}$, and along a fixed-$\kappa$
continuation to $1.2\times10^{5}$), with a higher action.  A zero of the coexistence condition $\Delta S=0$ beyond
$x=0.40$, if it belongs to the second branch, therefore belongs to a saddle
and not to a second phase; the estimate
$x_\infty=0.38\pm0.02$ stands.  The
non-monotonicity itself is measured but not derived: the criterion
$\partial_xL=0$ at coexistence (\S\ref{sec:x0end}) is a one-parameter statement
about $L$, and turning it into a formula would need the matching of the layer
to the $x=0$ condensate at small $x$, which is a singular limit.  The other open route is direct folds at
$\beta J\gtrsim10^{10}$, which the present grids do not resolve
(Appendix~\ref{app:t0solver}).  The same numerical obstruction appears about four decades lower
when the saddle is seeded
cold: at $\beta J=1.2\times10^{5}$ a density-space Hessian fed by a
cold-seeded profile on $N=300$--$400$ gives $S/\beta J=-2.94,\,-2.91,\,-2.82$
instead of $-2.0014$, with no convergence in $N$.  The physical branch's mode count quoted above instead uses the profile
continued along the coexistence ladder, which is accurate there; the second
branch's count comes from its own continuation.  Closing the remaining gap needs a domain-decomposed
discretisation, not a finer grid.  What does not depend on
either is the mechanism of
\S\ref{sec:x0end}: the line ends on the spinodal, with a jump set by the fold.

\paragraph{The dynamics of the deep phase.}  Section~\ref{sec:dyn} shows that
the chord-number growth changes its exponent at $x=0$ but not at $x>0$, and
that at $x>0$ the two branches differ in its rate by a factor $4.7$--$7.2$
--- which cannot be a difference of Lyapunov exponents, because it exceeds
$2\pi/\beta$.  The missing observable is the out-of-time-order correlator.
For one species the exponent is known and sub-maximal,
$\lambda_L=2\pi v/\beta=\partial_sE$ \cite{orig,mukh}; for two, the fluctuation
spectrum has been computed in \cite{twisted}, where the second field's modes
carry eigenvalues of order $(\beta J)^0$ while the reparametrisation modes
carry $1/(\beta J)$ --- so the infrared has a single soft sector, and one
$\lambda_L$ should control the correlator.  Evaluating it needs a recoupling
symbol with two crossing weights, which the single-$q$ framework does not
supply; \cite{BBJM} explicitly leave the OTOC and level-statistics transitions
open, and the two-crossing recoupling is the technical obstruction on our side.  A linearised
growing-mode analysis of the fluctuation operator
$\mathcal L_{ab}=\delta_{ab}\partial^2+2\kappa_a^2e^{G_a}\M_{ab}$,
in the spirit of the JT computation, is the most direct intermediate step.

\paragraph{General crossing matrices.}  The action \eqref{eq:S} is not tied to
the two-species family.  The multi-flavour construction of \cite{multi} is
\eqref{eq:S} with $\M_{00}=1$, $\M_{ab}=1$ for $a\ne b$ and $\M_{aa}=0$ for
the integrable flavours $a\ge1$ --- Eq.~\eqref{eq:three} at $x=0$ --- and
$\kappa_a^2=\kappa^2/d$; call the matrix $\M_d$.  Its inertia is $(1,d)$: one
positive and $d$ negative directions.  Its deep saddle empties all but one integrable flavour to leading order, the others entering only as spectators at $O(\kappa^2/d)$; on that flavour the equations are the BBJM $x=0$ problem at $\kappa_z^2=\kappa^2/d$.  This is the origin of the $\sqrt d$ law: the per-flavour
coupling crosses its threshold $\beta J\kappa_z^2=27/8$ at
$\kappa_c^2=d\cdot27/(8\beta J)$.  The deviation is $0.19\%$ at $\beta J=50$
and $0.04\%$ at $\beta J=110$ for $d=2$, and at fixed $\beta J$ it grows
linearly in $d-1$: the law is exact for fixed $d$ as $\beta J\to\infty$,
with a violation of order $(\beta J)^{-2}$ from the spectators' backreaction,
and at fixed $\beta J$ the violation grows with $d$ (it closes the transition
at $d_c$ in the companion work).
The cylinder phase of the coupled-dot model
\cite{worm} is \eqref{eq:S} with the BBJM matrix and the source tilted by
$e^{-\mu\tau}$ (Appendix~\ref{sec:tilt}).  Both sit at different points of the same
$(\M,\kappa_a^2)$ plane; what they add is observables, not equations.  The
D-commuting construction of \cite{GLM} is a different matrix with the same
message: its chord rule gives weight $q$ to a crossing of two different
colors and $1$ to the same color, so $\M_{ab}=1-\delta_{ab}$ with inertia
$(1,d-1)$ --- indefinite, hence outside the trivial class, consistent with the
chaos it exhibits.  Its blocks carry the common $1/\sqrt d$ normalization.
At $\kappa=1$ it is the pure $d$-commuting SYK; Ref.~\cite{Gao:2026ssb}
finds there a finite-temperature transition from the homogeneous ($S_d$)
saddle to an inhomogeneous ($S_d\to S_{d-1}$) one, second order at $d=2$
($\beta_c J=5.5280$), first order for $d\ge3$ ($\beta_c J=9.3844$ at $d=3$),
and $\beta_c(d)J\to27d/8$ at large $d$.  This is the $\kappa=1$ endpoint of the
companion phase diagram \cite{multi}, not a test of its $\sqrt d$ law: that law
concerns $\kappa_c(d)$ at fixed $\beta J$, while Ref.~\cite{Gao:2026ssb}
varies the temperature at $\kappa=1$.  Table~\ref{tab:comparison} collects the
comparison.

\paragraph{Rank and coupling are two languages for one boundary.}  The
multi-flavour model makes the division of labour explicit.  The inertia of
$\M$ decides \emph{which} directions can condense --- only a negative
eigenvalue lowers the action (\S\ref{sec:convex}) --- and how many there are;
the coupling vector decides how strongly each is driven.  The threshold is
set \emph{per direction}, by the two-field problem obtained by restricting
$\M$ to the condensing flavour and the chaotic flavour it competes with.  So
splitting a fixed total coupling over $d$ equivalent directions divides every
drive by $d$ and multiplies the threshold coupling by $\sqrt d$: at fixed
$\kappa$, raising $d$ pushes the transition out of reach, while scaling
$\kappa$ with $\sqrt d$ holds it fixed.  The $\sqrt d$ law is therefore not a
rival of the rank criterion but its quantitative form --- rank counts the
directions, the couplings price them.  It also explains why the transition
survives at every finite $d$ although $\M_d$ is not all-ones: only one of the
$d$ integrable flavours is ever used, and that one is paid for with $1/d$ of
the coupling.  The negative-coupling tower of Appendix~\ref{sec:negative} does not
apply here --- all couplings are positive --- and a full-interval check finds
only symmetric branches, so the $\sqrt d$ law is untouched.

An independent sector loses the transition through all-ones and the collapse
theorem; the multi-flavour family through $\M_d$, which is \emph{not}
all-ones --- the transition survives at every finite $d$, but
$\kappac\propto\sqrt d$, so at fixed coupling it is pushed out of reach as
$d\to\infty$.  A classification of $\M$ would have to contain both.  What the framework does
allow is any \emph{pairwise constant} weight: writing
the crossing weight of an $a$-chord with a $b$-chord as $q^{\M_{ab}}$, an
arbitrary set of positive weights is absorbed into $\M_{ab}$ (with $q$ a
normalization), which is why the multi-flavour, length and coupled-dot models
all sit in it.  The boundary is elsewhere: the weight must be a fixed number
per pair, and the entropy term of \eqref{eq:S} must keep its form --- a
deformed chord algebra can change either, and that is what a q-Askey-type
deformation would test.  The integrable side of the transition has recently
been connected to ASEP/TASEP \cite{Okuyama:2026aoa,Gorsky:2026pvr}.  The
general phase diagram for $\M$ outside the realisable families, and the
$\kappa=1$ endpoint of the $\M_d$ line for $d\ge6$ (through $d=5$ it is now
known \cite{multi}), are the natural next step.

Within these chord models, the transition is therefore a
property of the crossing matrix --- of how chords meet, not of how many kinds
of chord there are.  A new species moves the line; only a new crossing can
create a phase.

One qualification concerns finite $q$.  The transitions described above are
leading-order $\lambda\to0$ saddle-level transitions.  At fixed $q<1$ the
vacuum moment series of the exact Q-Fock transfer operator is entire for every
nonnegative crossing matrix $M_{ab}\ge0$ (Appendix~\ref{app:qfock}): for
$q_*<1$ the operator is bounded, and at $q_*=1$ the moments are dominated by
the $Q=1$ free-boson moments.  The $x=0$ boundary, where $Q_{zz}=1$, has an
unbounded transfer operator but an entire vacuum moment series.  There is
therefore no finite-$q$ nonanalyticity anywhere in this family.

\section*{Acknowledgments}

This work was supported by the National Natural Science Foundation of China (Grant No.~12504192) and the Shanghai Science and Technology Innovation Action Plan (Grant No.~24LZ1400800).

\section*{Declaration of generative AI and AI-assisted technologies in the writing process}

Generative-AI assistants (DeepSeek Harness v0.2.2-rc.5, using the DeepSeek Flash
model) were used to assist with literature checking, code development and
debugging, derivations, and manuscript editing. The authors directed this use,
verified all outputs against primary sources, independent computations, and
frozen numerical data, and take full responsibility for the content. No AI
system is an author.

\appendix

\section{Numerical algorithm}
\label{app:algo}

The phase boundary is determined by the folds (saddle-nodes) of the solution
set.  The numerical code was developed with AI assistance; the authors reviewed
and validated all code against analytic limits and independent runs, and
reproduced every quoted result.  All reported solutions are obtained by
Chebyshev collocation of
\eqref{eq:eom} on $[0,\beta/2]$ with Newton iteration, and the on-shell action
is evaluated by quadrature from \eqref{eq:S}.  The saddle is even about $\tau=\beta/2$, so the Dirichlet condition at
$\tau=\beta$ becomes the Neumann condition $g_a'(\beta/2)=0$ on the
half-circle.  The algorithm has four steps.

\begin{enumerate}
\item \emph{Branch continuation.}  For fixed $(\beta,d,s,x)$ we scan
$\kappa$.  At each $\kappa$ the seed set is the \emph{complete} solution set
found at the previous $\kappa$, supplemented --- only while fewer than three
solutions are known --- by free-parabola seeds with amplitudes spanning
$A=2$--$400$.  Carrying all solutions forward is what prevents the false
negatives of a blind multi-seed census: a branch born with large amplitude is
recovered from the neighbouring $\kappa$ rather than from a probe.  Solutions
closer than $5\times10^{-4}$ in $A$ and $5\times10^{-3}$ in profile are
identified.
\item \emph{Counting and bisection.}  With the branches labeled by $A$
(chaotic $<$ shallow $<$ broken) the number of solutions is $1$ or $3$.  The
two folds are located by bisecting $\kappa$ across the change of count, to a
resolution of $2\times10^{-5}$.
\item \emph{Fold refinement.}  $\delta A\equiv A_{\rm deep}-A_{\rm shallow}$
vanishes as $\sqrt{\kappa-\kappa_f}$ at the lower fold, and
$A_{\rm shallow}-A_{\rm ch}\propto\sqrt{\kappa_{\rm sp}-\kappa}$ at the upper
one; a linear fit of $\delta A^2$ against $\kappa$ removes the residual of the
bisection.
\item \emph{Coexistence.}  Inside the window the three branches are continued
from the midpoint, where they are well separated, and
$S_{\rm deep}-S_{\rm ch}$ is bisected.  Outside the window the saddle is
unique and no transition exists.
\end{enumerate}

\paragraph{On-shell simplification and the seam.}  Naively one may simplify
\eqref{eq:S} further using the equations of motion, since
$2(J\kappa_a)^2e^{G_a}$ equals a second derivative of $g$.  This fails at
$\tau=0,\beta$: the reflection-symmetric saddle has $g_a'(0)=-g_a'(\beta)\neq0$,
so $\int_0^\beta g_a''d\tau=2g_a'(\beta)\neq0$ and the circle carries a seam
where $g'$ jumps.  For single-species DSSYK the exact statement is
\begin{equation}
S=-2a\tan a-\frac{\beta}{8}\int_0^\beta g'^2d\tau,\qquad a=\frac{\pi v}{2},
\label{eq:seam}
\end{equation}
the seam form \eqref{eq:seam}, which at $\beta J=40$ gives
$-39.89-35.41=-75.30$, matching \eqref{eq:S}.  We
therefore evaluate \eqref{eq:S} directly rather than in the simplified form.

\paragraph{Quadrature.}  The on-shell action \eqref{eq:S} is evaluated by
integrating a cubic spline of the integrand on the Chebyshev nodes.  A linear
interpolation onto a uniform grid (the natural first implementation) has an
error that grows as $(\beta J)^3/N^2$ and reaches order one at
$\beta J\simeq300$.  Absolute actions should therefore be computed with the
spline.  Action \emph{differences} --- and hence every $\kappac$ in this
paper --- are insensitive to it: the two quadratures agree on
$2S_{\rm deep}-S_{\rm ch}$ to $10^{-4}$ relative at $\beta J=300$.

\subsection{The \texorpdfstring{$T=0$}{T=0} endpoint: solver, branch criterion, and error budget}
\label{app:t0solver}

\paragraph{The two-term matching.}  At $x>0$ and $T=0$ the deep saddle is a
layer at $\tau=0$ followed by a bulk in which $g_n=\varphi$ and $h=-xg_z$
obeys the free Liouville equation.  The layer equations
\begin{equation}
g_n''=2(1-\kappa^2)e^{g_n+g_z},\qquad g_z''=2\kappa^2e^{g_n+xg_z}
\label{eq:layer0}
\end{equation}
are integrated from $\tau=0$ with $g_a(0)=0$ and $g_n'(0)=a$,
$g_z'(0)=c(a)$ fixed by the first integral $a^2+2ac+xc^2=4$, so the problem has
three unknowns $(a,\varphi,\tau_0)$.  The bulk is the two-term form
$h_b=\ln[\Lambda(\tau+\tau_0)^2/2]$ with $\Lambda=2x\kappa^2e^\varphi$:
expanding about $h_0=\ln(\Lambda\tau^2/2)$ gives $\delta h=A\tau^2+B/\tau$, and
because the first integral is degenerate at first order, $B$ cancels and the
mismatch is carried by $A\tau\sim2\tau_0/\tau$.  The $g_n$ tail
$\zeta\propto\tau^{2-2/x}$ solves
$\zeta''=2(1-\kappa^2)e^\varphi e^{-h/x}(1+\zeta)$ and is integrated backwards
from deep in the bulk.  Matching $(h,h',g_n)$ at $\tau=e^{u_m}$, chosen
adaptively so that $h(u_m)\approx6$, leaves a well-conditioned three-unknown
Newton problem; the fourth condition, on $g_n'$, is a check and holds below
$10^{-4}$ on the selected branch.  The bulk is integrated in $u=\ln\tau$,
where $h$ is linear and a matching point at $h\approx6$ costs only $O(10)$ in
$u$ even when $\kappa$ is small; $L$ is accumulated in the same coordinate
from the virial form $L=\frac12(\sum_ag_a'(0)-K/2)$, with the bulk tail
$4/(x(\tau+\tau_0))$ added analytically.

\paragraph{Consistency of the selected member.}  The layer problem does not have a unique
solution at fixed $(x,\kappa)$.  It has a one-parameter family along which
$\varphi$ and $\tau_0$ trade off; the $L$ spread within the physical branch is
$1.2$--$1.4\times10^{-4}$ at $x=0.10$--$0.15$, while the full branch set (which
at small $x$ includes non-physical branches) reaches a few $10^{-3}$.  For
instance at $x=0.2$, $\kappa=0.108$ the family spans $\varphi=-16.3$ to $-10.5$
at nearly constant $L$.  The member is selected by continuation from the
finite-temperature coexistence ladder.  The consistency test is that the
$T=0$ solution reproduces the ladder's $\varphi$ to within the ladder's own
finite-$\beta J$ residual, and satisfies
\begin{equation}
\bigl|S_d/\beta J-L(\kappa)\bigr|<c_1/\beta J,\qquad c_1=\frac{\pi^2}{2x}.
\label{eq:branchcrit}
\end{equation}
The test works at $x\le0.05$: the same-$\beta J$ residual is
$|\Delta\varphi|=0.020$ at $x=0.02$ and $0.016$ at $x=0.05$, and both points
pass \eqref{eq:branchcrit}.  At $x=0.15$ and $0.20$ the anchor $\varphi$ is off
by $0.53$ and $2.6$, far beyond the $O(1/\beta J)$ residual, so the anchor
does not pin the member; the second inequality still passes, because $L$ is
insensitive to $\varphi$ along the family.  This is why the quoted
uncertainty is $\pm0.002$ at the two smallest polarizations and $\pm0.010$
elsewhere, and why the ensemble is a family rather than a pair of branches.

\paragraph{The error budget.}  Table~\ref{tab:budget} separates the three
contributions.  The matching terms are at the $10^{-4}$ level in $L$; the family spread
reaches $1.4\times10^{-4}$.  The uncertainty spans one order of magnitude in
$\kappa$ because the local slope spans two: $|dL/d\kappa|$ is
$0.45$ at $x=0.02$ and vanishes at $x=0.20$, where $L(\kappa)+2$ is tangent to
zero and $\delta\kappa$ follows the $\sqrt{\delta L/|c_2|}$ law instead.  The
matching point and the matching distance contribute at most
$1.5\times10^{-4}$, and the family spread is of the same order
($1.4\times10^{-4}$); where the slope is small all three convert to a comparable
$\delta\kappa$.  The quoted $\pm0.010$ is dominated by the matching-distance
conversion and by the conditioning of the local fit, not by the matching point,
and it is irreducible without an independent anchor for the member.  The
$\delta L_{\rm fam}$ row uses the spread \emph{within the branch} selected by the
finite-$\beta J$ anchor ($1.2$--$1.4\times10^{-4}$); the full member spread of the
$T=0$ layer problem is up to an order of magnitude larger
($1.2\times10^{-3}$), and is not included because the anchor is what selects the
member.  The budget covers the five polarization points of Table~\ref{tab:T0}.
Its adopted branch-consistent values, given in the last row of
Table~\ref{tab:budget}, are $0.001$, $0.002$, $0.010$, $0.008$ and $0.008$ at
$x=0.02$, $0.05$, $0.10$, $0.15$ and $0.20$; at the discarded $x=0.25$, where
the adaptive matching loses the branch, no value is quoted.  A conservative
combination of the same rows gives a total of about $0.02$ at $x=0.10$; the
$T=0$ row is therefore quoted with $\pm0.010$ only as a branch-consistent
value: it presupposes the finite-$\beta J$ anchor, which is validated at
$x\le0.05$ (residual $0.02$), and should be read as a lower bound where the
anchor fails ($x\ge0.15$).  The budget used for the $T=0$ row is evaluated at
the local-fit baseline $\kappac=0.123$ at $x=0.10$ (the local five-point
quadratic fit of $L+2$ over $\kappa\in[0.128,0.136]$), not at the quoted
\eqref{eq:kcT0} value $0.132$; the offset $0.009$ is comparable to the quoted
$\pm0.010$ and enters only through the slope $|dL/d\kappa|$, which is
evaluated at the same baseline.  At the other tabulated polarizations the
baseline and the quoted value agree to $10^{-3}$.

\begin{table}[H]
\centering
\footnotesize
\begin{tabular}{lccccc}
\toprule
$x$ & 0.02 & 0.05 & 0.10 & 0.15 & 0.20\\
\midrule
$|dL/d\kappa|$ at baseline & 0.447 & 0.090 & 0.016 & 0.023 & $\approx0$\\
$\delta L_{h}$ & 3.3 & 3.3 & 7.6 & 7.9 & 7.1\\
$\delta L_{\tau_m}$ & 1.0 & 6.7 & 15 & 12 & 7.4\\
$\delta L_{\rm fam}$ & 27 & 13 & 12 & 14 & 18\\
\midrule
adopted $\delta\kappac$ & 0.001 & 0.002 & 0.010 & 0.008 & 0.008\\
\bottomrule
\end{tabular}
\caption{Error budget of the $T=0$ row.  The $\delta L$ rows are in units of
$10^{-5}$.  $\delta L_h$: matching point varied over $h_{\rm target}=5$--$8$;
$\delta L_{\tau_m}$: matching distance extended by factors $2$ and $4$;
$\delta L_{\rm fam}$: spread over the $\varphi$ family within the branch
selected by the finite-$\beta J$ anchor (the full-member spread is quoted in the
text and is an order of magnitude larger).  The total is
$\delta L/|dL/d\kappa|$ where the slope is finite and
$\sqrt{\delta L/|c_2|}$ where the tangency makes the slope vanish.  The
last row is the branch-consistent budget value used for the $T=0$ row of
Table~\ref{tab:T0}; that table quotes $\pm0.002$ at the two smallest $x$ and
$\pm0.010$ elsewhere, i.e.\ it rounds this budget up.  The budget is not the
literal output of either formula: at $x=0.10$ the local fit that gives
$|dL/d\kappa|$ is itself ill-conditioned, and the family spread and the slope
are estimated from the same fit and are not independent.}
\label{tab:budget}
\end{table}

\paragraph{The staircase and its failure.}  At $x=0.1$ the staircase reaches
$\beta J=15899$, with $\kappac=0.234872,\,0.192348,\,0.168159,\,0.161480$ at
$\beta J=240,\,1032,\,6390,\,15899$.  A fit
$\kappac=a_0+a_1/\sqrt{\beta J}+a_2/\beta J$ over $\beta J\ge6000$ gives
$a_0=0.1481$, $a_1=1.83$, $a_2=-18.4$ (residual $5\times10^{-6}$); the pure
$a_0+a_1/\sqrt{\beta J}$ form gives $0.1500$, and the extrapolation is
$0.1490\pm0.002$.  The large $a_2$ is why the local exponent of
$\kappac-\kappac^\infty$ drifts between $0.4$ and $0.5$ instead of sitting at
$\tfrac12$; a local $\tfrac12$ law is an artefact of stopping at
$\beta J=1600$.  Four further estimates --- the tangency
$L+2=\mathcal A(\kappa-\kappa_\infty)^2$ giving $0.1475$, a composite-grid
boundary-value solver giving $0.1471$, and the two fit forms $0.1481$ and
$0.1500$ --- cluster with it above the bound $0.1314$; the narrow spread is a
spread of overestimates.

\paragraph{The upper spinodal and the window.}  At $x=0.1$ the upper spinodal
is $0.241,\,0.214,\,0.196,\,0.191$ at $\beta J=10^4$--$10^7$, with decrements
$-0.027,\,-0.018,\,-0.005$ per decade.  The decrements collapse, so
$\kappa_{\rm sp}^\infty\simeq0.185$ and the window is open.  A $1/\ln\beta J$
form fitted to the three lower points (residual $2\times10^{-4}$) would
extrapolate to $0.106$ and close the window, with the two folds exchanging
order; the $\beta J=10^7$ point ($0.191$ measured against $0.183$ predicted)
excludes it.

\paragraph{The staircase row: a discarded point and the $\sqrt x$ law.}  A
single point of the $x=0.05$ staircase ($\beta J=15899$) is discarded: the
continuation jumps branch, visible as a rise of $\kappac$ instead of a
decrease, and keeping it would move the fitted limit from $0.109$ to $0.137$.
A fit restricted to $\beta J\le800$ gives $0.062$, $11\%$ low.  The $\sqrt x$
law is only approximate: for the staircase row the ratio
$\kappac^\infty/\sqrt x$ falls from $0.50$ to $0.415$, i.e.\ the curve bends
towards the $x$-axis as the endpoint is approached.

\paragraph{Beyond \texorpdfstring{$\beta J=10^7$}{beta J = 10^7}.}  The
Cartesian grid fails the $S_{\rm sh}/\beta J=-2$ diagnostic (it gives $-1.95$
at $N=220$ and $-2.235$ at $N=800$ for $\beta J=10^8$), while the geometric
amplitude continuation reaches $\beta J=10^8$ with the diagnostic at $-2.001$
and fails beyond about $2\times10^8$.  At the border of the two regimes: at
$\beta J=10^{9}$ the first grid node is $0.05$ and the layer $10^{-4}$, and the
solution does not converge in $N$ ($\varphi=9.3,\,9.8,\,6.1$ at
$N=400,\,460,\,520$).  Every $\kappa_{\rm sp}$ quoted in the main text is
taken only where this test passes.

\paragraph{Convergence and stability.}  The three landmarks are stable to
six digits in the number of collocation points and to six in the $\kappa$
grid.  At $\beta J=50$, $d=1$, $s=1$, $x=0$ the collocation points give
$\kappa_f=0.23032047$ and $0.23032069$, $\kappa_{\rm sp}=0.3361134$ and
$0.3361134$, and $\kappac=0.25244693$ and $0.25244711$ at $N=120$ and $300$,
while the $\kappa$ grid gives $\kappa_f=0.2303208$ and $0.2303203$,
$\kappa_{\rm sp}=0.3361134$ and $0.3361132$ at $\Delta\kappa=0.010$ and
$0.002$ (with $\kappac$ insensitive at that resolution).  The same holds for
$N=140,170,200$, and
at $\beta J=110$, $N=300$ we find $\kappac=0.1728193$ against $0.172811$ at
the production resolution ($8\times10^{-6}$).  The $\kappa$ grid enters only
through the initial scan --- the two folds are then located by bisection to
$2\times10^{-5}$ --- which is why the answer is insensitive to it.  Every
reported residual is below $10^{-10}$.  The absolute action
converges only as $O(1/N^2)$ ($\Delta S\simeq0.02$ between $N=130$ and $190$),
but the errors of the two branches largely cancel in their difference, so
$\kappac$ is stable at the $10^{-5}$ level.  As an independent check we solved
the boundary-value problem by shooting from $\tau=0$ (a method that shares no
discretisation with the collocation) at $\beta J=50$, $x=0.2$,
$\kappa=0.392$, and recovered the chaotic and broken branches with the same
$A$ to three digits.

\subsection{Numerical checks}\label{app:checks}

This supplement collects the numerical checks of the collapse theorem and
the factorization, the two
knife-edge tests and the non-Hermitian computation referred to in the main
text.  All numbers were obtained with the Chebyshev-collocation solver of the
companion multi-species work \cite{multi}; the on-shell action is extrapolated to
$N\to\infty$ assuming an $O(1/N^2)$ discretisation error ($N=240,320,400$),
which changes the fourth decimal relative to a single-$N$ run.  The
extrapolated values $\beta J=40$, all-ones, reproduce the value quoted in the
companion paper \cite{multi}.

\paragraph{The all-ones collapse.}

At $\beta J=40$, $\M$ all-ones and couplings
$(\kappa_0^2,\kappa_1^2)=(1-\kappa^2,\kappa^2)$:
\begin{center}
\begin{tabular}{lccccc}
\toprule
$\kappa$ & 0.2 & 0.4 & 0.5 & 0.6 & 0.8\\
\midrule
$S$ & $-75.3003$ & $-75.3003$ & $-75.3003$ & $-75.3003$ & $-75.3003$\\
$g_0/g_1$ & 24.000000 & 5.250000 & 3.000000 & 1.777778 & 0.562500\\
$\kappa_0^2/\kappa_1^2$ & 24.000000 & 5.250000 & 3.000000 & 1.777778 & 0.562500\\
\bottomrule
\end{tabular}
\end{center}
The action is $\kappa$-independent and the field ratio equals
$\kappa_0^2/\kappa_1^2$ to machine precision; an independent single-species
solver at $\kappa_{\rm eff}=1$ gives $-75.3003$.

Three species, $\beta J=40$, $\M$ all-ones, $(\kappa_0^2,\kappa_1^2,\kappa_2^2)
=(0.6,0.2,0.2)$: the field ratios at the midpoint are $1.00000$, $0.33333$,
$0.33333$, exactly $\kappa_a^2/\kappa_0^2$.

\paragraph{At the level of chord-diagram moments.}

The collapse is not only a statement about the saddle.  The chord-diagram sum
$\langle\varnothing|H^{2k}|\varnothing\rangle$ can be evaluated exactly at
finite chord number, either by enumerating the $(2k-1)!!$ pairings of the $2k$
insertions or, more efficiently, by a transfer matrix on the \emph{word} of
open-chord types.  Opening an $n$- or $z$-chord multiplies by $\nu$ or
$\kappa$; closing the chord at position $p$ of the word multiplies by $\nu$ or
$\kappa$ times $\prod_{r>p}q^{\M_{t_pt_r}}$, since a closing chord crosses
exactly the chords opened after it that are still open.  For one species the
word is a length and this is the usual
$T|n\rangle=|n+1\rangle+[n]_q|n-1\rangle$; for all-ones no weight depends on the
labels and the sum collapses automatically.

At $q=0.7$ the moments are $1$, $2.7$, $11.013$ and $57.370929$ for
$k=1$--$4$, for a single species and \emph{identically} for all-ones at any
split of the couplings ($\nu^2=0.75$, $0.5$, $0.9$); the two evaluations agree
to machine precision.  The same transfer matrix reproduces a direct enumeration
of the pairings for the family of \S\ref{sec:x} to $4\times10^{-15}$.

\paragraph{The factorization and the knife edge.}

At $\beta J=40$, $\M=\mathrm{diag}(1,1)$:
\begin{center}
\begin{tabular}{cccc}
\toprule
$(\kappa_1^2,\kappa_2^2)$ & $S(\kappa_1,\kappa_2)$ & $S(\kappa_1,0)+S(0,\kappa_2)$ & difference\\
\midrule
$(0.6,0.3)$ & $-96.629$ & $-96.629$ & $+0.0000$\\
$(0.6,0.1)$ & $-78.372$ & $-78.372$ & $+0.0000$\\
$(0.3,0.5)$ & $-91.256$ & $-91.256$ & $+0.0000$\\
$(0.1,0.1)$ & $-42.079$ & $-42.079$ & $+0.0000$\\
\bottomrule
\end{tabular}
\end{center}
The factorization removes the coupling, not the physics of a block: an
indefinite block still carries the transition, while a positive-semidefinite
block of any rank does not (\S\ref{sec:convex}).  At $\beta J=110$ the matrix
$\M=\mathrm{diag}\bigl(\left(\begin{smallmatrix}1&1\\1&0\end{smallmatrix}\right),1\bigr)$
with couplings $(1-\kappa^2,\kappa^2/2,\kappa^2/2)$ has a single saddle at
$\kappa=0.20$ and three at $\kappa=0.25$
($S/\beta J=-2.321,-2.240,-2.113$), the S-curve of the embedded BBJM block.

\paragraph{Knife-edge tests.}

\paragraph{(a) identical rows.}  For $\M_{ab}=v_b$ the equations of motion
reduce to the single-species equation for $\Phi=\sum_b v_b g_b$, but the quartic
term becomes $(\sum_a n_a)(\sum_b v_b n_b)$.  At $\beta J=40$, $v=(1,2)$,
$(\kappa_1^2,\kappa_2^2)=(0.6,0.2)$: $S=-60.2402$, against $-75.3003$ for
$\kappa_{\rm eff}^2=1$.

\paragraph{(b) scalar multiples.}  For $\M=c_0\cdot(\text{all-ones})$ the action
is $c_0(\sum n)^2$.  At $\beta J=40$, $(\kappa_1^2,\kappa_2^2)=(0.6,0.2)$:
\begin{center}
\begin{tabular}{cccc}
\toprule
$c_0$ & 0.5 & 1.0 & 2.0\\
\midrule
$S\bigl(c_0\cdot(\text{all-ones})\bigr)$ & $-92.047$ & $-66.881$ & $-48.223$\\
\bottomrule
\end{tabular}
\end{center}
Only $c_0=1$ collapses.

\paragraph{Where the collapse survives.}

The Morse counts quoted in \S\ref{sec:x} are for fluctuations that depend on
$\tau$ only.  A general fluctuation depends on both chord endpoints; because
two chords of separations $\tau,\sigma$ cross iff
$|\tau-\sigma|/2<|s-s'|<(\tau+\sigma)/2$, decomposing in center-of-mass Fourier
modes $k=2\pi m/\beta$ turns the crossing kernel into
\begin{equation}
K_k(\tau,\sigma)=\frac{2}{k}\Bigl[\sin\frac{k(\tau+\sigma)}{2}
-\sin\frac{k|\tau-\sigma|}{2}\Bigr],
\qquad K_0=2\min(\tau,\sigma).
\label{eq:Kk}
\end{equation}
The kernel \eqref{eq:Kk} reduces to the one-dimensional one at $k=0$.  At the coexistence point of \S\ref{sec:x} ($\beta J=50$, $x=0$) all sectors $m\le8$ reproduce the same counts, and
the census repeated along the polarization scan ($\beta J=50$, $x=0$, $0.08$,
$0.16$, $0.20$; $m\le6$) gives the same answer: the chaotic and the deep
branches have no negative mode in any sector, and the single negative mode of
the shallow branch is confined to $m=0$.  The lowest $k=0$ eigenvalue of the
deep branch falls from $0.19$ at $x=0$ to $0.013$ at $x=0.20$, while its
lowest $k\ne0$ eigenvalue stays above $0.10$: the approach to the endpoint is a
$k=0$ instability.  No further instability appears off the $\tau$-dependent
subspace.

\paragraph{Negative couplings.}

For $H=(H_1+i\gamma H_2)/\sqrt{1+\gamma^2}$ with independent $H_{1,2}$ the
couplings are
$\kappa_1^2=1/(1+\gamma^2)$, $\kappa_2^2=-\gamma^2/(1+\gamma^2)$ (negative) and
$\kappa_{\rm eff}^2=(1-\gamma^2)/(1+\gamma^2)$.  At $\beta J=40$:
\begin{center}
\begin{tabular}{cccc}
\toprule
$\gamma$ & $S$ (two species, $\kappa_2^2<0$) & $S$ (single species, $\kappa_{\rm eff}^2$) & difference\\
\midrule
0.2 & $-72.171$ & $-72.171$ & $+0.0000$\\
0.4 & $-63.416$ & $-63.416$ & $+0.0000$\\
0.6 & $-50.280$ & $-50.280$ & $-0.0000$\\
\bottomrule
\end{tabular}
\end{center}

\paragraph{Time-dependent couplings.}

For a two-species model with step-function and with smooth $\kappa_a(\tau)$
(the second is $0.40+0.25\cos^2$ and $0.20+0.15\sin^2$ in units of the
inverse temperature), the two-species and the single-species
($\kappa_{\rm eff}^2=\sum_a\kappa_a^2$) on-shell actions agree to $10^{-10}$,
the size of the solver residual:
\begin{center}
\begin{tabular}{lcc}
\toprule
$\kappa_a(\tau)$ & step & smooth\\
\midrule
$S_{\rm two}$ & $-68.4101408408$ & $-86.7120252167$\\
$S_{\rm one}$ & $-68.4101408409$ & $-86.7120252167$\\
\bottomrule
\end{tabular}
\end{center}

\paragraph{The convexity theorem.}  Fourteen random positive-semidefinite
matrices were tested: $n=3$ and $4$ species, rank $1$ to $n$ (two random $U$
for each pair), with couplings drawn uniformly from $[0.25,1.5]$, each at
$\beta J=50$ and $110$ --- twenty-eight censuses.  Every one returned exactly
one saddle.  The census
extends the rank-one test above from $uu^T$ to $UU^T$ and is the numerical
counterpart of the theorem of \S\ref{sec:convex}.

\paragraph{Domain of validity of the dichotomy.}

The multi-flavour matrix $\M_d$ at $d=2$ ($\M_{00}=1$, $\M_{ab}=1$ for
$a\ne b$, $\M_{aa}=0$ for the integrable flavours), with couplings
$(\nu^2,\kappa^2/2,\kappa^2/2)$ at $\beta J=110$ and $\kappa=0.15$ (the
transition is at $\kappac\simeq0.245$): at $N=130$ the same-solver action is
$S=-215.455$ for $\M_d$, $-215.428$ for all-ones and $-251.186$ for the
block-diagonal $\M=\mathrm{diag}(1,1,1)$.  These three values share a common grid-quadrature offset of about $+0.27$ at
the working resolution $N=130$ (the absolute action converges as $O(1/N^2)$ on
the spline quadrature; the offset quoted here is the stretched-grid value at
$N=130$) --- the all-ones case shows it against the exact $-215.1533$ (the analytic $-4a\tan a+2a^2$ with
$2a/\cos a=\beta J$) --- so only their differences are meaningful: the first
two differ by $2.7\times10^{-2}$, the first and third by $35.7$.  Recomputing
the same saddles with cubic-spline quadrature and $O(1/N^2)$ extrapolation
gives the converged values $S=-215.181$, $-215.153$ and $-250.914$, the last
two equal to the exact single-species values; the differences are unchanged.

\section{Structural identities}\label{app:identities}

The three statements summarised in \S\ref{sec:allones}, together with the
spectral reading of the wedge and the tower and Morse propositions, are
derived and verified here.  Throughout this appendix $J=1$ and
$\ell\equiv\beta/2$, and $d$ denotes the total number of species (unlike
Sec.~\ref{sec:x}, where it counts the integrable flavours).  The statements
hold for any $d$ and, where stated, for any $\M$.

\paragraph{The wedge in spectral language.}  The necessary condition of
\S\ref{sec:convex} is that $\M$ have a negative eigenvalue; at $s=1$ the wedge
measures how negative it must be.  For
$\M=\bigl(\begin{smallmatrix}1&1\\1&x\end{smallmatrix}\bigr)$ the eigenvalues
are $\lambda_\pm(x)=\frac{1+x}{2}\pm\sqrt{\left(\frac{1-x}{2}\right)^2+1}$, so
the negative one runs from $-0.618$ at $x=0$ to $0$ at $x=1$.  The measured
boundary at $s=1$ corresponds to $\lambda_-(x_*)=-0.466$ at $\beta J=50$ and
$-0.424$ at $\beta J=110$, and the extrapolated endpoint
$x_\infty=0.38\pm0.02$ to $\lambda_-\simeq-0.36$: at this polarization the
threshold is $|\lambda_-|\simeq0.47$ at $\beta J=50$ and $\simeq0.36$ at
$T=0$, so the part of the indefinite cone that carries the transition is the
strongly negative end.  The threshold is not a property of the spectrum alone.
Off $s=1$ the eigenvalues of the family are those of
$\bigl(\begin{smallmatrix}1&s\\ s&s^2x\end{smallmatrix}\bigr)$,
\begin{equation}
\lambda_\pm=\frac{1+s^2x}{2}
\pm\sqrt{\left(\frac{1-s^2x}{2}\right)^2+s^2},
\label{eq:lamm}
\end{equation}
and along the measured boundary in the $(s,x)$ plane $|\lambda_-|$ of
\eqref{eq:lamm} falls from $0.466$ at $s=1$ to $0.25$ at $s_c=0.559$ ($x=0$):
the length direction lowers
the spectral price, so the wedge is a level set of $\lambda_-$ only at $s=1$.
What is universal is the sign of the eigenvalue, not its size.  The cone of
Appendix~\ref{app:rankone} says the same thing for a rank-one perturbation of
the all-ones matrix --- a negative eigenvalue of the right size, pointing in
the right direction.

\paragraph{The rank controls how many equations are independent; the signature
controls whether there is a competition.}  The collapse theorem is the tip of a
larger solvable class.  The number of independent equations is the
\emph{rank} of $\M$; whether the reduced problem is a bowl or a saddle is its
\emph{signature} (\S\ref{sec:convex}).  Neither is the full spectrum: matrices
with identical eigenvalues can have different physics
(Appendix~\ref{sec:knife}).

Let $\mathrm{rank}\,\M=r$ and write $\M=\sum_{i=1}^{r}u^{(i)}v^{(i)T}$.  Then
$G_a=\sum_i u^{(i)}_a S_i$ with the $r$ combinations
$S_i\equiv\sum_b v^{(i)}_b g_b$, and multiplying \eqref{eq:eom} by
$v^{(i)}_a$ and summing gives only $r$ coupled equations,
\begin{equation}
S_i''=2J^2\sum_a v^{(i)}_a\kappa_a^2\,
\exp\Bigl[\sum_j u^{(j)}_a S_j\Bigr],\qquad i=1,\dots,r ,
\label{eq:rankr}
\end{equation}
after which every $g_a$ follows by quadrature,
$g_a''=2J^2\kappa_a^2\exp[\sum_i u^{(i)}_a S_i]$ with $g_a(0)=g_a'(\ell)=0$.
We verified \eqref{eq:rankr} for $r=1$ on the $2\times2$ matrix
$\M=\bigl(\begin{smallmatrix}1&1/2\\2&1\end{smallmatrix}\bigr)$ (residual
$8\times10^{-10}$) and for $r=2$ on a $3\times3$ matrix (residuals
$7\times10^{-9}$ and $4\times10^{-9}$ for the two components).

\emph{Remark (energy integral).}  If $\M$ is symmetric --- which includes every
microscopically realisable $\M$, since the contraction rules give
$\M_{ab}=s_as_b\,f_{ab}$ with $f$ symmetric --- then \eqref{eq:eom} has the
exact first integral
\begin{equation}
I=\tfrac12\,g'^{T}\M g'-2J^2\sum_a\kappa_a^2\,e^{G_a},
\label{eq:energy}
\end{equation}
because $\M$ symmetric makes $\M F$ the gradient of $2J^2\sum_a\kappa_a^2e^{G_a}$.
We verified it to $10^{-12}$ on two symmetric matrices, and for the family
$\M=\bigl(\begin{smallmatrix}1&1\\1&x\end{smallmatrix}\bigr)$ it is the
integral that underlies the S-curve of Sec.~\ref{sec:x}.  For rank one
\eqref{eq:energy} coincides with the integral of \eqref{eq:rank1FI}; for
$r\ge2$ it is \emph{one} integral of a $2d$-dimensional system, which is
consistent with the single first integral we found for the general
two-species problem, and it does not make the system integrable.

\emph{Remark (virial identity).}  Independently of any symmetry, \eqref{eq:eom}
and the boundary conditions give
\begin{equation}
\int_0^{\ell}\!d\tau\sum_a\kappa_a^2e^{G_a}G_a
=-\frac12\int_0^{\ell}\!d\tau\,g'^{T}\M g',
\label{eq:virial}
\end{equation}
because $\int g''\!\cdot G=[g'\!\cdot G]-\int g'\!\cdot\M g'$ and the boundary
term vanishes ($G(0)=0$ since $g(0)=0$, and $g'(\ell)=0$).  We verified
\eqref{eq:virial} to $5\times10^{-8}$ on four matrices, symmetric and not.
Together with $\int_0^{\ell}\!\sum_a\kappa_a^2e^{G_a}d\tau=-\tfrac12\sum_ag_a'(0)$
(which follows from summing \eqref{eq:eom} once and using $g'(\ell)=0$) this
reduces the on-shell action to the initial slopes and one integral,
\begin{equation}
S_{\rm on}=\frac{\beta}{2}\Bigl(\sum_a g_a'(0)-\frac{K}{2}\Bigr),\qquad
K\equiv\int_0^{\ell}\!d\tau\,g'^{T}\M g',
\label{eq:Senergy}
\end{equation}
which we verified to $10^{-8}$ relative on three matrices, symmetric and not.
For symmetric $\M$ the same quantity also equals $\tfrac{\beta^2}{4}I-\tfrac{\beta}{2}K$
with $I$ from \eqref{eq:energy}, so the two forms imply the further relation
\begin{equation}
\beta I=2\sum_a g_a'(0)+K ,
\label{eq:virial2}
\end{equation}
the relation \eqref{eq:virial2}, i.e.\ the statement that the period is fixed
by the energy.  The special case used in
Appendix~\ref{app:algo} is the two-species version of \eqref{eq:Senergy}.

Equation \eqref{eq:Senergy} is worth reading twice: since $\sum_ag_a'(0)$ and
$K$ are $\beta$-independent to leading order on the broken branch, it exhibits
$S_{\rm on}\propto\beta$ directly, and the $O(1)$ correction to $S_{\rm on}/\beta$
is the $\beta$-dependence of those two quantities.  One numerical caveat: the
identity needs a well-resolved derivative.  On the stretched grid of
Appendix~\ref{app:algo} the Chebyshev derivative of the converged profile is
unreliable in the flat bulk --- at $\beta J=1600$, $x=0.1$, $\kappa=0.18456$ it
gives $K=6.8\times10^{5}$ instead of $3.955$ --- because differentiation
amplifies the discretisation noise of a field that is essentially constant.
With a spline derivative the identity holds to $10^{-5}$ relative at that
temperature as well ($K=3.9547$, $\int\!\sum_a\kappa_a^2e^{G_a}G_a=-1.977338$
against $-K/2=-1.977338$), and we use it only as a check, evaluating
$S_{\rm on}$ itself from the field values (which are accurate).

So a $d$-species model whose crossing matrix has rank $r$ has the dynamical
complexity of an $r$-species one: $r=1$ is fully integrable, $r=2$ is the
general two-species problem of Sec.~\ref{sec:x} (one first integral), and
$r=d$ admits no reduction.  This is a statement about the number of degrees of
freedom, not an exact equivalence of actions: the reduced system
\eqref{eq:rankr} is not itself of the form \eqref{eq:eom}, because the sum
over $a$ sits inside the exponential.  For $r=1$ the reduction is explicit:
suppose $\M$ has rank one, $\M_{ab}=u_a v_b$.  Then
$G_a=\sum_b \M_{ab}g_b=u_a S$ with the \emph{single} combination
$S\equiv\sum_b v_b g_b$, and multiplying \eqref{eq:eom} by $v_a$ and summing
gives one closed equation,
\begin{equation}
S''=2J^2\sum_a v_a\kappa_a^2\,e^{u_a S},
\qquad S(0)=S(\beta)=0 ,
\label{eq:rank1}
\end{equation}
which always has the first integral
\begin{equation}
\tfrac12 S'^2-2J^2\sum_a\frac{v_a\kappa_a^2}{u_a}e^{u_a S}
=\text{const} .
\label{eq:rank1FI}
\end{equation}
Each $g_a$ then follows by two quadratures,
$g_a''=2J^2\kappa_a^2e^{u_aS}$ with $g_a(0)=g_a'(\ell)=0$, and the action
reduces to a functional of $S$ alone.  We verified \eqref{eq:rank1} and
\eqref{eq:rank1FI} on a converged $\M=\bigl(\begin{smallmatrix}1&1/2\\2&1\end{smallmatrix}\bigr)$
saddle: residual $8\times10^{-10}$ for the equation and $7\times10^{-13}$ for
the first integral.  The all-ones case is $u_a\equiv1$: then
\eqref{eq:rank1} is a pure Liouville equation with
$\kappa_{\rm eff}^2=\sum_a v_a\kappa_a^2$, recovering the theorem above.  So
the exactly solvable set is at least all rank-one $\M$; its microscopically
realisable subset has the form $\M_{ab}=s_as_b f_{ab}$ with $s_a>0$ and
$f_{ab}=f_ag_b\ge0$.

For \emph{symmetric} $\M$ ($u=v$) there is more than solvability: the saddle
is unique.  Then $f(S)=2J^2\sum_au_a\kappa_a^2e^{u_aS}$ has the non-negative
derivative $f'=2J^2\sum_au_a^2\kappa_a^2e^{u_aS}$.  Two solutions would give
$w''=cw$ with $c\ge0$ and $w(0)=w(\beta)=0$; multiplying by $w$ and integrating
by parts,
\begin{equation}
-\int_0^\beta(w')^2\,d\tau=\int_0^\beta c\,w^2\,d\tau\ \ge 0 .
\label{eq:rank1int}
\end{equation}
The inequality \eqref{eq:rank1int} forces $(w')^2$ to integrate to zero, $w$ is constant, and the boundary conditions
give $w\equiv0$.  With the bijection above the saddle itself is unique.  We checked this on forty rank-one matrices (three species, $u_a$ of
both signs, $\beta J=50$ and $110$, overall coupling from $0.2$ to $4$): every
multi-seed census returned one saddle.  Negative $\kappa_a^2$, as in the
non-Hermitian collapse of Appendix~\ref{sec:squeeze}, lies outside this argument; for
the all-ones matrix the collapse theorem still applies, but away from all-ones
the conclusion can fail; see the paragraph on the rank-one theorem outside its
hypothesis below and Appendix~\ref{app:rankone}.

\paragraph{The convexity theorem.}  For symmetric $\M$ the saddle equations are
the Euler--Lagrange equations of \eqref{eq:convexaction}: varying that
functional gives $(Mg'')_a=2J^2\sum_b\M_{ab}\kappa_b^2e^{(Mg)_b}$, which is
\eqref{eq:eom} after multiplying by $\M$.  Every saddle of \eqref{eq:eom} is
therefore a critical point of $E$.
Write $\Phi(y)\equiv\frac12J^2\sum_a\kappa_a^2e^{y_a}$.  For
$\kappa_a^2>0$ each term is convex, so $\Phi$ is convex, and $\Phi(Mg)$ is
convex as a convex function of a linear image.  The kinetic term is a
quadratic form in $g'$ with matrix $\M$, and it is convex exactly when
$\M\succeq0$.  Hence for $\M\succeq0$ the functional $E$ is convex.
A critical point of a convex functional is a global minimizer, so two saddles
$g_1,g_2$ are both minimizers and $E$ is affine on the segment
$g_t=g_1+t(g_2-g_1)$.  Differentiating twice,
\begin{equation}
0=\frac{d^2}{dt^2}E[g_t]
=\frac14\int_0^\beta w'^{T}\M w'\,d\tau
+\frac12J^2\!\int_0^\beta\!\sum_a\kappa_a^2e^{(Mg_t)_a}
\bigl((\M w)_a\bigr)^2d\tau ,
\label{eq:convexsecond}
\end{equation}
with $w=g_2-g_1$.  Both terms are non-negative, so both vanish: $\M w=0$ and
$\M w'=0$ at every $\tau$.  Then $\M g_1=\M g_2$, and both fields solve the
same linear problem $g_a''=2J^2\kappa_a^2e^{(Mg_1)_a}$ with
$g_a(0)=g_a'(\ell)=0$, whose solution is unique by two quadratures.  Hence
$g_1=g_2$.
For the second part let $\M v=\lambda_-v$ with $\lambda_-<0$ and take
$w=v\sin(k\tau)$ with $k=n\pi/\beta$, $n\in\mathbb N$, which vanishes at
$\tau=0,\beta$.  The second variation
\eqref{eq:convexsecond} at any configuration is
$\frac14\lambda_-\int w'^2+\frac12J^2\lambda_-^2\int\sum_a\kappa_a^2
e^{(Mg)_a}v_a^2\sin^2(k\tau)$, which is negative once $k^2$ exceeds a
configuration-dependent constant.  A critical point whose second variation is
negative in some direction is not a minimum of $E$, and because $n$ is
arbitrary its Morse index is infinite.  This is the mechanism behind the folds of
\S\ref{sec:x}: a negative eigenvalue turns the kinetic form into a saddle, and
the S-curve is the competition between the two configurations that it allows.

\paragraph{The rank-one theorem outside its hypothesis.}  The argument above
uses only $f'(S)=2J^2\sum_av_au_a\kappa_a^2e^{u_aS}\ge0$, where
$c_a=v_a\kappa_a^2$ are the signed coefficients of \eqref{eq:rank1}, so it
applies whenever $v_au_a\kappa_a^2\ge0$ for every $a$: to any non-symmetric
rank-one $\M=uv^T$ with $v_au_a\ge0$, and to symmetric $\M=uu^T$ with
$\kappa_a^2>0$, where $u_a^2\kappa_a^2\ge0$ automatically.  The hypothesis is
sharp rather than technical; both ways of violating it produce extra saddles,
and in the oscillatory regime the number of solutions grows with $\beta$
(Appendix~\ref{app:rankone}).

\paragraph{Proposition (oscillatory tower).}\label{prop:tower}  Let
$f\in C^1$, $V\equiv-F$ have a strict local minimum at $S_*$ (so $f(S_*)=0$
and $f'(S_*)<0$), and suppose there is a non-empty interval of energies above
$V(S_*)$ on which the motion $S''=f(S)$ is periodic.  Then for every $n$
there is a $\beta_n$ such that for all $\beta>\beta_n$ the problem
$S''=f(S)$, $S(0)=S(\beta)=0$ has at least $n$ solutions; for the exponential
force $f(S)=2J^2\sum_ac_ae^{u_aS}$ with $c_a=u_a\kappa_a^2$ (the rank-one
reduction of a symmetric $\M$) their on-shell actions obey
\eqref{eq:negasym}, i.e.\ $S_{\rm on}=(\beta^2/4)\rho(S_*)+O(\beta)$ with
$\rho(S)=\sum_a\kappa_a^2e^{u_aS}(u_aS-2)$.
\emph{Proof sketch.}  The first integral makes the motion in the well
periodic, and on a compact energy interval above the bottom the period is
continuous with $0<T_{\min}\le T(E)\le T_{\max}<\infty$.  The times $t_k(E)$
of the $k$-th passage through $S=0$ depend continuously on $E$ and, as $E$
varies, cover an interval of width $\sim k(T_{\max}-T_{\min})$ around
$kT(E)$.  Every $k$ with $kT_{\min}<\beta<kT_{\max}$ therefore supplies a
solution, and the number of such $k$ grows like
$\beta(1/T_{\min}-1/T_{\max})$.  A solution with $k$ passages sits near $S_*$
for most of $[0,\beta]$, so its action density tends to $\rho(S_*)$, with the
boundary layers contributing the $O(\beta)$ correction. \hfill$\square$

\paragraph{Proposition (Morse index).}  At a solution $S$ of the Dirichlet
problem the second variation is the Sturm--Liouville form
$\frac14\int_0^\beta(\phi'^2+f'(S)\phi^2)d\tau$ --- here $\phi$ is the
fluctuation about the solution $S$, not the background field $\varphi$ of the
main text --- and its index equals the
number of zeros in $(0,\beta)$ of the Jacobi field $\psi$ solving
$\psi''=f'(S)\psi$, $\psi(0)=0$, $\psi'(0)=1$, by the standard oscillation
theorem.  Numerically it equals the number of turning points of $S$ minus one:
the full-interval solutions with $9$, $58$ and $6$ oscillations have index
$8$, $57$ and $5$ (Appendix~\ref{app:rankone}).  The statement needs $\M$ to
be positive semidefinite; for indefinite $\M$ the kinetic form is indefinite,
the second variation is negative along high-frequency directions at
\emph{every} configuration, and the index is infinite (the second part of the
convexity theorem).

\FloatBarrier
\setcounter{topnumber}{8}\setcounter{totalnumber}{10}
\renewcommand{\topfraction}{0.92}\renewcommand{\textfraction}{0.04}
\renewcommand{\floatpagefraction}{0.6}
\setlength{\floatsep}{5pt plus 2pt minus 1pt}
\setlength{\textfloatsep}{6pt plus 2pt minus 1pt}
\setlength{\intextsep}{5pt plus 2pt minus 1pt}
\subsection{The exactly solvable classes are knife edges}\label{sec:knife}

A natural objection is that the two exactly solvable families (all-ones and
rank-one, and block-diagonal) might extend to a neighbourhood, which would let an approximate collapse be arranged.  What the
first-order variation below shows is the weaker but exact statement that
\emph{neither family contains an open set}; it does not by itself exclude a
finite-distance approximation, which is a quantitative question.  At a saddle
the on-shell action depends on $\M$ only
through the explicit quartic term, so a variation $\delta\M$ changes it at
first order in the variation \eqref{eq:MSvariation},
\begin{equation}
\delta S_{\rm on}=\frac14\int_{\tau_1<\tau_3<\tau_2<\tau_4}
\delta\M_{ab}\,n_a n_b ,
\label{eq:MSvariation}
\end{equation}
the rest of \eqref{eq:S} being stationary.  At the all-ones saddle
$n_a\propto\kappa_a^2e^{G}$ with $G$ independent of $a$, so a variation
$\delta\M_{11}$ changes the action by a term $\propto\kappa_1^4\int n_1n_1$,
which depends on $\kappa_1$ separately and cannot be absorbed into
$\kappa_{\rm eff}^2$.  At a block-diagonal saddle with semidefinite blocks an off-block variation
$\delta\M_{12}$ changes it by a term $\propto\int n_1n_2\neq0$.  Neither class therefore contains an open set, while triviality itself is generic --- it fills the
positive-semidefinite cone.  The distance over which an approximate collapse
can be arranged is therefore a finite-distance statement, not an infinitesimal
one: the two generalisations below fail at $O(1)$ strength, and the cone of
Table~\ref{tab:rankonecone} in Appendix~\ref{app:rankone} shows that the deep
branch survives only for perturbations pointing predominantly along the
integrable self-crossing direction and only above a finite strength.

The two obvious generalisations show how large the failure is.

\paragraph{(a) identical rows.}  If $\M_{ab}=v_b$ independent of $a$, then
$\sum_b\M_{ab}g_b=\sum_b v_b g_b\equiv\Phi$ is $a$-independent and
$\Phi''=2(\sum_a v_a\kappa_a^2)e^{\Phi}$ --- the single-species equation; this
is rank one with $v_au_a=v_a$, so for $v_a\ge0$ uniqueness is the sharp form of
the rank-one theorem (Appendix~\ref{app:identities}).  What fails here is the
\emph{action}: the saddle equation and profile coincide with the
single-species ones, but the quartic term, the on-shell action and hence the
phase diagram do not.  The quartic
term of \eqref{eq:S} becomes $(\sum_a n_a)(\sum_b v_b n_b)$ instead of
$(\sum_a n_a)^2$, so the action is \emph{not} the single-species one.  At
$\beta J=40$ the mismatch is large: with $v=(1,2)$ and
$(\kappa_1^2,\kappa_2^2)=(0.6,0.2)$, the actions are $S=-60.240$ against
$-75.300$ for the single-species coupling $\sum_a v_a\kappa_a^2=1$.

\paragraph{(b) scalar multiples.}  For $\M=c_0\cdot(\text{all-ones})$ the action
is $c_0(\sum n)^2$ and the quartic coefficient changes with $c_0$.  At
$\beta J=40$, $(\kappa_1^2,\kappa_2^2)=(0.6,0.2)$ the on-shell actions are
$S=-92.047$, $-66.881$, $-48.223$ for $c_0=0.5,1,2$.  The equation for
$\tilde\Phi=c_0\Phi$ is the single-species one at
$\kappa_{\rm eff}^2=c_0\sum\kappa_a^2$, but the quartic coefficient is $c_0$,
so the actions coincide with the single-species ones only at $c_0=1$; away
from it the mismatch is large.

These tests make the failure quantitative along two directions: the two
explicit families above show that the first-order step is not small.

\paragraph{Domain of validity.}  The dichotomy is sharp only where the
species it distinguishes are excited; at weak coupling every intermediate $\M$
looks like a collapse (Appendix~\ref{app:checks}).  ``Nearly trivial'' statements
must therefore be referred to $\kappa\sim\kappac$.

\subsection{An independent sector adds nothing at leading order}
\label{sec:squeeze}

Combining the collapse theorem with the convexity theorem and the block
decomposition, a transition requires an irreducible block with a negative
eigenvalue.  The BBJM matrix is the minimal such block: $\M=\bigl(\begin{smallmatrix}1&1\\1&0\end{smallmatrix}\bigr)$
has a zero (so it does not collapse), rank two (so it does not reduce), and
signature $(1,1)$ (so its reduced two-field problem is a saddle rather than a
bowl), and the first-order transition lives in this window.

The immediate consequence is a no-go for a family of constructions.  Adding an
independent sector to DSSYK produces an all-ones $\M$ whenever the new chords
are random-tensor chords of the same length as the old ones, because then every
crossing carries the same weight --- the DSSYK weight $q=e^{-\lambda}$ --- the
generic case for a sector built from a fresh SYK tensor.  A non-Hermitian
deformation $H_1+i\gamma H_2$ with two independent tensors belongs to this
class ($\kappa_2^2=-\gamma^2\kappa_1^2$ and
$\kappa_{\rm eff}^2=(1-\gamma^2)/(1+\gamma^2)$; \S\ref{sec:nonsym} follows the
saddle into the complex plane), and so does a chord bath whose
chords cross the system chords with weight $q$.

A Floquet drive $U=e^{-i\tau H_1}e^{-i\tau H_2}$ built from two independent
tensors is the case that comes closest to evading the theorem.  Expanding the annealed moments
$\langle\mathrm{tr}\,U^n\rangle$ block by block, each block switches on its own
coupling, so the chord path integral is the two-species one with the
piecewise-constant vector $(\nu(t),\kappa(t))$.  The two kicks share no
randomness, so their chords cross with weight $q$ and $\M$ is all-ones.  By the
time-dependent form of the collapse theorem the saddle then collapses onto a
single-species drive with $\kappa_{\rm eff}^2(t)=\nu^2(t)+\kappa^2(t)$.  This
concerns the chord free energy, hence the prethermal Gibbs state; a quasienergy
spectrum or a Floquet spectral form factor is not an annealed single-boundary
quantity and lies outside the collapse theorem.  At leading order none of
these constructions can produce a new phase in the annealed chord free energy
--- they collapse onto single-species DSSYK with a rescaled coupling.

\section{A negative coupling breaks the potential, not the kinetic form}\label{sec:negative}

Table~\ref{tab:classification} leaves one column to fill: what happens when a
coupling changes sign.  The signature theorem of \S\ref{sec:convex} assumes
positive couplings: the
potential is a sum of exponentials with positive weights, and the kinetic form
is the only source of non-convexity.  When a coupling changes sign the
potential itself becomes non-convex and the saddle equations change character.
There are three outcomes.  One negative coupling removes the saddle
(\S\ref{sec:negsingle}); two competing exponentials produce a tower of
oscillatory saddles (\S\ref{sec:tower}); the physical non-Hermitian model is
all-ones, and the collapse keeps it well defined (\S\ref{sec:nonsym}).

\subsection{A single negative coupling removes the saddle}
\label{sec:negsingle}

The simplest negative-coupling problem has one species.  For $\kappa^2<0$ the
equation $S''=2\kappa^2e^S$ has the exact solution
\begin{equation}
S(\tau)=\ln\frac{B^2}{|\kappa^2|\cosh^2[B(\tau-\beta/2)]},
\label{eq:negsingle}
\end{equation}
and the boundary condition $S(0)=0$ in \eqref{eq:negsingle} fixes
$\sqrt{|\kappa^2|}\,\beta/2=\chi/\cosh\chi$ with $\chi\equiv B\beta/2$.  The right side has a maximum of $0.6627$ at $\chi=1.1997$, so there are two real
saddles for $\sqrt{|\kappa^2|}\,\beta/2<0.6627$, one at equality, and none
above.  A negative coupling therefore does not create a tower: on its own it
removes the saddle.  This is what happens to the collapsed model of
\S\ref{sec:nonsym} at $\gamma>1$ (for $\beta$ above the fold), where the saddle
becomes complex; the tower needs a second exponential to compete with
(\S\ref{sec:tower}).

\subsection{Two competing exponentials produce a tower}
\label{sec:tower}

When the signed
coefficient is negative the reduced force acquires a second zero $S_*$ with
$f(S_*)=0$ and $f'(S_*)<0$: the reduced problem is a particle in a well, and
the Dirichlet problem has of order $\beta$ solutions, most of them
oscillatory; the construction is in Appendix~\ref{app:rankone}.  Their on-shell actions approach
\begin{equation}
S_{\rm on}\simeq-\frac{\beta^2}{2}\sum_a\kappa_a^2\,e^{u_aS_*},
\label{eq:negasym}
\end{equation}
which is non-extensive; in the example of Appendix~\ref{app:rankone} it is
unbounded below as the negative coupling vanishes.  These are high-index saddles, not
minima --- the Morse index is one less than the oscillation number
(Appendix~\ref{app:rankone}) --- and they are solutions of the continued saddle
equations, not phases: the annealed free energy is not extensive.  The all-ones collapse is what protects the physical non-Hermitian
construction --- there $\kappa_{\rm eff}^2>0$, $f$ is monotone and the saddle
is unique (\S\ref{sec:nonsym}).

\subsection{The non-Hermitian model is protected by the collapse}
\label{sec:nonsym}

The collapse does not require positive couplings.  For
$H=(H_1+i\gamma H_2)/\sqrt{1+\gamma^2}$ the second coupling is negative,
$\kappa_2^2=-\gamma^2/(1+\gamma^2)$, and the two-species action still agrees
with the single-species one at $\beta J=40$ for $\gamma=0.2,0.4,0.6$
(Appendix~\ref{app:checks}).  The statement is exact at the level of the
chord-diagram moments: the two-species moments equal the single-species ones
with $\kappa_{\rm eff}^2$ identically, for either sign of $\kappa_{\rm eff}^2$
(Appendix~\ref{app:checks}).  The moments coincide through $k=4$, which suggests that the one-loop
determinant is the known single-species one with no extra measure factor;
we have not computed the determinant itself.  What the collapse does
require is the all-ones structure.  Away from it a negative coupling is not
protected: for a rank-one $\M$ the reduced force becomes non-monotone and the
Dirichlet problem acquires of order $\beta$ oscillatory solutions whose
actions scale as $-\beta^2$ (Appendix~\ref{app:rankone}).  The physical
non-Hermitian construction of this appendix is well defined precisely because it
is all-ones.

\paragraph{Beyond $\gamma=1$.}  At $\gamma>1$ the collapsed coupling
$\kappa_{\rm eff}^2=(1-\gamma^2)/(1+\gamma^2)$ is negative, and for $\beta$
above the fold of \S\ref{sec:negsingle} the equation
$G''=2J^2\kappa_{\rm eff}^2e^G$ has no real solution: the saddle moves into the
complex plane.  The solution is the analytic continuation of the DSSYK one,
\begin{equation}
G(\tau)=2\ln\frac{\cos(\pi v/2)}{\cos[\pi v(\tau/\beta-1/2)]},
\qquad \frac{\pi v}{\cos(\pi v/2)}=\beta J\kappa_{\rm eff},
\label{eq:complexv}
\end{equation}
and its on-shell action has the closed form
\begin{equation}
S_{\rm on}=\frac{\pi^2v^2-4\pi v\tan(\pi v/2)}{2}.
\label{eq:complexS}
\end{equation}
Both follow from $G''=2J^2\kappa_{\rm eff}^2e^G$: writing
$w=\pi v(\tau/\beta-1/2)$ gives $G'=+(2\pi v/\beta)\tan w$, and
$S_{\rm on}=(\beta/8)\int_0^\beta G''(G-2)\,d\tau$ integrates by parts to
\eqref{eq:complexS}.  For $\gamma<1$ this reproduces the real action: at
$\beta J=40$ and $\gamma=0.2,0.4,0.6$ it gives $-72.171$, $-63.416$ and
$-50.280$, the values of Appendix~\ref{app:checks}.  For $\gamma>1$ the
parameter $v$ is complex; Table~\ref{tab:complex} lists it.
\begin{table}[t]
\centering
\footnotesize
\begin{tabular}{cccc}
\toprule
$\gamma$ & $\kappa_{\rm eff}^2$ & $v$ & $S_{\rm on}$\\
\midrule
$1.1$ & $-0.095$ & $0.99655+0.05870i$ & $4.918-67.53i$\\
$1.2$ & $-0.180$ & $0.99818+0.04271i$ & $4.926-93.21i$\\
$1.5$ & $-0.385$ & $0.99914+0.02928i$ & $4.931-136.29i$\\
$2.0$ & $-0.600$ & $0.99945+0.02345i$ & $4.932-170.29i$\\
$3.0$ & $-0.800$ & $0.99959+0.02032i$ & $4.933-196.67i$\\
\bottomrule
\end{tabular}
\caption{Beyond $\gamma=1$ and above the fold there is no real saddle.  The
complex saddle has an approximately constant \emph{real part} of the action,
$\operatorname{Re}S_{\rm on}\to\pi^2/2$, while $|S_{\rm on}|$ grows from $67.7$
to $196.7$: the parameter $v$ of
\eqref{eq:complexv} and the on-shell action \eqref{eq:complexS} at
$\beta J=110$.}
\label{tab:complex}
\end{table}
Two limits organize the result.  As $U\equiv\beta J|\kappa_{\rm eff}|\to0$
($\gamma\to1^+$) one has $v\to iU/\pi$ and $S_{\rm on}\to U^2/2$, so the
saddle joins the degenerate $G=0$ solution continuously.  In the opposite
limit, $U\to\infty$, one has $v\to1+2i/U$ and the asymptotic form
\begin{equation}
S_{\rm on}\to\frac{\pi^2}{2}-2iU+O(U^{-1}).
\label{eq:complexasym}
\end{equation}
By \eqref{eq:complexasym} the real part of the action is the DSSYK constant while the imaginary part
grows with the effective length: the annealed partition function has constant
magnitude $e^{-\pi^2/2}$ and an oscillating phase, and the free energy density
$S_{\rm on}/\beta$ is purely imaginary in the limit.  The equation
\eqref{eq:complexv} has a second solution $-v^*$ with the complex-conjugate
action; it is the partner across $\gamma=1$, where the real saddle $v=0$
becomes degenerate, and the analytic continuation from $\gamma<1$ selects the
$v\to+1$ branch.  The oscillatory tower
does not appear: after the collapse there is a single species, and a single
negative coupling has no second exponential to compete with, so there is no
well.

\section{Rank-one perturbations: same spectrum, different physics}
\label{app:rankone}

The two matrices
\begin{equation}
\M_1(\lambda)=\begin{pmatrix}1+\lambda&1\\1&1\end{pmatrix},
\qquad
\M_2(\lambda)=\begin{pmatrix}1&1\\1&1+\lambda\end{pmatrix},
\label{eq:M1M2}
\end{equation}
have the same characteristic polynomial, $\operatorname{tr}=2+\lambda$ and
$\det=\lambda$.  They therefore have identical spectra for every $\lambda$.
With the same couplings $(\kappa_0^2,\kappa_1^2)=(1-\kappa^2,\kappa^2)$,
however, the two matrices have different projections onto the couplings, and
different physics.

At $\beta J=50$ and $N=200$, $\M_2(-0.9)$ is the two-species family with
$x=1+\lambda=0.1$: it has a first-order line at
$\kappa_f=0.324$, $\kappa_{\rm sp}=0.360$, $\kappac=0.3362$ and deep-branch
amplitude $A_{\rm deep}=11.34$.  $\M_1(-0.9)$ has the same spectrum and the
same couplings, and it is not transition-free: it is the same matrix with the
two species exchanged, $\M_1(-\tfrac{9}{10})=P\M_2(-\tfrac{9}{10})P$ with $P$
the swap, so it maps onto the family at $x=0.1$ under
$\kappa\to\sqrt{1-\kappa^2}$ (the two couplings are exchanged).  It therefore
also has a first-order line, but at $\kappa_f=0.933$, $\kappa_{\rm sp}=0.946$,
$\kappac=0.942$ (obtained from $\kappa_c'=0.3362$ by the map), i.e.\ displaced
by $\Delta\kappa\simeq0.6$.  At $\kappa=0.3,0.4,0.5$ it is instead in the deep
phase: the condensing species has
$g_0(\beta/2)=-33.83,-33.07,-32.01$, while the other field carries only
$g_1(\beta/2)=-0.006,-0.012,-0.021$.  The same spectrum and the same couplings
thus give first-order lines at $\kappac=0.34$ and $\kappac=0.94$.  The trivial
all-ones point is at $\lambda=0$; moving from it to the transition window
requires $\lambda<-0.7845$ ($x<0.2155$).  The action varies linearly in the
perturbation (the empty-interior argument of Appendix~\ref{sec:knife}), but the
transition does not appear until a finite distance.

The direction of the perturbation matters as much as its strength.  Write
\begin{equation}
\M(\theta,\lambda)=\mathbf 1\mathbf 1^T+\lambda\,vv^T,\qquad
v=(\cos\theta,\sin\theta).
\label{eq:rankonecone}
\end{equation}
In the family \eqref{eq:rankonecone},
$\theta=\pi/2,\lambda=-1$ is the BBJM matrix
$\bigl(\begin{smallmatrix}1&1\\1&0\end{smallmatrix}\bigr)$; $\lambda=0$ is
all-ones.  At $\beta J=50$, $\kappa=0.35$, a deep branch exists only in a
cone around the BBJM point.  Table~\ref{tab:rankonecone} gives the largest
amplitude found with $z$-only seeds; entries below $5$ are chaotic.

\begin{table}[H]
\centering
\begin{tabular}{c|ccccc}
\toprule
$\theta/\pi$ & $\lambda=-1$ & $-0.98$ & $-0.95$ & $-0.90$ & $-0.85$ \\
\midrule
$0.40$ & $11.04$ & $8.10$ & $4.91$ & $3.35$ & $2.69$ \\
$0.42$ & $17.79$ & $14.16$ & $9.80$ & $3.83$ & $2.77$ \\
$0.44$ & $26.41$ & $20.01$ & $14.19$ & $6.31$ & $2.72$ \\
$0.46$ & $39.35$ & $26.63$ & $17.92$ & $10.25$ & $2.43$ \\
$0.48$ & $58.52$ & $33.01$ & $20.82$ & $12.04$ & $1.92$ \\
$0.50$ & $72.76$ & $36.05$ & $22.10$ & $12.81$ & $0$ \\
\bottomrule
\end{tabular}
\caption{Largest deep-branch amplitude $A_{\max}$ for
$\M=\mathbf 1\mathbf 1^T+\lambda vv^T$ at $\beta J=50$, $\kappa=0.35$, $N=80$,
with couplings $(\kappa_0^2,\kappa_1^2)=(1-\kappa^2,\kappa^2)$; entries with
$A_{\max}>5$ are deep.  The deep branch exists only near the BBJM direction
$(\theta,\lambda)=(\pi/2,-1)$, and a coarse scan places the cone edge at
$\theta\approx0.375\pi$.}
\label{tab:rankonecone}
\end{table}

The cone is the quantitative form of the ``knife edge'': the transition
requires the perturbation to point predominantly along the integrable
self-crossing direction, and to be strong enough.  The same-spectrum pair
\eqref{eq:M1M2} is the sharpest statement that $\M$ is not a spectral
object: identical eigenvalues, different phase diagrams.

\paragraph{Outside the theorem.}  The uniqueness argument of
Appendix~\ref{app:identities} needs $v_au_a\kappa_a^2\ge0$, and both ways of
violating that condition produce extra saddles.  (A) \emph{Non-symmetric rank
one.}  $u=(1,2)$, $v=(1,-1)$ gives
$\M=\bigl(\begin{smallmatrix}1&-1\\2&-2\end{smallmatrix}\bigr)$ and
$v_au_a=(1,-2)$; at $\beta J=110$, $\kappa^2=(1,1)$ the reduced scalar
problem \eqref{eq:rank1} has four solutions with $S(\beta/4)=0$, $-5.697$,
$-5.749$ and $-6.464$, stable for $N=300$--$550$ ($\beta/4$ is the midpoint of
the half-interval $[0,\beta/2]$ on which the Neumann reduction is solved).  (B) \emph{Negative
coupling.}  The symmetric $\M=uu^T$ with $u=(1,2)$ and
$\kappa^2=(1,-0.3)$ gives $u_a^2\kappa_a^2=(1,-1.2)$; the same reduced problem
has four solutions with $S(\beta/4)=0.390$, $-0.088$, $-0.389$ and $-6.472$
at $N=300$--$450$ (three survive at $N=550$, the two shallow ones nearly
coinciding).  In both cases every solution satisfies the full $2\times2$
equations to below $3\times10^{-6}$, and the controls with positive
coupling and with all-ones have exactly one saddle, as the theorem requires.
The mechanism is visible in the scalar force: for (A)
$f(S)=2J^2(e^S-e^{2S})$ and for (B) $f(S)=2J^2(e^S-0.6e^{2S})$, both
non-monotone, whereas the theorem's hypothesis is exactly $f'\ge0$.

\paragraph{The family is not small.}  The four solutions above are the
symmetric sector.  For the full Dirichlet problem the count is much larger: at
$\beta J=110$ and $k=0.3$, shooting in $S'(0)$ finds of order one hundred roots
(the count changes by $6\%$ under a fourfold finer grid), individually refined
to $|S(\beta)|<10^{-11}$, with 6 to 58 oscillations of $S$ and on-shell actions
from $-0.07\beta^2$ to $-0.41\beta^2$.  The asymptote is
\eqref{eq:negasym}: with $u=(1,2)$ and $\kappa^2=(1,-k)$ the second zero is
$S_*=\ln(1/2k)$ and $\sum_a\kappa_a^2e^{u_aS_*}=1/(4k)$, so
$S_{\rm on}\to-\beta^2/(8k)$ --- exactly $-0.25\beta^2$ at $k=0.5$ and
$-0.417\beta^2$ at $k=0.3$, against $-0.413\beta^2$ measured for the
many-turn solutions.  The reconstructed fields are large (of order $\beta^2$)
but cancel in $S=u\cdot g$, which is all the exponentials see.  The action is
unbounded below as $k\to0$: an arbitrarily weak negative coupling produces
configurations of arbitrarily negative action.  This is the failure mode the
convexity theorem excludes by hypothesis, and why the all-ones collapse
matters physically.

\paragraph{The new solutions are not minima.}  The second variation of the Liouville functional
\eqref{eq:convexaction} at a solution is the quadratic form
$\frac14\int\phi'^T\M\phi'+\frac12J^2\int(\M\phi)^T
\mathrm{diag}(\kappa_a^2e^{(Mg)_a})(\M\phi)$; discretising it on $[0,\beta]$
and counting negative eigenvalues gives the Morse index (of the Liouville
functional; the stability counts of \S\ref{sec:scurve} are those of the free
energy $F$).  At $\beta J=110$,
$k=0.3$ the three shallow symmetric solutions have index $39$, $54$ and $44$,
while the deep one has index $0$; the full-interval solutions with $9$, $58$
and $6$ oscillations have index $8$, $57$ and $5$, one less than the
oscillation number; the positive-coupling control has index $0$.  The tower
therefore consists of high-index saddles, not of competing minima.
Non-extensiveness alone would not single them out: a singular
positive-semidefinite $\M$ with positive couplings has an $O(\beta^2)$
on-shell action (the integrable sector's quadratic chord growth) but its
unique saddle has index $0$.  What distinguishes the tower is that it is both
unbounded below and high-index.

\paragraph{The BBJM protection in the full interval.}  For
$\M=\bigl(\begin{smallmatrix}1&1\\1&0\end{smallmatrix}\bigr)$ with
$\kappa_z^2<0$ a full-interval Chebyshev Newton (no symmetry assumption)
converges from the symmetric seed and from $300$ random asymmetric
perturbations to the same symmetric saddle.  The structure explains it:
$g_z''=2\kappa_z^2e^{g_n}<0$ makes $g_z$ concave and single-humped while
$g_n''=2\kappa_n^2e^{g_n+g_z}>0$ makes $g_n$ convex, so the negative term's
exponent $g_n$ stays negative and the two exponentials never compete.  The
search's sensitivity is limited --- on the positive-coupling control at
$\kappa=0.18$, where three branches are known, the same perturbations do not
hop between branches --- so this is evidence for uniqueness, not a proof.

\paragraph{The multi-flavour model.}  The tower needs a negative coupling; the
multi-flavour model has $\kappa_0^2=1-\kappa^2$ and $\kappa_a^2=\kappa^2/d>0$,
so the mechanism is absent.  We also checked the symmetry assumption directly:
at $\beta J=110$, $d=2$, $\kappa=\kappac$, a full-interval Newton (no symmetry
assumption) recovers five solutions --- the chaotic one, the two
shallow single-flavour ones and the two deep ones --- all symmetric to
$10^{-11}$, with no asymmetric partner from $360$ random symmetry-breaking
perturbations.\footnote{The half-interval solver used for the phase diagram
misses the shallow branch at this point (a seeding issue); the boundary is
fixed by the deep and chaotic branches, both of which it finds.}  The
$\sqrt d$ law is therefore untouched by the negative-coupling results.

\FloatBarrier
\section{Defect on the chord gas and data tables}\label{app:data}

This appendix collects the numerical data behind the figures and fits of the
main text; the scripts that produce them are available from the authors on
request.  Sec.~\ref{sec:defect} solves the defect model exactly,
Sec.~\ref{app:defect} records its data together with the phase-diagram tables,
and the final subsection compares with the multi-flavour constructions.

\subsection{A defect on the chord gas is exactly solvable}\label{sec:defect}

The exact solution of \S\ref{sec:exact0} is a rare luxury: at $x=0$ the
chord-gas background is known in closed form.  It can be used as a laboratory
for a question the phase diagram does not answer: what happens when a
localised source --- a defect, or a matter insertion---is added to the chord
gas?  Here we add the simplest such source to the single-species
Liouville equation and solve the resulting model at the level of one-, two-
and three-point functions.  The construction is a toy model: we do not derive
the source from the chord rules.  It is exactly solvable, and it shows what a
localised source does to the gas phase of the chord model, not to the
condensate: at $x=0$ the condensate direction is $g_z$, which is fixed by a
constant source and carries no Liouville dynamics, so the gas profile is the
only place where a defect sees the exponential nonlinearity.

\paragraph{The construction.}  Take a single Liouville field $g(\tau)$ on the thermal circle with the
standard action
\begin{equation}
S=\int_0^\beta\!\Bigl[\frac12 g'^2+2\kappa^2e^g\Bigr]d\tau
+\alpha\,g(\tau_0),
\qquad g(0)=g(\beta)=0,
\label{eq:defectaction}
\end{equation}
so that the saddle equation is
\begin{equation}
g''=2\kappa^2e^g+\alpha\,\delta(\tau-\tau_0).
\label{eq:defecteom}
\end{equation}
Here $\alpha$ is the defect strength and $\tau_0$ its position.  At
$\alpha=0$ the solution is the single-species DSSYK profile
\begin{equation}
g_0(\tau)=2\log\frac{\cos(\pi v/2)}
{\cos\bigl(\pi v(\tfrac12-\tau/\beta)\bigr)},
\qquad
\frac{\pi v}{\cos(\pi v/2)}=\kappa\beta ,
\label{eq:defectbackground}
\end{equation}
the $\alpha=0$ background, i.e.\ the single-species gas saddle of the
$x=0$ problem (Sec.~\ref{sec:exact0}); it is not the broken background of
Sec.~\ref{sec:exact0}.  The action \eqref{eq:defectaction}
is the standard Liouville normalization; only action differences are used
below, so the overall normalization is immaterial.

\paragraph{One-point function.}  At $\tau_0=\beta/2$ the source is symmetric: $g'(\beta/2^-)=-\alpha/2$ and
$g'(\beta/2^+)=+\alpha/2$, so only the midpoint value $g(\beta/2)$ is unknown.  A one-dimensional shooting gives $g(\beta/2)$ and $S(\alpha)$
(Table~\ref{tab:defect1}).  The envelope theorem
$dS/d\alpha=g(\tau_0)$ holds: at $\alpha=0$ the central difference gives
$dS/d\alpha=-1.88313$ against $g_0=-1.88301$, a relative error of
$6\times10^{-5}$.

For general $\tau_0$ we regularise the delta by a Gaussian of width $w$ and
solve the two-point boundary-value problem, extrapolating $w\to0$
(Appendix~\ref{app:defect}).  Three checks pass: the slope jump is $\alpha$
to $0.5\%$; the $\alpha=0$ action is independent of $\tau_0$; and
$\tau_0\leftrightarrow\beta-\tau_0$ is a symmetry.  The leading response is
$\Delta S=\alpha\,g_0(\tau_0)+O(\alpha^2)$, the statement of the envelope
theorem at general position.

\paragraph{Two-point function.}  Write $O(\tau)$ for the defect operator, so that
$\langle O(\tau)\rangle=g_0(\tau)$.  The connected two-point function is the
Green's function of the linearised operator,
\begin{equation}
\bigl(\partial_\tau^2-2\kappa^2e^{g_0(\tau)}\bigr)G(\tau,\tau')
=\delta(\tau-\tau'),
\qquad
\langle O(\tau)O(\tau')\rangle_c=-G(\tau,\tau'),
\label{eq:defectgreen}
\end{equation}
with $G(0,\tau')=G(\beta,\tau')=0$.  The operator has an exact zero mode,
$g_0'(\tau)$: differentiating \eqref{eq:defectbackground} gives
$(\partial^2-2\kappa^2e^{g_0})g_0'=0$.  With $u_1(0)=0$ and $u_2(\beta)=0$
the two homogeneous solutions,
\begin{equation}
G(\tau,\tau')=\frac{u_1(\tau_<)\,u_2(\tau_>)}{\mathcal W},
\qquad
\mathcal W=u_1u_2'-u_1'u_2=151.816 .
\label{eq:defectGY}
\end{equation}
The Green function \eqref{eq:defectGY} gives, at
$\tau=\beta/4$, $\beta/2$, $3\beta/4$,
\begin{equation}
\langle OO\rangle_c=
\begin{pmatrix}
2.1739 & 0.8897 & 0.2953\\
0.8897 & 2.6812 & 0.8897\\
0.2953 & 0.8897 & 2.1739
\end{pmatrix}.
\label{eq:defectmatrix}
\end{equation}
The matrix is symmetric and positive; the diagonal is largest at the midpoint
and decreases towards the boundary, and the off-diagonal decays with
separation.  We verified $(\partial^2-2\kappa^2e^{g_0})G=\delta$ numerically
at the three points.

\paragraph{Finite source and the tadpole.}  For finite $\alpha$ we solve the boundary-value problem with two and three
sources and take mixed differences,
\begin{equation}
C(\alpha)=-\frac{S(\alpha,\alpha)-S(\alpha,0)-S(0,\alpha)+S(0,0)}{\alpha^2},
\qquad
C_3=-\frac{\partial^3S}{\partial\alpha_1\partial\alpha_2\partial\alpha_3}.
\label{eq:defectC}
\end{equation}
Table~\ref{tab:defect2} gives the results at
$\tau_1=\beta/4,\ \tau_2=\beta/2,\ \tau_3=3\beta/4$.  The linear response
$C(0)=0.8897$ is the Green's function \eqref{eq:defectmatrix}; the correction
is linear in $\alpha$ with an initial slope $0.90$ --- the slopes measured from
the origin over $\alpha\le0.05$, $0.10$, $0.15$ are $0.900$, $0.920$, $0.939$
--- so it is a tadpole, not an $O(\alpha^2)$ effect.  The three-point function is positive and $O(1)$; its
coincident limits are finite,
\begin{equation}
C_3(\tau_1,\tau_2,\tau_1)=0.847,\qquad
C_3(\tau_1,\tau_2,\tau_2)=1.015 .
\label{eq:defectcoinc}
\end{equation}
The tadpole symmetry factor $1/2$ then gives
$\tfrac12(0.847+1.015)=0.931$, which reproduces the initial slope $0.900$ to
$3.4\%$ (and the mean slope $0.94$ to $1\%$):
\begin{equation}
C(\alpha)=C(0)+\frac{\alpha}{2}\bigl[C_3(\tau_1,\tau_2,\tau_1)
+C_3(\tau_1,\tau_2,\tau_2)\bigr]+O(\alpha^2).
\label{eq:defecttadpole}
\end{equation}
The tadpole expansion \eqref{eq:defecttadpole} is what closes the nonlinear
two-point function.

\paragraph{Scope.}  The model is a toy: $\alpha$ is not yet mapped to the dimension of a matter
chord, and the source is not derived from the chord rules.  What it
establishes is narrower but exact.  A local source in the solvable $x=0$
background is completely solvable at the level of one-, two- and three-point
functions; the two-point function is the Green's function of the linearised
Liouville operator with the boundary-reparametrisation zero mode $g_0'$; and
the leading nonlinearity is a tadpole whose coincident limit is finite and
whose symmetry factor is the expected $1/2$.  The multi-species version
--- a defect in the condensate of \S\ref{sec:x}---is left for future work.

\subsection{Defect and phase-diagram data}\label{app:defect}

\paragraph{Defect data.}  Tables~\ref{tab:defecttau0}--\ref{tab:defect2}
record the defect solution; the remaining tables in this subsection collect
the phase-diagram data.

\paragraph{Regularised delta.}
For general $\tau_0$ the delta in \eqref{eq:defecteom} is replaced by a
Gaussian of width $w$, $\alpha(\sqrt\pi w)^{-1}\exp[-((\tau-\tau_0)/w)^2]$,
and the two-point boundary-value problem is solved with \texttt{solve\_bvp} on
$[0,\beta]$.  The results in Table~\ref{tab:defecttau0} are the linear
extrapolation in $w$ of the $w=0.10$ and $w=0.05$ solutions.  The slope jump
is read off at $\tau_0\pm5w$; it equals $\alpha$ to $0.5\%$.

\begin{table}[H]
\centering
\begin{tabular}{ccccc}
\toprule
$\tau_0$ & $\alpha$ & $g(\tau_0)$ & $S$ & $g'(\tau_0^+)-g'(\tau_0^-)$ \\
\midrule
$\beta/4$ & $-0.5$ & $-0.5643$ & $2.1725$ & $-0.4973$ \\
$\beta/4$ & $0$    & $-1.5192$ & $1.6622$ & $0$ \\
$\beta/4$ & $+0.5$ & $-2.7489$ & $0.6071$ & $+0.4996$ \\
$\beta/2$ & $-0.5$ & $-0.7482$ & $2.3039$ & $-0.4977$ \\
$\beta/2$ & $0$    & $-1.8830$ & $1.6622$ & $0$ \\
$\beta/2$ & $+0.5$ & $-3.4622$ & $0.3460$ & $+0.4998$ \\
$3\beta/4$ & $+0.5$ & $-2.7489$ & $0.6071$ & $+0.4996$ \\
\bottomrule
\end{tabular}
\caption{Defect at general position, $\beta J=20$, $\kappa=0.3$.
The $\alpha=0$ action is independent of $\tau_0$; the
$\tau_0\leftrightarrow\beta-\tau_0$ symmetry is exact in the table.}
\label{tab:defecttau0}
\end{table}

The one-point function at the symmetric position, and the finite-source
response, are collected next.  Table~\ref{tab:defect1} is the
$\tau_0=\beta/2$ slice of that data, quoted at finite source.

\begin{table}[H]
\centering
\begin{tabular}{cccc}
\toprule
$\alpha$ & $g(\beta/2)$ & $S$ & $\Delta S$ \\
\midrule
$-1.0$ & $+0.0698$ & $2.4630$ & $+0.8008$ \\
$-0.5$ & $-0.7481$ & $2.3039$ & $+0.6416$ \\
$0$    & $-1.8830$ & $1.6622$ & $0$ \\
$+0.5$ & $-3.4622$ & $0.3460$ & $-1.3162$ \\
$+1.0$ & $-5.4794$ & $-1.8742$ & $-3.5364$ \\
\bottomrule
\end{tabular}
\caption{One-point function of the defect at $\tau_0=\beta/2$,
$\beta J=20$, $\kappa=0.3$.  The action is \eqref{eq:defectaction} with the
normalization written there; only the differences $\Delta S$ are physical.}
\label{tab:defect1}
\end{table}

\paragraph{Green's function.}
The homogeneous solutions of
$(\partial^2-2\kappa^2e^{g_0})u=0$ are integrated from the two boundaries,
$u_1(0)=0$, $u_1'(0)=1$ and $u_2(\beta)=0$, $u_2'(\beta)=1$.  Their Wronskian
is constant, $\mathcal W=151.816$.  The matrix \eqref{eq:defectmatrix} is
$-u_1(\tau_<)u_2(\tau_>)/W$ at the three points (the sign of
\eqref{eq:defectgreen}); the check
$(\partial^2-2\kappa^2e^{g_0})G=\delta$ gives $1/\delta\tau$ to five digits
for the step $\delta\tau=10^{-3}$.

\paragraph{Finite source.}
The two- and three-source actions are computed with the same regularised
delta at $w=0.05$; the mixed differences \eqref{eq:defectC} are stable
against changing $w$ to $0.10$ at the $10^{-5}$ level.  The three-point
values in Table~\ref{tab:defect2} are at
$\tau_1=\beta/4,\tau_2=\beta/2,\tau_3=3\beta/4$; the coincident limits
\eqref{eq:defectcoinc} are obtained by moving $\tau_3$ to $\tau_1$ and
$\tau_2$ and extrapolating linearly in the separation.  The
$\tau_3$ dependence has a maximum at $\tau_3\simeq7.5$--$10$ with
$C_3\simeq1.0$ and falls to $0.20$ at $\tau_3=17.5$.

\begin{table}[H]
\centering
\begin{tabular}{cccc}
\toprule
$\alpha$ & $C(\alpha)$ & $\alpha$ & $C_3(\alpha)$ \\
\midrule
$0$    & $0.8897$ & $0.05$ & $0.4687$ \\
$0.05$ & $0.9347$ & $0.10$ & $0.5038$ \\
$0.10$ & $0.9817$ & $0$ (extrap.) & $0.4335$ \\
$0.15$ & $1.0306$ & & \\
\bottomrule
\end{tabular}
\caption{Finite-source two-point function $C(\alpha)$ (left) and three-point
function $C_3$ (right), $\beta J=20$, $\kappa=0.3$; $C(\alpha)$ is at
$\tau_1=\beta/4,\tau_2=\beta/2$, and $C_3$ at
$\tau_1=\beta/4,\tau_2=\beta/2,\tau_3=3\beta/4$.  The $C_3(0)$ entry is the linear extrapolation
of the two measured points.}
\label{tab:defect2}
\end{table}

The finite-source response and the three-point function are the values
tabulated and discussed in \S\ref{sec:defect}.

\paragraph{The S-curve.}  Table~\ref{tab:Scurve} gives the landmarks at
$\beta J=50$ in both directions of $\M$.

\begin{table}[H]
\centering
\footnotesize
\renewcommand{\arraystretch}{0.90}
\caption{The S-curve landmarks at $\beta J=50$, $d=1$: the two saddle-nodes
$\kappa_f$ (birth of the broken branch) and $\kappa_{\rm sp}$ (death of the
chaotic one), the coexistence coupling $\kappac$ and the jump
$\Delta A\equiv A_{\rm deep}-A_{\rm chaotic}$ of the order parameter
$A=-g_z(\beta/2)$ between the two coexisting saddles; the shallow saddle lies
between them and is never the global minimum.  Upper block: the polarization
scan at $s=1$; lower block:
the length scan at $x=0$, where the jump is $|\Delta g_z|$ and the two blocks
share the corner point.  The window closes at $x_*=0.2155$.}
\label{tab:Scurve}
\begin{tabular}{lccccc}
\toprule
 & $\kappa_f$ & $\kappa_{\rm sp}$ & $\kappa_{\rm sp}-\kappa_f$ & $\kappac$ & $\Delta A$ \\
\midrule
\multicolumn{6}{l}{\emph{polarization scan, $s=1$}}\\
$x=0$ & 0.2303 & 0.3361 & 0.1058 & 0.2524 & 29.85 \\
0.04 & 0.2717 & 0.3452 & 0.0735 & 0.2930 & 16.65 \\
0.08 & 0.3062 & 0.3527 & 0.0465 & 0.3230 & 11.74 \\
0.12 & 0.3373 & 0.3661 & 0.0288 & 0.3485 & 8.62 \\
0.16 & 0.3678 & 0.3774 & 0.0096 & 0.3714 & 6.03 \\
0.18 & 0.3797 & 0.3859 & 0.0062 & 0.3822 & 4.67 \\
0.19 & 0.3856 & 0.3897 & 0.0042 & 0.3874 & 3.91 \\
0.20 & 0.3917 & 0.3936 & 0.0019 & 0.3926 & 3.03 \\
0.205 & 0.3947 & 0.3957 & 0.0010 & 0.3952 & 2.49 \\
0.212 & 0.3987 & 0.3989 & 0.0001 & 0.3987 & 1.47 \\
\addlinespace[2pt]
\multicolumn{6}{l}{\emph{length scan, $x=0$}}\\
$s=1.00$ & 0.2303 & 0.3361 & 0.1058 & 0.2524 & 29.85 \\
0.90 & 0.2331 & 0.3059 & 0.0728 & 0.2502 & 27.3 \\
0.80 & 0.2356 & 0.2792 & 0.0435 & 0.2474 & 23.8 \\
0.70 & 0.2377 & 0.2570 & 0.0193 & 0.2439 & 18.7 \\
0.65 & 0.2384 & 0.2479 & 0.0094 & 0.2418 & 15.1 \\
0.60 & 0.2385 & 0.2413 & 0.0028 & 0.2396 & 10.2 \\
\bottomrule
\end{tabular}
\end{table}

\paragraph{The temperature dependence.}  Tables~\ref{tab:bbjmendpoint}
and~\ref{tab:kappabeta} follow the two exact endpoints of \S\ref{sec:x} --- the
critical point of Fig.~1 of \cite{BBJM} at $\beta J_c=12.5024(5)$, and the
asymptote $\sqrt{27/8}$ at $x=0$ (derived in \S\ref{sec:exact0}) --- and
Table~\ref{tab:three} gives the
three-species matrix.

\begin{table}[H]
\centering
\footnotesize
\caption{The same fold analysis at $x=0$ as a function of temperature,
locating the critical endpoint of Fig.~1 of \cite{BBJM}: the window narrows
monotonically and closes at $\beta J_c=12.5024$, where the jump and the window
vanish together.}
\label{tab:bbjmendpoint}
\begin{tabular}{lccccccccc}
\toprule
$\beta J$ & 40 & 30 & 25 & 20 & 16 & 15 & 14 & 13.5 & 13.0\\
\midrule
$\kappac$ & 0.2804 & 0.3204 & 0.3482 & 0.3851 & 0.4253 & 0.4376 & 0.4511 & 0.4584 & 0.4660\\
jump $\Delta A$ & 23.10 & 16.27 & 12.78 & 9.15 & 5.86 & 4.87 & 3.72 & 3.01 & 2.11\\
$\kappa_{\rm sp}-\kappa_f$ & 0.0914 & 0.0701 & 0.0550 & 0.0353 & 0.0156 & 0.0103 & 0.00528 & 0.00302 & 0.00112\\
\bottomrule
\end{tabular}
\end{table}

\begin{table}[H]
\centering
\footnotesize
\caption{The $x=0$ first-order line at seven temperatures, and the approach to
the exact asymptote $\sqrt{27/8}$ of \S\ref{sec:exact}.}
\label{tab:kappabeta}
\begin{tabular}{lccccccc}
\toprule
$\beta J$ & 50 & 70 & 90 & 110 & 130 & 200 & 300\\
\midrule
$\kappac$ & 0.2524 & 0.2150 & 0.1905 & 0.17281 & 0.1593 & 0.1289 & 0.1055\\
$\kappac\sqrt{\beta J}$ & 1.7851 & 1.7991 & 1.8072 & 1.8125 & 1.8162 & 1.8234 & 1.8279\\
\bottomrule
\end{tabular}
\end{table}

\begin{table}[H]
\centering
\footnotesize
\caption{The three-species matrix \eqref{eq:three} at $\beta J=110$: the deep
and chaotic branches, and the number of solutions.  The lower saddle-node is at
$\kappa=0.218$; the upper one is beyond the accessed range.  Where the saddle
is unique the two action rows coincide: the same solution is reached from
either seed.}
\label{tab:three}
\begin{tabular}{lcccccc}
\toprule
$\kappa$ & 0.200 & 0.215 & 0.220 & 0.240 & 0.245 & 0.270\\
\midrule
$g_z$ (deep) & --- & --- & $-39.98$ & $-65.79$ & $-70.89$ & $-95.27$\\
$g_z$ (chaotic) & $-0.16$ & $-0.19$ & $-0.20$ & $-0.24$ & $-0.25$ & $-0.32$\\
$S_{\rm deep}$ & $-215.36$ & $-215.39$ & $-191.78$ & $-210.47$ & $-216.07$ & $-248.14$\\
$S_{\rm ch}$ & $-215.36$ & $-215.39$ & $-215.40$ & $-215.45$ & $-215.47$ & $-215.57$\\
number of solutions & 1 & 1 & 3 & 3 & 3 & 3\\
\bottomrule
\end{tabular}
\end{table}

\paragraph{The low-temperature reduction.}  Table~\ref{tab:exact} checks the two
closed forms of \S\ref{sec:exact0} --- the $O(1)$ constant $c(u)$ and the action
$f(u)$ --- and Table~\ref{tab:lowT} the two relations that organize the $x>0$
sector: the exact width relation, and the quadratic tangency that fixes the
$T=0$ coupling.

\begin{table}[H]
\centering
\footnotesize
\caption{Two checks of the exact low-temperature solution, at
$N=300$ unless stated.  (a) The $O(1)$ constant $c(u)$ of \eqref{eq:ucorr}: the closed form
\eqref{eq:cphi} against the value measured at $\beta J=2560$; the rows agree
to $\sim10^{-4}$ (largest $1.1\times10^{-4}$), and at $u=27/8$, $\beta J=5120$
($N=400$) to $8\times10^{-6}$.  (b)
$S_{\rm deep}/\beta J$ at fixed $u=\beta J\kappa^2$ against the closed form
\eqref{eq:fu}: the residual of the $\beta J=320$ entry against the closed form
is $3$--$8\times10^{-4}$ and decreases with $\beta J$ as expected for an
$O(1/\beta J)$ correction.  Linear Richardson extrapolation from
$\beta J=160$ and $320$ lies about $3.4\times10^{-3}$ below $f(u)$ at every
$u$, the constant offset discussed in the text.}
\label{tab:exact}
\emph{(a)}\\[2pt]
\scriptsize
\setlength{\tabcolsep}{4pt}
\begin{tabular}{lccccccccc}
\toprule
$u$ & 2.80 & 3.00 & 3.20 & 3.375 & 3.60 & 4.00 & 4.50 & 5.00 & 6.00\\
\midrule
$\varphi$ & $-0.4428$ & $-0.3391$ & $-0.2753$ & $-0.2356$ & $-0.1974$ & $-0.1509$ & $-0.1139$ & $-0.0895$ & $-0.0599$\\
$1+\varphi/2$ & 0.7786 & 0.8304 & 0.8623 & 0.8822 & 0.9013 & 0.9245 & 0.9431 & 0.9553 & 0.9701\\
$c_{2560}$ & 0.7785 & 0.8305 & 0.8624 & 0.8823 & 0.9014 & 0.9246 & 0.9432 & 0.9554 & 0.9702\\
\bottomrule
\end{tabular}

\smallskip
\emph{(b)}\\[2pt]
\begin{tabular}{lccccl}
\toprule
$u$ & $\beta J=80$ & $160$ & $320$ & $f(u)$ & $\varphi(u)$\\
\midrule
3.0 & $-1.8486$ & $-1.8544$ & $-1.8581$ & $-1.8584$ & $-0.3391$\\
3.4 & $-1.9993$ & $-2.0055$ & $-2.0094$ & $-2.0099$ & $-0.2307$\\
4.0 & $-2.2480$ & $-2.2544$ & $-2.2584$ & $-2.2590$ & $-0.1509$\\
5.0 & $-2.6929$ & $-2.6995$ & $-2.7036$ & $-2.7044$ & $-0.0895$\\
\bottomrule
\end{tabular}
\end{table}

\begin{table}[H]
\centering
\footnotesize
\caption{Two checks of the $x>0$ reduction.  (a) The width relation at $x=0.1$:
the measured $h_\infty=-xg_z(\beta/2)$ at coexistence against the exact
relation \eqref{eq:width} and its asymptotic form \eqref{eq:widthasym}.  The
exact relation is accurate to $10^{-4}$--$10^{-3}$; the asymptotic one is off
by $18\%$ at the highest temperature and $1.8\%$ low at $\beta J=9201$.
(b) Test of the quadratic tangency: $L(\kappa)$ is the $\beta J\to\infty$
limit of $S_{\rm deep}/\beta J$ at fixed $\kappa$, and the last two columns
divide $L+2$ by $(\kappa-\kappa_\infty)^2$ and by $(\kappa-\kappa_\infty)$ at
two polarizations ($\kappa_\infty=0.1475$ at $x=0.1$, $0.0682$ at $x=0.02$).
Only the quadratic form is $\kappa$-independent.  The value $0.1475$ is the
tangency-fit parameter; it lies above the model-independent bound $0.1314$ and
is not the $T=0$ coupling (Table~\ref{tab:T0}).}
\label{tab:lowT}
\emph{(a)}\\[2pt]
\begin{tabular}{lccccc}
\toprule
$\beta J$ & $\varphi$ & $h_\infty$ (measured) & $h_\infty$ from \eqref{eq:width} &
$h_\infty$ from \eqref{eq:widthasym} & error of \eqref{eq:widthasym}\\
\midrule
240 & $-1.530$ & 2.3821 & 2.3802 & 1.9419 & $18\%$\\
2140 & $-3.269$ & 4.2117 & 4.2104 & 4.0485 & $3.9\%$\\
9201 & $-4.888$ & 5.2676 & 5.2666 & 5.1729 & $1.8\%$\\
\bottomrule
\end{tabular}

\smallskip
\emph{(b)}\\[2pt]
\begin{tabular}{llcccc}
\toprule
$x$ & $\kappa$ & $L$ & $L+2$ & $\dfrac{L+2}{(\kappa-\kappa_\infty)^2}$ &
$\dfrac{L+2}{\kappa-\kappa_\infty}$\\
\midrule
0.1 & 0.160 & $-2.00274$ & $-0.00274$ & $-17.4$ & $-0.219$\\
    & 0.165 & $-2.00519$ & $-0.00519$ & $-16.9$ & $-0.297$\\
    & 0.170 & $-2.00884$ & $-0.00884$ & $-17.4$ & $-0.393$\\
\midrule
0.02& 0.085 & $-2.03424$ & $-0.03424$ & $-121.6$ & $-2.04$\\
    & 0.090 & $-2.05832$ & $-0.05832$ & $-122.9$ & $-2.68$\\
    & 0.095 & $-2.08720$ & $-0.08720$ & $-121.6$ & $-3.26$\\
\bottomrule
\end{tabular}
\end{table}

\paragraph{The tilted and coupled problems.}  Table~\ref{tab:tilt} is the
confining-potential scan and Table~\ref{tab:crosscheck} the comparison with the
coupled-dot work of \cite{worm}.

\begin{table}[H]
\centering
\small
\caption{The tilted problem \eqref{eq:tilt} at $\beta J=50$, $d=1$, $x=0$:
both folds and the coexistence coupling move to larger $\kappa$ as the
confining slope $\mu$ grows.}
\label{tab:tilt}
\begin{tabular}{lcccccc}
\toprule
$\mu$ & 0 & 0.02 & 0.05 & 0.09 & 0.13 & 0.15\\
\midrule
$\kappa_f$ & 0.2303 & 0.2580 & 0.3004 & 0.3562 & 0.4087 & 0.4330\\
$\kappa_{\rm sp}$ & 0.3361 & 0.3482 & 0.3673 & 0.3947 & 0.4241 & 0.4398\\
$\kappac$ & 0.2524 & 0.2791 & 0.3187 & 0.3689 & 0.4147 & 0.4358\\
$\kappa_{\rm sp}-\kappa_f$ & 0.1058 & 0.0902 & 0.0669 & 0.0384 & 0.0154 & 0.0068\\
\bottomrule
\end{tabular}
\end{table}

\begin{table}[H]
\centering
\small
\caption{Recovering the results of \cite{worm} with the present solver.  The
flavour-broken saddle and its action are at $\beta J=110$, $d=2$, $\mu=0.10$,
$\kappa=0.70$; the wormhole boundary uses $\mu=p\eta$ with $2p^2=1800$.  We
omit the $\kappa_w$ comparison because it used a Hawking--Page
normalization that \cite{worm} has since corrected.}
\label{tab:crosscheck}
\begin{tabular}{llcc}
\toprule
quantity & parameters & this work & \cite{worm}\\
\midrule
flavour asymmetry & $\kappa=0.70$, $\mu=0.10$ & $44.40$ & $44.4$\\
action of that saddle & same & $-285.92$ & $-285.97$\\
cap $\bigl(1-\frac{\mu^2|g_z|}{2\kappa^2}\bigr)\frac{\mu^2}{\nu^2}$ & $\mu=24$, $\kappa=0.5/0.7/0.85$ & $1.4948/1.4953/1.4958$ & $1.495$\\
\midrule
$\mu^{*}$ & $\kappa=0.85$, $0.70$, $0.60$ & $0.315$, $0.200$, $0.145$ & $0.31$, $0.20$, $0.14$\\
\bottomrule
\end{tabular}
\end{table}

\subsection{Comparison with the multi-flavour constructions}
\label{app:comparison}

Table~\ref{tab:comparison} puts the constructions that add flavours next to
the two-species family.  The three matrix constructions (BBJM, $\M_d$,
D-commuting) are different objects; the remaining two rows are the coupled-dot
model and the positive semidefinite (PSD) classes.  The multi-flavour matrix $\M_d$ of \S\ref{sec:outlook} (it also underlies the
construction of Appendix~\ref{sec:flavour})
--- one chaotic species, $d$ integrable flavours, $\M_{00}=1$, $\M_{ab}=1$ for
$a\ne b$, $\M_{aa}=0$, and $\kappa_a^2=\kappa^2/d$ --- is indefinite with
inertia $(1,d)$, so a transition is permitted, and because the coupling is
split the per-flavour threshold gives the $\sqrt d$ law: the companion paper \cite{multi}
finds $\kappac(d)\simeq\sqrt d\,\kappac(1)$ to better than $0.4\%$ at
$\beta J=110$, with the
transition surviving up to $d_c\simeq32.8$ at $\beta J=110$ (the direct $\kappa=1$
crossing; the mapping estimate is $33.5$).  The
D-commuting matrix of \cite{GLM} is \emph{not} $\M_d$: their chord rule gives
weight $q$ to a crossing of two chords of different colors and weight $1$ to
the same color, i.e.\ $\M_{ab}=1-\delta_{ab}$ for $a,b=1,\dots,d$, with
inertia $(1,d-1)$.  It is indefinite, so it lies outside the trivial class
and the emergence of chaos it reports is consistent with the criterion.  Its
$\kappa=1$ restriction is the pure $d$-commuting SYK, for which \cite{Gao:2026ssb}
locates a genuine thermodynamic transition --- second order at $d=2$
($\beta_c J=5.5280$), first order for $d\ge3$ ($\beta_c J=9.3844$ at $d=3$),
with $\beta_c(d)J\to27d/8$ at large $d$.  This is the $\kappa=1$ endpoint of
the companion line \cite{multi}; it confirms the instability of the symmetric
saddle and the large-$d$ behavior, but it is not a test of the $\sqrt d$
scaling of $\kappa_c(d)$ at fixed $\beta J$.

\begin{table}[H]
\centering
\footnotesize
\setlength{\tabcolsep}{3.5pt}
\begin{tabular}{@{}llcl@{}}
\toprule
construction & crossing matrix & inertia & what it tests \\
\midrule
BBJM two-species & $\bigl(\begin{smallmatrix}1&s\\ s&s^2x\end{smallmatrix}\bigr)$ & $(1,1)$ & fold line; ends at $x_*$, $s_c$ \\
multi-flavour & $\M_d$: $\M_{00}=1$, $\M_{ab}=1\,(a\ne b)$, $\M_{aa}=0$ & $(1,d)$ & $\kappac\simeq\sqrt d\,\kappac(1)$ \\
D-commuting SYK & $\M_{ab}=1-\delta_{ab}$, blocks at $J/\sqrt d$ & $(1,d-1)$ & sign criterion; $\kappa=1$ transition \\
coupled dots & BBJM $+$ tilt & $(1,1)$ & line shifts; ends at $\mu_{\rm end}$ \\
PSD classes & $\M\succeq0$ & $(\mathrm{rank},0)$ & no transition \\
\bottomrule
\end{tabular}
\caption{Constructions compared at the level of the crossing matrix: three
matrix constructions and two reference classes.  The inertia is the number of positive and negative
eigenvalues.  The last column is what the construction tests: the fold line
and its endpoints (BBJM), the $\sqrt d$ law (multi-flavour), the sign
necessary-condition check (D-commuting), the position of the line under a
confining potential (coupled dots), or the absence of a transition (PSD
classes).
The D-commuting row has a finite-temperature transition at $\kappa=1$
\cite{Gao:2026ssb}, not a line at fixed $\beta J$; the $\sqrt d$ law is
therefore not tested by it.  The BBJM inertia is quoted on its fold line,
$x<1$.}
\label{tab:comparison}
\end{table}

\FloatBarrier

\section{Supplementary checks of the phase diagram}\label{app:extra}

This appendix collects checks and interpretations that support the main
argument but do not add a new ingredient to it: the flavour-number scaling of
the line, the comparison with the published BBJM line, the length direction of
the coupling wedge, the tilted potential, and the bulk-length reading.  They
test or illustrate the same fold structure.

\subsection{Flavour number scales the line and preserves its mechanism}
\label{sec:flavour}

The coexistence coupling grows with the number of flavours as
$\kappac(d)\propto\sqrt d$, with $\kappac(1)$ the single-flavour value
(Appendix~\ref{sec:length} gives the numbers at $s=1$, $x=0$).  The mechanism is the
same reduction as in \S\ref{sec:allones2}: the $d$ integrable flavours share
the coupling, $\kappa_a^2=\kappa^2/d$, the broken saddle empties all but one of
them, and to leading order that one condenses as it would in the single-flavour
problem at $\kappa^2/d$; the spectator corrections are $0.2\%$--$0.6\%$.
Matching the two thresholds gives
$\kappac(d)=\sqrt d\,\kappac(1)$.  The color-resolved
$d$-flavour phase diagram is the subject of the companion paper \cite{multi};
here the flavour number serves as a check on the two-species picture.  The law is not an
artefact of integrability: at $x>0$ the ratio
$\kappa_{c,2}/\kappa_{c,1}=1.414$--$1.432$ and
$\kappa_{c,3}/\kappa_{c,1}=1.736$--$1.774$, against $\sqrt2=1.4142$ and
$\sqrt3=1.7321$, so it survives integrability violation to
$0.1\%$--$2.4\%$ up to $x\simeq0.1$.  At large $x$ it fails
($\kappa_{c,2}/\kappa_{c,1}=2.17$ at $x=0.2$).

\paragraph{Why $\sqrt d$ fails.}  The law is a property of the deep
single-flavour phase.  At $\beta J=110$, $d=2$ the saddle is single-flavour
deep at $x=0.10$, $(g_{z1},g_{z2})=(-22.2,-0.1)$, mixed at $0.20$,
$(-0.6,-5.7)$, and flavour-symmetric at $0.30$, $(-2.5,-2.5)$; at $x=0.30$
there is a single solution, so no transition is left for $\sqrt d$ to
describe.  Where a transition does exist the law holds to $0.2\%$ ($d=2$) and
$0.4\%$ ($d=3$); the spectator corrections --- the effect of the $d-1$ empty
flavours --- fall off as $O(1/d)$, a different quantity from the deviation of
the ratio from $\sqrt d$, which grows with $d$ (Appendix~\ref{sec:length}).

\paragraph{A genuinely three-species matrix.}  Everything above concerns the
two-species family.  To check that the first-order line is a property of the
equations rather than of that truncation we repeated the construction for a
matrix that cannot be written as one chaotic plus $d$ identical integrable
species,
\begin{equation}
\M=\begin{pmatrix}1&1&1\\[2pt]1&x&1\\[2pt]1&1&0\end{pmatrix},
\qquad \kappa^2=\Bigl(1-\kappa^2,\ \tfrac{\kappa^2}{2},\ \tfrac{\kappa^2}{2}\Bigr),
\qquad x=0.1,\quad \beta J=110 .
\label{eq:three}
\end{equation}
Species 0 and 1 are chaotic, species 2 is exactly integrable, and the three are
not symmetry-equivalent.  The structure
reproduces (Table~\ref{tab:three}): the saddle is unique below $\kappa=0.215$,
three solutions appear
at $0.220$ where the deep one is born with a \emph{finite} amplitude
($g_z^{(2)}=-40$), and the actions cross at
$\kappac=0.2445\pm0.0005$, with the order parameter $g_z$ jumping from
$-0.25$ to $-70$.  The upper
saddle-node however is pushed beyond $\kappa=0.78$, so the window is much wider
and $\kappac$ sits close to the lower fold ($\kappac-\kappa_f=0.027$).  The
two-saddle-node ordering of the two-species family is therefore \emph{not}
universal, although the existence of a first-order line is.

One property of this example must be flagged.  Because $\M_{22}=0$, setting
$g_0=g_1=0$ makes $\sum_b\M_{2b}g_b=g_0+g_1+0\cdot g_2=0$, so the source of
the third species is the constant $2\kappa_2^2$ and
\begin{equation}
g_2=\kappa_2^2(\tau^2-2\ell\tau),\qquad
S/\beta J=-\tfrac12\kappa_2^2\beta J\,\bigl(1+O(\kappa^2)\bigr).
\label{eq:parabola}
\end{equation}
That branch exists for \emph{every} $\kappa$ and wins trivially at $T=0$
($S\propto-\beta^2$).  We verified it directly: at $\kappa=0.30$ the deep
solution has $g_2$ equal to \eqref{eq:parabola} to within a constant offset of
$10$ over $\beta J=110$--$1600$, with $S/\beta J=-2.674,\,-9.057,\,-36.03$
against $-2.475,\,-9.0,\,-36.0$ from the formula.  So the deep phase of this
particular $\M$ is a parabola, not a layer-plus-bulk structure, and this $\M$
cannot be used to test the $T=0$ statement of Sec.~\ref{sec:x0end}.  Turning
$\M_{22}$ on suppresses it: at $\beta J=110$, $\kappa=0.30$ the branch moves
from $(0.1,0,124.6)$ with $S/\beta J=-2.674$ at $\M_{22}=0$ to $(0.4,0,43.2)$
with $S/\beta J=-2.030$ at $\M_{22}=0.02$, the latter within $1.5\%$ of the
DSSYK value.  The suppression is not asymptotic: on the same branch
$A=-g_z(\beta/2)$ is $84$ at $\beta J=200$ and $139$ at $400$, with
$S/\beta J=-2.43$ and $-2.80$, and at $\beta J=1600$ our seeds no longer find
it.  A small $\M_{22}$ therefore delays the parabolic behavior rather than
removing it.

The reason is structural, and it closes the question of whether such a matrix
can test a genuinely multi-species condensate.  On a single-flavour condensate
the two spectator species drop out to better than $0.1\%$, and the branch is
the two-species problem of \S\ref{sec:x} with $x=\M_{22}$ and
$\kappa_{\rm eff}^2=\kappa_2^2$.  At $\beta J=110$, $\kappa=0.30$ the
three-species saddle has $A=43.2$ and $S/\beta J=-2.0290$, against $43.25$ and
$-2.0295$ from the two-species solver at $x=0.02$, $\kappa=0.2121$; at
$\beta J=400$ the pairs are $(139.1,\,-2.8044)$ and $(139.07,\,-2.8066)$, and
at $\beta J=800$ $(200.5,\,-3.043)$ and $(200.52,\,-3.045)$.  So a matrix with
nonzero diagonal reproduces, on its condensate, the $x=\M_{aa}$ problem already
solved in \S\ref{sec:x0T}; testing a genuinely three-species condensate would
need a matrix in which no single flavour can condense alone.

\paragraph{A matrix with a genuine two-flavour condensate.}  The gap just
identified can be closed with a three-species matrix whose two heavy flavours
condense together.  Consider
\begin{equation}
\M=\begin{pmatrix}1&1&1\\[2pt]1&0.1&0\\[2pt]1&0&0.1\end{pmatrix},
\qquad
\kappa^2=\Bigl(1-\kappa^2,\ \tfrac{\kappa^2}{2},\ \tfrac{\kappa^2}{2}\Bigr).
\label{eq:threetwo}
\end{equation}
For the matrix \eqref{eq:threetwo} the deep saddle at $\beta J=110$,
$\kappa=0.235$ has
$(g_0,g_1,g_2)=(-0.78,-10.29,-10.29)$: species $1$ and $2$ condense
together, species $0$ stays shallow.  Single-flavour seeds find no
single-flavour competitor at coexistence.  The coexistence point moves
towards the lower fold as $\beta J$ grows, and the jump grows:
$\kappac=0.2352,\,0.2009,\,0.1728$ and
$A=10.28,\,14.11,\,19.02$ at $\beta J=110,\,200,\,400$, each at $N=80$
($N=120$ and $N=80$ agree to $0.1\%$ at $\beta J=110$).  This is the behavior the $T=0$ first-order endpoint
predicts: the line ends on the lower fold with a jump that stays nonzero and grows
logarithmically, not a continuous crossover.

\subsection{The construction reproduces the published line}
\label{sec:published}

The fold construction also settles the question that the ``presumably''
of \cite{BBJM} leaves open: their Fig.~1
plots the
first-order line in the $(\kappa,1/\beta J)$ plane and terminates it at a
black dot described as ``a (presumably) second-order phase transition
point''.  Repeating the fold analysis at $x=0$ as a function of temperature
locates the endpoint.

The window shrinks from $9.1\times10^{-2}$ at $\beta J=40$ to
$3.0\times10^{-3}$ at $\beta J=13.5$ and $1.1\times10^{-3}$ at $\beta J=13.0$
(Table~\ref{tab:bbjmendpoint}); both the window and the jump are still nonzero
at $\beta J=13.0$.  A fit of the jump and of the window to their mean-field
forms, $\Delta A\propto(\beta-\beta_c)^{1/2}$ and
$\kappa_{\rm sp}-\kappa_f\propto(\beta-\beta_c)^{3/2}$, over
$12.52\le\beta J\le13.0$ gives the endpoint
\begin{equation}
\beta J_c=12.5024\pm0.0005,\qquad \kappa_*=0.47406\pm0.00002 ,
\label{eq:bbjmcrit}
\end{equation}
i.e.\ $1/\beta J_c=0.0799846\pm0.0000032$.  The black dot of Fig.~1 of
\cite{BBJM}, read at $1/\beta J\simeq0.077$ and $\kappa\simeq0.46$, and the end
of their plotted first-order line are a coarse branch-merging estimate: the
direct fold analysis puts the endpoint about $4\%$ higher in $1/\beta J$ (and
$3\%$ higher in $\kappa$).  It also identifies the nature of their endpoint:
the two saddle-nodes merge there, the jump vanishes as the square root of the
distance to it, and with it the latent heat (Sec.~\ref{sec:thermo}), just as
at $x_*$.

\begin{figure}[t]
\centering
\includegraphics[width=0.62\textwidth]{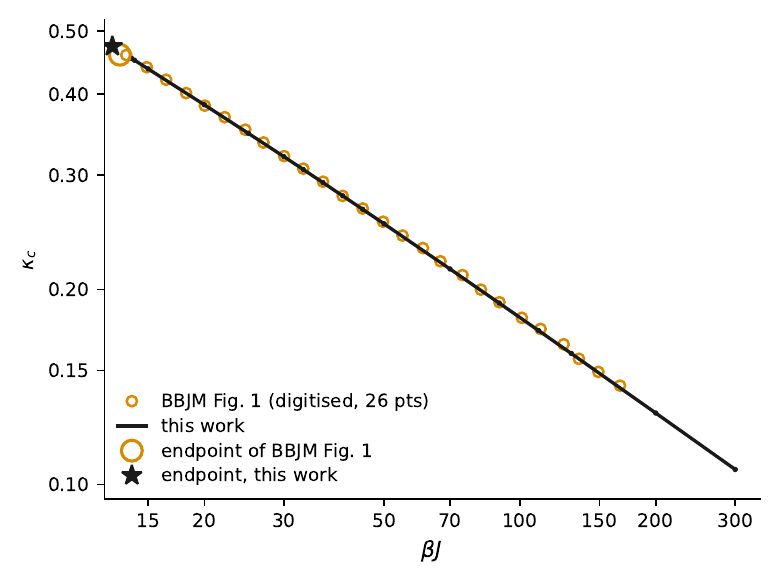}
\caption{The construction reproduces the published line over its whole range.
Open circles are the 26 transition points of Fig.~1 of \cite{BBJM}, digitized
from the published figure and spanning $\beta J\simeq13.4$--$166.7$; the computed
$\kappac(\beta J)$ deviates by $0.45\%$ on average and by $1.4\%$ at most, a
few times the digitization precision.  The filled star marks the critical endpoint we
locate at $\beta J_c=12.5024$, $\kappa_*=0.47406$; the large orange open circle marks the
one read off their Fig.~1, $1/\beta J\simeq0.077$, $\kappa\simeq0.46$.}
\label{fig:bbjm}
\end{figure}

\paragraph{The whole line.}  The comparison can be extended to the entire
first-order line.  Digitising the 26 transition points of Fig.~1 of
\cite{BBJM} --- they span $1/\beta J\in[0.0060,0.0745]$, i.e.\
$\beta J\in[13.4,166.7]$ --- and comparing with our $\kappac(\beta J)$ gives a
mean deviation of $0.45\%$, a median of $0.33\%$ and a maximum of $1.4\%$
(Fig.~\ref{fig:bbjm}), at the level of the digitization precision
($\sim0.3\%$, set by the marker size).  The published line is therefore
reproduced over its whole digitized range; the endpoint lies below that range
and is the separate measurement \eqref{eq:bbjmcrit} quoted above.

\subsection{The length direction bounds the wedge}
\label{sec:length}

The microscopic rules of \S\ref{sec:x} give a second, independent knob.  A
chord of an integrable sector built from commuting strings of length $p_z$
crosses a chaotic $p$-body chord with a weight reduced by the length ratio
$s=p_z/p$ (the overlap of an index set of length $p$ with one of length $p_z$
is Poisson with mean $pp_z/N$).  Two strings of the \emph{same} integrable
flavour, by contrast, commute and carry weight one.  Together with the polarization factor of
\eqref{eq:xpol} this gives the family
\begin{equation}
\M(s,x)=\begin{pmatrix}1&s\\ s&s^2x\end{pmatrix},\qquad
s=\frac{p_z}{p}\in(0,1],\quad x\in[0,1],
\label{eq:family}
\end{equation}
where $(s,x)=(1,0)$ is the BBJM (Berkooz--Brukner--Jia--Mamroud \cite{BBJM}) and
multi-flavour point and $s\to0$ is the decoupling limit.  The family
\eqref{eq:family} is what the scans below use.  BBJM studied longer
integrable chords ($l_{nz}>1$) and found the transition for the lengths they
examined; the short-length direction $s<1$ is where the window closes.  The polarization direction is the ray $s=1$ studied above; here we
scan the other ray $x=0$ and then the plane.

Repeating the coexistence analysis at $x=0$, $\beta J=50$, gives
Table~\ref{tab:Scurve} in Appendix~\ref{app:data}.
The \emph{position} is remarkably insensitive to $s$ --- $5.1\%$ over the whole
range --- while the \emph{jump} falls by a factor three and the coexistence
window narrows from $0.106$ to $0.003$.  The window closes between $s=0.60$
and $s=0.55$; a \emph{linear} fit of the jump squared, $\Delta A^2=79.0$,
$53.6$, $27.8$ at $s=0.59$, $0.58$, $0.57$, gives
$s_c=0.559\pm0.005$.  A coarse $\kappa$ grid gives $s_c\simeq0.63$ instead: it loses the narrow
window, the same failure mode as at the $x$ endpoint.

\begin{figure}[t]
\centering
\includegraphics[width=0.92\textwidth]{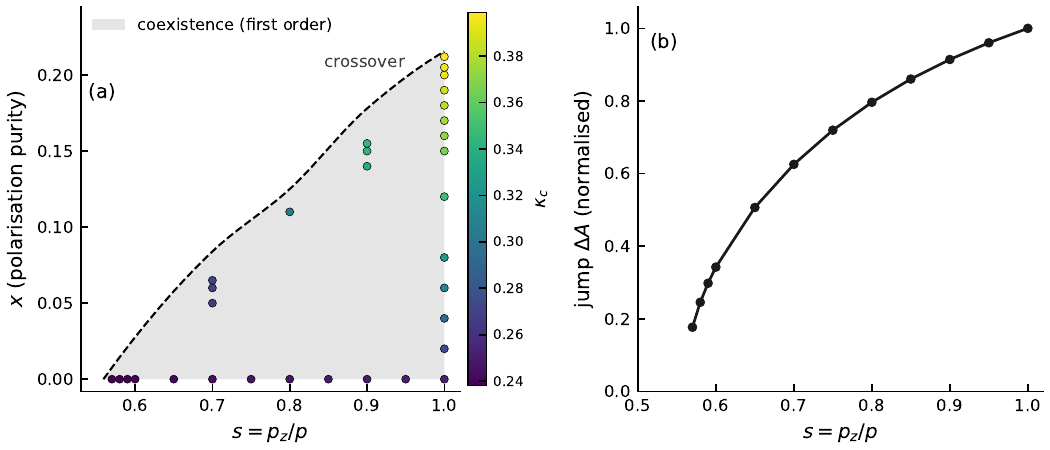}
\caption{The coexistence region is a narrow wedge, and outside it the saddle
is unique.  (a) The $(s,x)$ plane at $\beta J=50$ from the fold construction;
circles are measured coexistence points, colored by $\kappac$, and the dashed
line is the boundary, $s_c=0.559$ at $x=0$ and
$x_*=0.084$ ($s=0.7$), $0.11$--$0.13$ ($s=0.8$, unresolved),
$0.178$ ($s=0.9$), $0.2155$ ($s=1$).  The $s=0.7$, $0.9$ and $1$ entries come
from the vanishing of the jump; for $s=0.8$ only the finite-jump point at
$0.11$ is resolved, so the boundary there is an estimate.
(b) The jump along the integrable ray $x=0$, normalized at $s=1$: the length
direction degrades the transition smoothly and it disappears at $s_c$.}
\label{fig:sx}
\end{figure}

Fig.~\ref{fig:sx} collects the two directions into the phase
diagram in the $(s,x)$ plane.  Coexistence occupies a narrow wedge bounded by
$x_*(1)=0.2155$ at $s=1$ and by $s_c\simeq0.559$ at $x=0$; outside it only a
crossover remains.  The $(s,x)$ wedge does \emph{not} narrow as $\beta J$ grows
(the $\kappa$-window at fixed $x$ does; \S\ref{sec:x0end}).  The same
construction at $\beta J=110$, now following the full S-curve in the amplitude
$A=-g_z(\beta/2)$ rather than extrapolating a coarse $\kappa$ scan, gives
$x_*(110)=0.279\pm0.002$: the window width falls from $0.0147$ at $x=0.22$ to
$0.0044,\,0.0024,\,0.0009,\,0.0001$ at $x=0.25,\,0.26,\,0.27,\,0.2775$.  The
wedge is \emph{wider} at lower temperature, consistent with the transition
being stronger there (jump $70$ against $30$ at $x=0$).  The direct
measurements in Sec.~\ref{sec:x0end} give
$x_\infty=0.38\pm0.02$ (range $0.36$--$0.40$).  The sequence
$0.2155\to0.279\to0.311\to0.333$, continued by the fixed-$\beta$ closure at
$0.38$, is then monotonic over the measured
range, as expected if the wedge closes by the lower edge catching the upper
one.  The three branches converge monotonically: the two field-space gaps
shrink from $56$ and $14$ at $x=0$ to $1.4$ and $1.3$ at $x=0.27$, and a linear
extrapolation of their \emph{squares} (the saddle-node law) over $x\ge0.2$
would place the coalescence near $x\simeq0.28$; the direct $T=0$ measurement of
\S\ref{sec:x0end} puts it at $0.38\pm0.02$.

What the low-temperature measurements do show is how the wedge closes.  The
upper spinodal is nearly independent of the polarization
($\kappa_{\rm sp}=0.214$, $0.222$, $0.225$ at $\beta J=10^5$ for
$x=0.1$, $0.15$, $0.2$) while the lower one rises with $x$, so
$\kappa_{\rm sp}-\kappa_f$ falls from $0.065$ to $0.035$ over that range.  The
window closes by the \emph{lower} edge catching up, not by the upper one moving
down --- which is also why it is not in conflict with the closing of the
$\kappa$-gap at fixed $x$ found in Sec.~\ref{sec:x0end}.

\paragraph{The wedge in spectral language.}  At $s=1$ the wedge measures how
negative the eigenvalue must be: along the measured boundary $|\lambda_-|$
runs from $0.466$ at $\beta J=50$ to $0.36$ at $T=0$, while the length
direction lowers the price to $0.25$ at $s_c$.  What is universal is the sign
of the eigenvalue, not its size; the numbers and the general formula are in
Appendix~\ref{app:identities}.

\paragraph{More flavours are not longer strings.}  A natural guess is that
$d$ integrable flavours of length $s\,p$ act like a single flavour of length
$s\sqrt d\,p$, since both the flavour count and the length enter through the
effective coupling.  We tested it on the $d$-flavour model with string length
$s$, $\M_{00}=1$, $\M_{0a}=\M_{a0}=s$, $\M_{ab}=s^2$ ($a\ne b$),
$\M_{aa}=0$, and couplings $(\kappa_0^2,\kappa_a^2)
=(1-\kappa^2,\kappa^2/d)$, at $\beta J=110$.  The ratio
$\kappac(d)/\kappac(1)$ is $1.4147$ and $1.7334$ at $s=1$, and $1.42$ and
$1.79$ at $s=0.8$, for $d=2,3$, against $\sqrt d=1.4142$ and $1.7321$.

The $\sqrt d$ law holds at both lengths to $3.5\%$.  The total-length
combination, however, fails: at $s=0.8$, $d=2$ it would predict the ratio
$s\sqrt2=1.13$ against $1.42$ measured, whereas treating $s$ as an independent
weak perturbation works to a few percent.
The $\sqrt d$ law is therefore a property of the flavour count --- the broken
flavour carries $\kappa/\sqrt d$ --- and not of the total integrable
``mass'' $d\,s^2$.

The same construction at $s=1$, $x=0$, $\beta J=50$ gives $\kappac=0.3577$, $0.4389$ and
$0.5077$ for $d=2,3,4$, i.e.\ $1.4169$, $1.7384$ and $2.0110$ times the $d=1$
value $0.2524$ against $\sqrt d=1.4142,1.7321,2$: the law holds to $0.19\%$,
$0.37\%$ and $0.55\%$, the deviation growing linearly in $d$.  The coexistence wedge keeps its
width in $x$ as the number of flavours grows, while its position scales as
$\sqrt d$; the two effects are independent.

\subsection{The tilted potential moves the line and keeps its structure}\label{sec:tilt}

Does the transition survive in the cylinder phase?  The cylinder phase of
two Maldacena--Qi coupled BBJM dots is, at the level of the chord rules and the
saddle, the same chord gas in a linear confining potential \cite{worm}: only
the source of \eqref{eq:eom} is multiplied by $e^{-\mu\tau}$.  Repeating the
fold analysis for the tilted equation
\begin{equation}
g_a''=2J^2\kappa_a^2\exp\Big[\sum_b\M_{ab}g_b-\mu\tau\Big],
\qquad g_a(0)=0,\quad g_a'(\beta/2)=0,
\label{eq:tilt}
\end{equation}
the on-shell action being \eqref{eq:S} with
$\kappa_a^2\to\kappa_a^2e^{-\mu\tau}$; the folds and the transition at
$\beta J=50$, $d=1$, $x=0$ are collected in Table~\ref{tab:tilt}.

The S-curve survives: both folds move to larger $\kappa$, the transition
follows $\kappac(\mu)=0.2524+1.377\mu-1.03\mu^2$ to $10^{-3}$ over the whole
range, and the window closes at $\mu_{\rm end}\simeq0.17$, so the line ends at a
critical point in this direction as well.  The reason is the cap identified in
\cite{worm}: the broken phase is a condensate of chords winding around the
thermal circle, and the potential suppresses precisely those chords, so a
larger $\kappa_z$ is required to reach the same condensate action.

\paragraph{A tilt regularises the zero-temperature limit.}  Section
\ref{sec:exact} found that at $\mu=0$ the $T=0$ limit is \emph{singular}: at
fixed $\kappa$ the fields diverge as $\beta J\to\infty$ and no zero-temperature
saddle exists.  A tilt cures this, and the two limits do not commute.  With
$\mu>0$ the source $e^{-\mu\tau}$ shuts off at $\tau\sim1/\mu$, so the profile
converges: at $\kappa=0.3$, $\mu=0.1$, $x=0$ the fields are
$(g_n,g_z)=(-4.1376,\,-0.6232)$ at $\beta J=200$ and $(-4.1383,\,-0.6233)$ at
$800$, and at $\mu=0.3$, $\kappa=0.4$ the two temperatures agree to all four
digits.  Letting $\mu\to0$ at fixed $\beta J=800$ then drives the depth up
again --- $|g_z(\beta/2)|=0.24,\,0.40,\,0.62,\,60,\,438$ at
$\mu=0.4,\,0.2,\,0.1,\,0.05,\,0.02$ --- so
$\lim_{\mu\to0}\lim_{\beta J\to\infty}\neq
\lim_{\beta J\to\infty}\lim_{\mu\to0}$.  The cylinder phase therefore has a
well-defined zero-temperature limit while the un-tilted single-boundary (disk)
phase does not, which is
consistent with the robustness of the wormhole phase reported in \cite{worm}.  The
tilt therefore changes which limits exist, not which phase is selected.

\paragraph{The tilt is not a deformation of $\M$.}  A confining potential multiplies the
source of the equation but leaves $\M$ untouched: it is a chemical potential
for the chord number, not a change of the crossing weights.  The two knobs are
therefore independent, and each does something different.  $\M$ decides
whether a transition exists and what kind it is; the tilt decides \emph{where}
on the $\kappa$ axis it sits, shifting $\kappac$ by $1.38\mu$ at small $\mu$
and eventually destroying it at $\mu_{\rm end}\simeq0.17$.  The destruction is by the
cap of \cite{worm}, not by a collapse of $\M$'s structure.

\paragraph{Cross-validation.}  The tilted problem is the one solved by the
companion coupled-dot work \cite{worm}, so it doubles as an independent test of
the numerical pipeline.  Table~\ref{tab:crosscheck} collects the comparison;
the two calculations agree to within $4\%$ throughout, which cross-validates
both.  (The $\kappa_w$ rows are omitted: they used a Hawking--Page
normalization that \cite{worm} has since corrected.)  This is a test of the \emph{machinery} --- the same
solver, a different physical problem --- and not of the phase-diagram
statements above, which have their own anchors (\S\ref{sec:x}).

\smallskip
\noindent Taken together, the two probes locate what the transition does and
does not change.  The chord number changes its growth exponent between $x=0$ and $x>0$ ---
$(1,2)$ at $x=0$ and $(1,1)$ for $x>0$ --- so there the two phases differ in
how they scramble; at $x>0$ they share the exponents and differ only in the prefactor,
which exceeds $2\pi/\beta$ and therefore is not a Lyapunov rate.  The tilted
potential shows that moving the line by a chemical potential leaves the
crossing matrix --- and hence the kind of transition --- untouched.  Neither
upgrades the transition to an order parameter for scrambling; that question
belongs to \S\ref{sec:missing}.

\subsection{The two phases are two bulk geometries}
\label{sec:bulk}

The collective field is not an auxiliary device.  If the field is written as the bilocal $g_a(\tau_1,\tau_2)$ and the chord density as $n_a=-\tfrac12\partial_1\partial_2g_a$, then for a single species and on shell $g$ is, minus the length of the bulk geodesic joining the two
boundary points, up to a normalization, and $n$ is the density of chords that
cross it ---
the Crofton form on the space of geodesics \cite{review}.  The chord-number
operator is the Weyl-rescaled geodesic length \cite{dilaton}, i.e.\ a total
chord length \cite{krylov}; we use the same reading for each species.  Matter
correlators and the wormhole Hilbert space in the sine-dilaton description have
been constructed in \cite{Cui:2025sgy}.  Equation~\eqref{eq:eom} is the saddle
with $g_a$ a function of the separation alone, and $g_a(0)=g_a(\beta)=0$ is the
statement that the geodesic length vanishes at coincident points.

The two phases are therefore two bulk geometries, and the exact solution of
\S\ref{sec:exact0} gives their lengths.  At coexistence and $x=0$,
\begin{equation}
\ell_{\rm gas}=2\log\frac{\beta J}{\pi}+O(1),\qquad
\ell_{\rm cond}=\frac23\,\beta J+O(1),
\label{eq:lengths}
\end{equation}
The two lengths of \eqref{eq:lengths} are obtained from the profile
$\ell_{\rm h}(\tau)\equiv-\sum_ag_a(\tau)$, evaluated at the horizon
$\tau=\beta/2$ (this is the total chord number of \S\ref{sec:dyn}); the second
entry is the value \eqref{eq:depth23}, approached from below by $2.8$ at
$\beta J=50$.
At $\beta J=110$ the two lengths read $7.2$ and $70.5$, a factor $9.8$, and at
$\beta J=50$, $5.6$ and $30.6$.  The condensate has a bulk whose length
grows \emph{linearly} with $\beta J$ and the gas one that grows only
logarithmically, so as $T\to0$ the two phases are not two phases of one bulk
geometry but two bulks whose sizes separate without bound.  This is the
``different bulk size'' of the introduction, in closed form: the left panel of
Fig.~\ref{fig:dyn}, which is at $\beta J=110$ and $x=0$, starts from the same
two numbers.

The chord observables of \S\ref{sec:thermo} are the curvature and the slope of
this one profile.  With $n_a=-\tfrac12\partial_1\partial_2g_a$ and
$g_a=g_a(\tau_1-\tau_2)$ one has $n_a=\tfrac12g_a''$, hence
\begin{equation}
\langle N\rangle=-\tfrac12\ell_{\rm h}''(\beta/2),\qquad
\int_0^\beta n\,d\tau=\ell_{\rm h}'(0),
\label{eq:chordfromlength}
\end{equation}
the relations \eqref{eq:chordfromlength}: the factor $13$ of \S\ref{sec:thermo}
is a ratio of curvatures and the
factor $1.56$ a ratio of slopes, of a single length profile.  The first relation
is the equation of motion rewritten; for the second, the exact inner solution of
\S\ref{sec:exact0} gives $\ell_{\rm h}'(0)=\tfrac{10}{3}$ at coexistence,
against
$3.12$ measured, the $7\%$ being the finite width of the layer.

At $x>0$ the cap of \S\ref{sec:x0T} changes this.  The length grows only
logarithmically, $\ell_{\rm cond}=h_\infty/x$ with $h_\infty=\varphi+
2\log(\beta J\kappa\sqrt x/\pi)$ from \eqref{eq:widthasym}, so both
phases have logarithmically long bulks and the transition is no longer between
two sizes that separate: it is between two \emph{shapes} at the same order of
magnitude.  The chord density says which.  At coexistence the gas keeps its
chords in a layer at the boundary and empties the middle while the condensate
spreads them uniformly (\S\ref{sec:thermo}): a boundary-hugging and a
bulk-filling configuration of the same size.

\section{Finite-\texorpdfstring{$q$}{q} analyticity of the Q-Fock transfer operator}
\label{app:qfock}

This appendix supplies the definitions and the proof of the finite-$q$
statement used in \S\ref{sec:finiteq}.

The phase diagram of the main text is a statement about the leading-order
$\lambda\to0$ saddle expansion.  It is natural to ask whether the exact
finite-$q$ partition function of the same chord model can have a
nonanalyticity.  We first recall the bounded-operator criterion for the
interior, then prove that the vacuum moment series is entire on the whole
nonnegative cone, including its $q_*=1$ boundary.

Let $Q_{ab}=q^{M_{ab}}$ be the real symmetric crossing matrix, with
$0<q<1$.  On $H=\mathbb C^r$ with orthonormal basis $e_a$, define the weighted
flip
\begin{equation}
\theta(e_a\otimes e_b)=Q_{ab}\,e_b\otimes e_a,\qquad
q_*:=\|\theta\|=\max_{a,b}|Q_{ab}| .
\label{eq:qflip}
\end{equation}
Let $\theta_i$ act on the $i$ and $i+1$ factors of $H^{\otimes n}$; for
$\sigma\in S_n$ let $\theta_\sigma$ be the product along any reduced word
(the braid relation makes this independent of the word).  Put
\begin{equation}
P^{(n)}=\sum_{\sigma\in S_n}\theta_\sigma,\qquad
\langle w,v\rangle_G=\langle w,P^{(n)}v\rangle_0 ,
\label{eq:qgram}
\end{equation}
for words $w,v$ of length $n$, where $\langle\cdot,\cdot\rangle_0$ is the
standard tensor inner product.  The Q-Fock space is the completion of the
word space in this $G$-inner product; it is the mixed $q$-Gaussian
(Bozejko--Speicher) Fock space, whose joint distributions and operator-algebraic
boundary have been studied recently in \cite{Liu:2026zmy}.  A related
Fock-space formulation of the chord model is \cite{Berkooz:2023cqc}.  With
$a_a^\dagger$ appending $e_a$ on
the right, $a_a$ its adjoint, and $w_a\ge0$, $\sum_aw_a=1$, set
\begin{equation}
T=\sum_a\sqrt{w_a}\,(a_a+a_a^\dagger),\qquad
m_{2n}=\langle0|T^{2n}|0\rangle .
\label{eq:qtransfer}
\end{equation}
For $w_a=\kappa_a^2$ these are the chord moments of the main text, and
$Z(\beta)=\sum_{n\ge0}\beta^{2n}m_{2n}/(2n)!$ is their generating function
(the physical variable is $\beta J/\sqrt{1-q}$, which is linear in $\beta$
and does not affect analyticity).

The weighted flip is self-adjoint and satisfies the braid relation.  The
positivity theorem of Bozejko and Speicher \cite{BS94} therefore gives
$P^{(n)}\ge0$ for every $n$ when $q_*\le1$, and $P^{(n)}>0$ when $q_*<1$.
(The boundary form may have a kernel; the word space is then understood modulo
it.)  In the strict case the same reference (Thm.~3.1(ii) and Thm.~4.1) gives
the bounds
\begin{equation}
\|a_a\|=\|a_a^\dagger\|=(1-Q_{aa})^{-1/2},\qquad
\|T\|\le\frac{2}{\sqrt{1-q_*}} ,
\label{eq:qbound}
\end{equation}
uniformly in $r$ and in the weights $w_a$.  Consequently $T$ is bounded and
self-adjoint, $e^{-\beta T}$ is entire in operator norm, and
\begin{equation}
Z(\beta)=\langle0|e^{-\beta T}|0\rangle
\end{equation}
is entire in $\beta$; the same bound for
$T(\lambda)=\sum_a\lambda_a(a_a+a_a^\dagger)$ makes it entire in
$\sqrt{w_a}$ as well.  Thus, when $q_*<1$, there is no finite-$q$
nonanalyticity in $Z(\beta)$: the saddle first-order line of the main text is
a $\lambda\to0$ (large-deviation, non-uniform) phenomenon rather than an exact
finite-$q$ phase transition.

For $Q_{ab}=q^{M_{ab}}$ with $M_{ab}\ge0$ one has
$q_*=q^{\min_{ab}M_{ab}}$.  For the family
$\M=\bigl(\begin{smallmatrix}1&s\\ s&s^2x\end{smallmatrix}\bigr)$ with
$s>0$, $x>0$ all entries are positive and
$q_*=q^{\min(1,s,s^2x)}<1$, so the bounded-operator statement covers the
interior $x>0$ of the phase diagram.  At $x=0$, including the BBJM point
$s=1$, one entry is $M_{zz}=0$, hence $Q_{zz}=1$ and $q_*=1$; the bound
\eqref{eq:qbound} is not applicable there.  We now show that the moment series
is nonetheless entire on the whole boundary.

\paragraph{Gaussian domination.}  For every $Q_{ab}\in[0,1]$ and every
$w_a\ge0$, the moments obey
\begin{equation}
0\le m_{2n}(Q)\le (2n-1)!!\Bigl(\sum_a w_a\Bigr)^n .
\label{eq:qgaussdom}
\end{equation}
To see this, work in the word basis.  Since $G|0\rangle=|0\rangle$ one has
$m_{2n}=(T^{2n})_{00}$.  Every entry of $T=T(Q)$ is nonnegative: creation
carries $\sqrt{w_a}$, and annihilation carries
$\prod_{l>j}Q_{a,w_l}$.  As $0\le Q_{ab}\le1$, this gives
$T(Q)\le T(1)$ entrywise, hence $(T(Q)^{2n})_{00}\le(T(1)^{2n})_{00}$.  At
$Q_{ab}=1$ all $a_a$ are ordinary bosonic operators and
$T(1)=\sum_a\sqrt{w_a}(a_a+a_a^\dagger)$ is a sum of independent Gaussian
fields, so $(T(1)^{2n})_{00}=(2n-1)!!(\sum_a w_a)^n$.  This proves
\eqref{eq:qgaussdom}.  Consequently
$Z(\beta)=\sum_n\beta^{2n}m_{2n}/(2n)!$ obeys
$|Z(\beta)|\le\exp(|\beta|^2\sum_a w_a/2)$ and is entire in $\beta$ (and in
the couplings) for every nonnegative $Q$ --- in particular at $q_*=1$.
Combined with the bounded-operator statement for $q_*<1$, this proves: for
every nonnegative crossing matrix $M_{ab}\ge0$ and every $0<q<1$ there is no
finite-$q$ nonanalyticity in $Z$.

\paragraph{Unboundedness at $Q_{aa}=1$.}  The transfer operator itself can be
unbounded at the boundary.  If $Q_{aa}=1$ and $w_a>0$, set
$v_n=e_a^{\otimes n}/\sqrt{n!}$, which has $G$-norm one.  Then
$a_a^\dagger v_n=\sqrt{n+1}\,v_{n+1}$ and $a_a v_n=\sqrt n\,v_{n-1}$.  The
$b\ne a$ terms of $Tv_n$ have a different letter content and are $G$-orthogonal
to the pure-$a$ components (a permutation does not change content), so
\begin{equation}
\|Tv_n\|^2\ge w_a\bigl(\|a_av_n\|^2+\|a_a^\dagger v_n\|^2\bigr)
=w_a(2n+1)\longrightarrow\infty .
\label{eq:qunbounded}
\end{equation}
Thus $T$ is unbounded whenever some diagonal entry of $Q$ equals one.  This
includes the BBJM matrix ($Q_{zz}=1$), and every matrix with a zero diagonal
entry and the corresponding weight positive.
This does not contradict \eqref{eq:qgaussdom}: unbounded $T$ does not imply a
nonanalytic $Z$ (the free boson at $q=1$ is the elementary example), and the
Gaussian domination shows that at $q_*=1$ the vacuum moment series is entire
even when $T$ is unbounded.  The only operator-level question left is whether
$T$ can be unbounded when the boundary is attained only off-diagonally
($Q_{ab}=1$ with $Q_{aa}<1$ for all $a$); numerical sequences at $K\le20$ are
consistent with boundedness there, but we do not prove it.  It is not needed
for the analyticity statement.

\end{document}